\documentclass[12pt,twocolumn]{aastex63}

\makeatletter
\long\def\ltx@foottext#1#2{%
  \begingroup
  \expandafter\ltx@make@current@footnote\expandafter{\@mpfn}{#1}%
  \@footnotetext{#2}%
  \endgroup}
\def\@makefntext#1{%
  \hsize=\columnwidth
  \parindent=0pt
  \leftskip=1.2em
  \noindent\llap{\@makefnmark\hspace{0.3em}}#1\par}
\makeatother

\newcommand{\pox}{\ensuremath{P(O_i|x)}}
\newcommand{\pux}{\ensuremath{P(U|x)}}

\newcommand{\prioru}{\ensuremath{P(U)}}

\usepackage{CJKutf8}

\newcommand{\smm}{\ensuremath{\sum\limits}}

\usepackage{placeins}
\usepackage{multirow}
\usepackage{mathtools} 
\usepackage{enumitem}

\makeatletter
\newcommand\footnoteref[1]{\protected@xdef\@thefnmark{\ref{#1}}\@footnotemark}
\makeatother

\usepackage{tipa}
\newcommand{\kkoname}{k'ni\textipa{P}atn k'l$\left._\mathrm{\smile}\right.$stk'masqt}

\begin{document}
\begin{CJK*}{UTF8}{gbsn}

\title{Illuminating the PATH: Exploring Biases in the PATH Host Galaxy Association Framework}

\correspondingauthor{Bridget C. Andersen}
\email{banders8@ucsc.edu}
\author[0000-0001-5908-3152]{Bridget~C.~Andersen}
  \affiliation{Department of Physics, McGill University, 3600 rue University, Montr\'eal, QC H3A 2T8, Canada}
  \affiliation{Trottier Space Institute, McGill University, 3550 rue University, Montr\'eal, QC H3A 2A7, Canada}
  \affiliation{Department of Astronomy and Astrophysics, University of California, Santa Cruz, 1156 High Street, Santa Cruz, CA 95060, USA}
\author[0000-0002-7738-6875]{J.~Xavier Prochaska}
  \affiliation{Department of Astronomy and Astrophysics, University of California, Santa Cruz, 1156 High Street, Santa Cruz, CA 95060, USA}
\author[0000-0002-3980-815X]{Shion Andrew}
  \affiliation{MIT Kavli Institute for Astrophysics and Space Research, Massachusetts Institute of Technology, 77 Massachusetts Avenue, Cambridge, MA 02139, USA}
  \affiliation{Department of Physics, Massachusetts Institute of Technology, 77 Massachusetts Avenue, Cambridge, MA 02139, USA}
\author[0009-0001-0983-623X]{Alice Cai}
  \affiliation{Center for Interdisciplinary Exploration and Research in Astrophysics (CIERA), Northwestern University, 1800 Sherman Avenue, Evanston, IL 60201, USA }
  \affiliation{Department of Physics and Astronomy, Northwestern University, Evanston, IL 60208, USA}
\author[0009-0006-8568-9338]{Claire Carollo}
  \affiliation{Department of Astronomy and Astrophysics, University of California, Santa Cruz, 1156 High Street, Santa Cruz, CA 95060, USA}
\author[0000-0001-6422-8125]{Amanda~M.~Cook}
  \affiliation{Department of Physics, McGill University, 3600 rue University, Montr\'eal, QC H3A 2T8, Canada}
  \affiliation{Trottier Space Institute, McGill University, 3550 rue University, Montr\'eal, QC H3A 2A7, Canada}
  \affiliation{Anton Pannekoek Institute for Astronomy, University of Amsterdam, Science Park 904, 1098 XH Amsterdam, The Netherlands}
\author[0000-0002-1348-8063]{Radu~V.~Craiu}
  \affiliation{Department of Statistical Sciences, University of Toronto, 700 University Ave, Toronto, M5G 1Z5, Ontario, Canada}
\author[0000-0002-8376-1563]{Alice~P.~Curtin}
  \affiliation{Department of Physics, McGill University, 3600 rue University, Montr\'eal, QC H3A 2T8, Canada}
  \affiliation{Trottier Space Institute, McGill University, 3550 rue University, Montr\'eal, QC H3A 2A7, Canada}
  \affiliation{Anton Pannekoek Institute for Astronomy, University of Amsterdam, Science Park 904, 1098 XH Amsterdam, The Netherlands}
\author[0000-0002-9363-8606]{Yuxin Dong~(董雨欣)}
  \affiliation{Center for Interdisciplinary Exploration and Research in Astrophysics (CIERA), Northwestern University, 1800 Sherman Avenue, Evanston, IL 60201, USA }
  \affiliation{Department of Physics and Astronomy, Northwestern University, Evanston, IL 60208, USA}
\author[0000-0003-0307-9984]{Tarraneh Eftekhari}
  \affiliation{Center for Interdisciplinary Exploration and Research in Astrophysics (CIERA), Northwestern University, 1800 Sherman Avenue, Evanston, IL 60201, USA }
\author[0000-0002-7374-935X]{Wen-fai Fong}
  \affiliation{Center for Interdisciplinary Exploration and Research in Astrophysics (CIERA), Northwestern University, 1800 Sherman Avenue, Evanston, IL 60201, USA }
  \affiliation{Department of Physics and Astronomy, Northwestern University, Evanston, IL 60208, USA}
\author[0000-0002-3382-9558]{B.~M.~Gaensler}
  \affiliation{Department of Astronomy and Astrophysics, University of California, Santa Cruz, 1156 High Street, Santa Cruz, CA 95060, USA}
  \affiliation{Dunlap Institute for Astronomy \& Astrophysics, University of Toronto, 50 St.~George Street, Toronto, ON M5S 3H4, Canada}
  \affiliation{David A.~Dunlap Department of Astronomy \& Astrophysics, University of Toronto, 50 St.~George Street, Toronto, ON M5S 3H4, Canada}
\author[0000-0003-3457-4670]{Ronniy~C.~Joseph}
  \affiliation{S[\&]T Netherlands, Olof Palmestraat 14, 2616 LR Delft, Netherlands}
\author[0009-0007-5296-4046]{Lordrick Kahinga}
  \affiliation{Department of Astronomy and Astrophysics, University of California, Santa Cruz, 1156 High Street, Santa Cruz, CA 95060, USA}
  \affiliation{Department of Physics, College of Natural and Mathematical Sciences, University of Dodoma, 1 Benjamin Mkapa Road, 41218 Iyumbu, Dodoma 259, Tanzania}
\author[0000-0001-9345-0307]{Victoria~M.~Kaspi}
  \affiliation{Department of Physics, McGill University, 3600 rue University, Montr\'eal, QC H3A 2T8, Canada}
  \affiliation{Trottier Space Institute, McGill University, 3550 rue University, Montr\'eal, QC H3A 2A7, Canada}
\author[0000-0003-2116-3573]{Adam~E.~Lanman}
  \affiliation{MIT Kavli Institute for Astrophysics and Space Research, Massachusetts Institute of Technology, 77 Massachusetts Avenue, Cambridge, MA 02139, USA}
  \affiliation{Department of Physics, Massachusetts Institute of Technology, 77 Massachusetts Avenue, Cambridge, MA 02139, USA}
\author[0000-0002-5857-4264]{Mattias Lazda}
  \affiliation{Dunlap Institute for Astronomy \& Astrophysics, University of Toronto, 50 St.~George Street, Toronto, ON M5S 3H4, Canada}
  \affiliation{David A.~Dunlap Department of Astronomy \& Astrophysics, University of Toronto, 50 St.~George Street, Toronto, ON M5S 3H4, Canada}
\author[0000-0002-4209-7408 ]{Calvin Leung}
  \affiliation{Miller Institute for Basic Research, University of California, Berkeley, CA 94720, United States}
  \affiliation{Department of Astronomy, University of California, Berkeley, CA 94720, United States}
\author[0000-0003-4584-8841]{Lluis Mas-Ribas}
  \affiliation{Department of Astronomy and Astrophysics, University of California, Santa Cruz, 1156 High Street, Santa Cruz, CA 95060, USA}
\author[0000-0002-4279-6946]{Kiyoshi~W.~Masui}
  \affiliation{MIT Kavli Institute for Astrophysics and Space Research, Massachusetts Institute of Technology, 77 Massachusetts Avenue, Cambridge, MA 02139, USA}
  \affiliation{Department of Physics, Massachusetts Institute of Technology, 77 Massachusetts Avenue, Cambridge, MA 02139, USA}
\author[0000-0002-2551-7554]{Daniele Michilli}
  \affiliation{Laboratoire d'Astrophysique de Marseille, Aix-Marseille Univ., CNRS, CNES, Marseille, France}
\author[0000-0003-0510-0740]{Kenzie Nimmo}
  \altaffiliation{NASA Hubble Fellow.}
  \affiliation{Center for Interdisciplinary Exploration and Research in Astrophysics (CIERA), Northwestern University, 1800 Sherman Avenue, Evanston, IL 60201, USA }
\author[0000-0002-8912-0732]{Aaron~B.~Pearlman}
  \altaffiliation{NASA Hubble Fellow.}
  \affiliation{MIT Kavli Institute for Astrophysics and Space Research, Massachusetts Institute of Technology, 77 Massachusetts Avenue, Cambridge, MA 02139, USA}
  \affiliation{Department of Physics, McGill University, 3600 rue University, Montr\'eal, QC H3A 2T8, Canada}
  \affiliation{Trottier Space Institute, McGill University, 3550 rue University, Montr\'eal, QC H3A 2A7, Canada}
\author[0000-0002-3430-7671]{Alexander~W.~Pollak}
  \affiliation{SETI Institute, 339 Bernardo Ave, Suite 200 Mountain View, CA 94043, USA}
\author[0000-0003-3801-1496]{Sunil Simha}
  \affiliation{Center for Interdisciplinary Exploration and Research in Astrophysics (CIERA), Northwestern University, 1800 Sherman Avenue, Evanston, IL 60201, USA }
  \affiliation{Department of Astronomy and Astrophysics, University of Chicago, William Eckhart Research Center, 5640 South Ellis Avenue, Chicago, IL 60637, USA}
\author[0000-0002-9761-4353]{David~C.~Stenning}
  \affiliation{Department of Statistics and Actuarial Science, Simon Fraser University, 8888 University Dr W, Burnaby, BC V5A 1S6, Canada}
\author[0009-0001-3334-9482]{Michele Woodland}
  \affiliation{Department of Astronomy and Astrophysics, University of California, Santa Cruz, 1156 High Street, Santa Cruz, CA 95060, USA}
\newcommand{\allacks}{
B.\,C.\,A. was supported by an FRQNT Doctoral Research Award for most of this work.
A.\,M.\,C. is a Banting Postdoctoral Researcher.
R.\,V.\,C. was supported by NSERC of Canada discovery grant RGPIN-2024-04506.
A.\,P.\,C. is a Canadian SKA Scientist and is funded by the Government of Canada / est financ{\'e} par le gouvernement du Canada.
Y.\,D. is supported by the National Science Foundation (NSF) Graduate Research Fellowship under grant No. DGE-2234667.
W.\,F. gratefully acknowledges support by the National Science Foundation under CAREER grant No. AST-2047919, the David and Lucile Packard Foundation, the Alfred P. Sloan Foundation, and the Research Corporation for Science Advancement through Cottrell Scholar Award \#28284.
V.\,M.\,K. holds the Lorne Trottier Chair in Astrophysics \& Cosmology, a Distinguished James McGill Professorship, and receives support from an NSERC Discovery grant (RGPIN 228738-13).
M.\,L. acknowledges the support of the Natural Sciences and Engineering Research Council of Canada (NSERC-CGSD).
C.\,L. acknowledges support from the Miller Institute for Basic Research at UC Berkeley.
K.\,W.\,M. is supported by NSF Grant No. 2510771 and receives lumbar support from the Adam J. Burgasser Chair in Astrophysics.
D.\,M. acknowledges support from the French government under the France 2030 investment plan, as part of the Initiative d'Excellence d'Aix-Marseille Universit\'e -- A*MIDEX (AMX-23-CEI-088).
K.\,N. acknowledges support by NASA through the NASA Hubble Fellowship grant \#HST-HF2-51582.001-A awarded by the Space Telescope Science Institute, which is operated by the Association of Universities for Research in Astronomy, Incorporated, under NASA contract NAS5-26555.
A.\,B.\,P. acknowledges support from NASA through the NASA Hubble Fellowship grant \mbox{HST-HF2-51584.001-A} awarded by the Space Telescope Science Institute, which is operated by the Association of Universities for Research in Astronomy, Inc., for NASA, under contract \mbox{NAS5-26555}. A.\,B.\,P.~also acknowledges prior support from a Banting Fellowship, a McGill Space Institute~(MSI) Fellowship, and a Fonds de Recherche du \mbox{Qu\'ebec -- Nature} et Technologies~(FRQNT) Postdoctoral Fellowship.
S.\,S. is a joint NU-UC Brinson postdoctoral fellow.
D.\,C.\,S. holds an NSERC Discovery Grant (RGPIN-2021-03985) and received prior support from a CANSSI Collaborative Research Team Grant.
}

\shorttitle{}
\shortauthors{Andersen et al.}

\begin{abstract}
The Probabilistic Association of Transients to their Hosts (PATH) framework is a Bayesian method commonly used to calculate the significance of fast radio burst (FRB) host galaxy associations. As FRB host galaxy studies advance, accounting for the biases that PATH imparts on the associated host population has become increasingly important. We present a framework to evaluate PATH's performance for any FRB survey by simulating redshift and galactocentric offset distributions and placing simulated events into real galaxies on-sky using wide-field optical catalogs. We apply this framework to common host association scenarios, focusing on CHIME/FRB Outriggers, the DSA-110, and CRAFT ICS with the Pan-STARRS and DESI Legacy Imaging Surveys galaxy catalogs. We present robust estimates for the prior probability of an unseen host, $P(U)$, for each of these surveys across varying galaxy catalog depths. We also show that PATH generally biases the associated host population towards brighter hosts and smaller galactocentric offsets, where the bias is more prominent for larger localizations (${\geq}1''$). PATH's posteriors, $P(O_i|x)$ and $P(U|x)$, are well calibrated for arcsecond-level or better localizations, but become miscalibrated for larger localizations, where the inverse magnitude prior dominates. We discuss strategies to mitigate these biases, including weighting all host candidates by their posterior probabilities when constructing population-wide property distributions, rather than including all hosts above an arbitrary ``secure'' probability cutoff (e.g., $P(O_i|x) > 90$\%). Our simulation framework, documentation, and pre-queried galaxy catalogs are publicly available as part of the \texttt{astropath} package (\url{https://astropath.readthedocs.io/en/latest/simulations.html}).
\end{abstract}


\section{Introduction}

Determining which galaxy a transient event came from is a challenge common to multiple subfields of astronomy, from gamma-ray bursts \citep[GRBs;][]{bloom+02} to supernovae \citep[e.g.,][]{sullivan+06} to fast radio bursts \citep[FRBs;][]{eftekhari+17}. Host galaxy demographics, like the prevalence of metallicity or star formation, can offer insights into the age and formation channel of transient progenitors \cite[e.g.,][]{nugent+22,gordon+23,sharma+24}. For transients where redshift determination from transient emission itself is not possible, measuring host redshifts also provides an avenue for unlocking studies related to absolute energetics \citep[e.g.,][]{kirsten+24,ouldboukattine+24} or cosmological constraints \citep[e.g.,][]{macquart+20,james+22_hubble}. 

However, host association itself can be a nontrivial exercise, often plagued by a lack of information. At minimum, we obtain a ``localization region'' from the detecting instrument (confidence contours indicating the probable on-sky location of the transient) and a catalog of spatially coincident galaxies derived from imaging observations. Depending on the type of transient and detector, the size of the localization region can range from milliarcseconds \citep[e.g.,][]{marcote+17,marcote+20,nimmo+22,hewitt+24} to many degrees \citep[e.g.,][]{chimefrbcatalog1,swift_grbs,ligo23,chimefrbcatalog2}. The localization size combined with the high density of galaxies on-sky creates a fundamental tension when determining the confidence of a given association \citep{eftekhari+17}. As an additional complication, transients can occur at a wide range of offsets from the center of their host galaxies, depending on the stellar populations traced by their progenitors or source migration from kicks imparted during progenitor birth or death \citep[e.g.,][]{belczynski+06,zevin+20}. Finally, our ability to confidently associate a transient to its host is also limited by the depth and completeness of the relevant galaxy catalog or available imaging. Host galaxies that are more distant and/or lower luminosity may be undetected in the catalog, causing a transient to be incorrectly associated with the next nearest galaxy, or otherwise appear ``hostless'' or ``unseen'' \cite[e.g.,][]{barbary+09,marnoch+23,hewitt+24b,bhardwaj+25}. Ultimately, determining the significance of a host association is a statistical balancing of these primary ingredients: localization size, galaxy number density, transient offset within the host, and imaging depth of the galaxy catalog. Multiple algorithms have been used to balance these elements in different transient subfields, from the Poissonian probability of chance coincidence framework used for GRB associations \citep[$P_{cc}$;][]{bloom+02} to the directional light radius method used for systematic wide-field supernova surveys \citep[DLR;][]{sullivan+06,gupta+16,sako+18}. 

With the advent of radio interferometers boasting both large fields-of-view and precise localization capabilities, the FRB field is the latest to pursue host association science. Of the ${>}4{,}500$ FRB sources detected to-date, ${\sim}100$ have been probabilistically associated with a host galaxy \citep{frbnewsletter_feb26}, the majority of which have been localized to arcsecond-level precision by the Commensal Real-time ASKAP Fast Transient Incoherent-Sum Survey \citep[CRAFT ICS;][]{macquart+10,bhandari+20,shannon+25} or the Deep Synoptic Array \citep[DSA-110;][]{ravi+23}. The standard tool for FRB host associations is the Probabilistic Association of Transients to Their Hosts, or PATH formalism \citep[][]{path}. Briefly, PATH is a Bayesian framework that assigns a probability that a given galaxy is the host of an FRB ($P(O_i{\mid}x)$) by weighing evidence from FRB observables (e.g., the localization region) against prior information like galaxy number density, the distribution of FRB offsets within their hosts, and the probability that the true host is undetected in the galaxy catalog, $\prioru$ (see Section~\ref{sec:path_review} for a summary of the PATH framework).

No host association is $100\%$ certain and no host sample is $100\%$ complete. As FRB host galaxy studies advance, accounting for the biases that PATH imparts on the associated host population has become increasingly important. With a sample of $23$ associations from CRAFT ICS, \cite{gordon+23} has established that the majority ($87$\%) of FRB hosts are actively star-forming. More recently, using a sample of $30$ localizations from the DSA-110 and other instruments, along with archival imaging with $m_r \sim 23{-}24$ depth ($3\sigma$), \cite{sharma+24} found that FRBs originate primarily in \textit{massive} star-forming galaxies, with a deficit of low-mass hosts compared to expectations from star formation in the FRB host sample. In contrast, several repeating FRBs (and one non-repeating FRB) have been associated with low-mass dwarf galaxies using subarcsecond-level localizations from the European VLBI Network (EVN), Karl G. Jansky Very Large Array (VLA), or CRAFT ICS \citep[e.g.,][]{chatterjee+17,niu+22,bhandari+23,hewitt+24b} paired with deep optical imaging ($3\sigma$ depth: $m_r \sim 25{-}28$). Is the dearth of low-mass hosts in the DSA-110 sample representative of the intrinsic host population, or could it be an artificial bias imparted by the PATH framework in the regime of arcsecond-level localizations and limited optical imaging depth? As we continue to detect FRB hosts spanning a wide range of galaxy types, similar questions arise. How is PATH biasing the FRB host sample that we associate, especially when it comes to galaxy brightness? Are we missing faint dwarf satellites? Or faint hosts at high redshift? Or FRBs with large host offsets \citep[e.g.,][]{james+25}? Are PATH's priors properly calibrated \citep[e.g.,][]{wu+23,bhardwaj+24}? How should we choose the probability threshold that determines a confident association \citep[e.g.,][]{fong+22}? Answering these questions will be crucial for completing informed population-level analyses with the associated host sample.

\begin{figure}
    \centering
    \includegraphics[width=.5\textwidth]{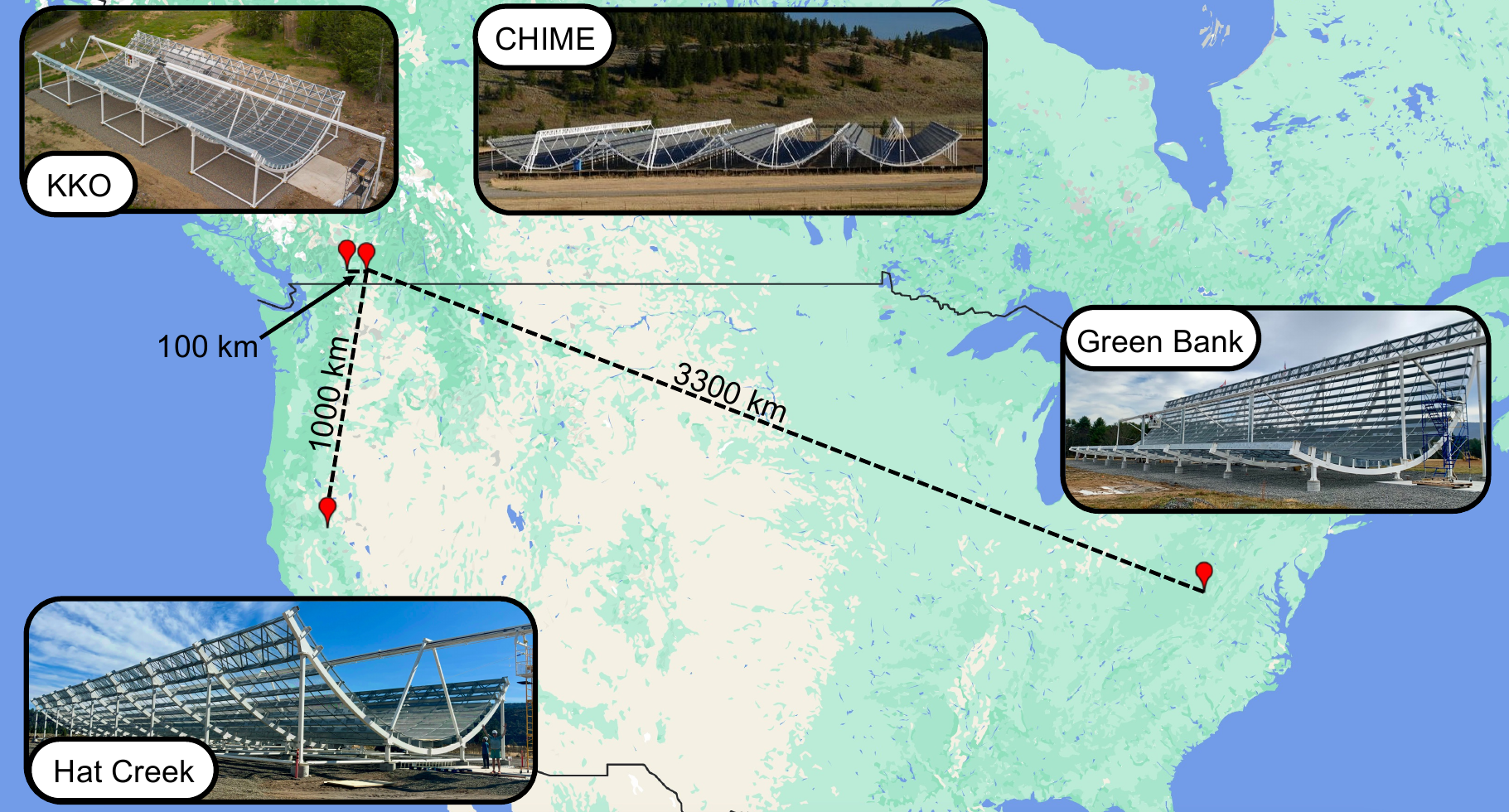}
    \caption{An overview of the locations of the CHIME/FRB outrigger stations: {\kkoname} (KKO, 100\,km baseline), Green Bank Observatory (GBO, $3{,}300$\,km baseline), and Hat Creek Radio Observatory (HCRO, $1{,}000$\,km baseline). Photo credits: National Research Council Canada / Conseil national de recherches Canada, Mandana Amiri, and Bridget Andersen.} \label{fig:outrigger}
\end{figure}

Understanding PATH's biases will become even more pressing over the next few years with the emergence of the Canadian Hydrogen Intensity Mapping Experiment (CHIME)/FRB Outriggers project \citep{outriggers_overview}. Although CHIME is an unparalleled FRB discovery instrument, having detected ${\sim}4{,}500$ FRBs within its first five years of operation \citep{chimefrbcatalog2}, it can only localize to sub-arcminute-level precision \citep{michilli+23}, which is only sufficient for confidently associating the nearest host galaxies in the local Universe \citep[e.g.,][]{bhardwaj+21_m81}. CHIME/FRB Outriggers addresses this limitation by improving CHIME's localization precision to 50-mas via VLBI between CHIME and an array of three outrigger stations spread across North America \citep[see Figure~\ref{fig:outrigger};][]{leung+21,lanman+24,leung+25,andrew+25}. Wide-field optical surveys like the Panoramic Survey Telescope and Rapid Response System Survey \citep[Pan-STARRS;][]{ps1} and the DESI Legacy Imaging Surveys \citep[hereafter the Legacy Surveys;][]{dlis} fully cover the CHIME/FRB observing footprint, providing readily available galaxy catalogs for PATH-based host associations of outrigger-localized FRBs. With the full array now operational \citep[e.g.,][]{rbfloat}, the project is expected to associate hundreds of FRB host galaxies per year, increasing the number of high-probability hosts to greater than one thousand in the near future. Moreover, several hundred FRBs have been localized during the Outriggers commissioning phase, yielding large (${>}1''$), elliptical partial-array localizations \citep[e.g.,][]{kko_catalog,curtin+26}. PATH's performance for such localizations remains largely unexplored.

One way to probe PATH's effectiveness across different observational regimes is through simulations of host-association scenarios. The original PATH paper \citep{path} included proof-of-concept Monte Carlo simulations, distributing localized FRBs into galaxies in the Cosmic Evolution Survey Deep Field catalog \citep[COSMOS;][]{cosmos} and running PATH on a magnitude-limited cut of the same catalog to quantify association rates for different assumed priors and optical imaging depths. However, these simulations were limited in that they: did not take into account the redshift selection of the radio survey when placing FRBs in hosts; assumed localization sizes smaller than $1^{\prime\prime}$; restricted galaxy magnitudes to $m_r > 20$ (excluding the brightest, nearest galaxies); and set the prior on unseen hosts to zero in most scenarios. \cite{seebeck+21} extended this analysis using galaxies from the Millennium simulation \citep{millenium_sim}, focusing on the effect of varying $P(U)$ for arcsecond-level localizations under the idealized assumption that FRB progenitors track either star formation or stellar mass.

In this paper, we expand upon these previous efforts by developing a flexible simulation framework to empirically characterize PATH's performance and biases for a given FRB experiment as a function of host magnitude, localization size, galaxy catalog depth, galactocentric offset distribution, and different prior assumptions. We are particularly motivated to explore host associations made in the commissioning phases of the CHIME/FRB Outriggers project, as each outrigger is built and progressively smaller localizations are achieved \citep{outriggers_overview}. In Section~\ref{sec:path_review}, we review the PATH framework to define common context and terminology, including PATH's priors and likelihoods. In Section~\ref{sec:simulation_framework}, we describe the details of the simulation framework. We describe simulation results in Section~\ref{sec:results_discussion}, and we summarize our main takeaways and conclusions in Section~\ref{sec:conclusions}. Throughout the manuscript, we use a $\Lambda$CDM cosmology, with cosmological parameters as reported by \cite{planck18}\footnote{Specifically the parameters listed in the ``TT, TE, EE + lowE + lensing + BAO'' column in Table 2.}. The code and queried catalogs used in this work are available with documentation in the \texttt{astropath} GitHub repository\footnote{See \href{https://astropath.readthedocs.io/en/latest/simulations.html}{https://astropath.readthedocs.io/en/latest/simulations.html}}.

\section{Review of PATH}\label{sec:path_review}

Here we describe the configuration of the PATH framework as it is typically applied in FRB astronomy. For a more complete description, see \cite{path} or the \texttt{astropath} codebase on GitHub\footnote{\href{https://github.com/FRBs/astropath}{https://github.com/FRBs/astropath}, commit \texttt{5ebcfa1}, 2026-11-03.}.

\begin{figure*}
    \centering
    \includegraphics[width=0.75\textwidth]{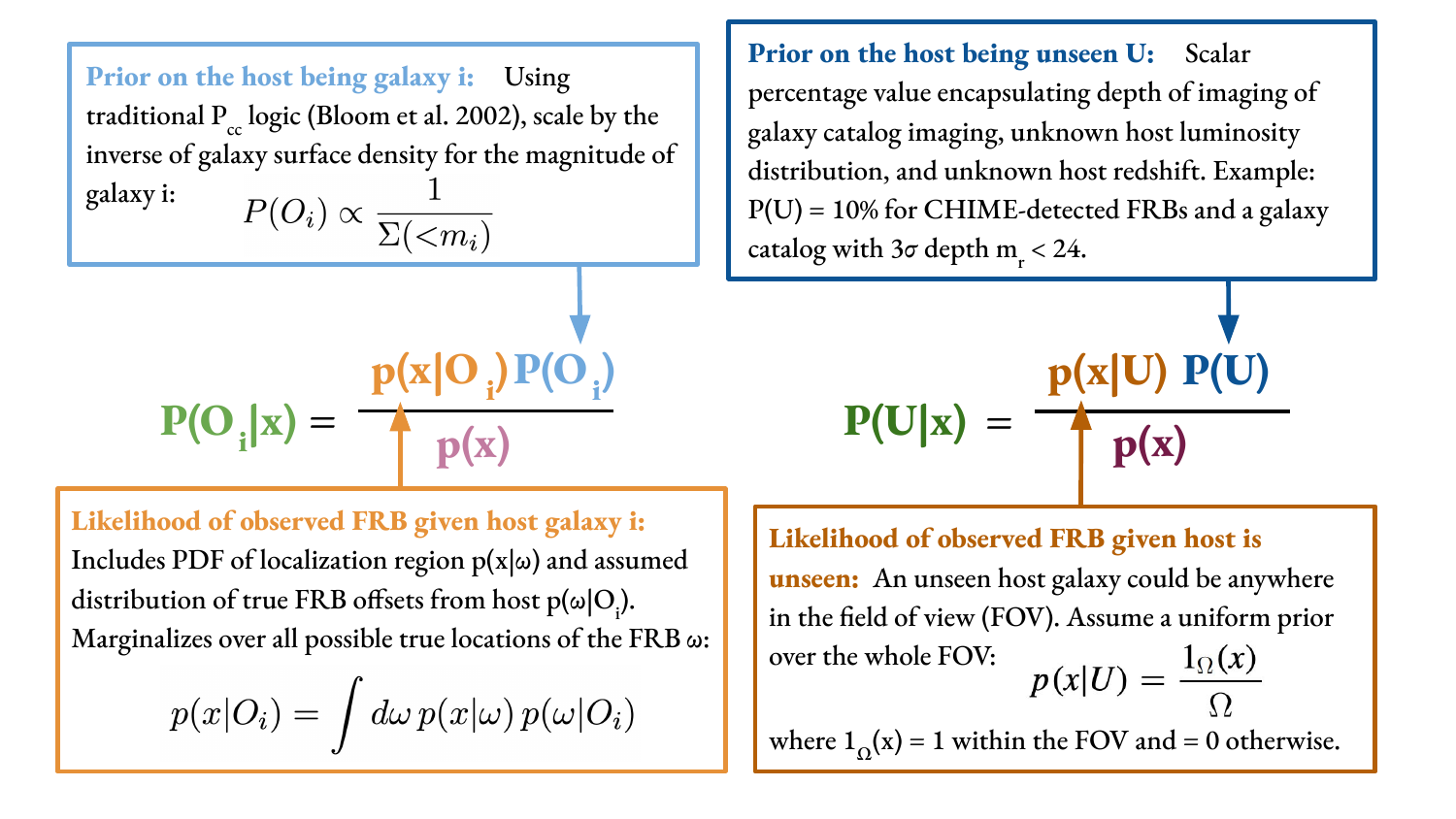}
    \caption{A quick reference for the ingredients used in the PATH host association framework. $P(O_i{\mid}x)$ is the probability that an FRB with observables $x$ came from galaxy $i$. $P(U{\mid}x)$ is the probability that the true FRB host is unseen in the galaxy catalog that is being used for association. Each prior and likelihood is described in more detail in Section~\ref{sec:path_review}.} \label{fig:path_review}
\end{figure*}

In the exercise of host association, we are given a catalog of galaxies of limited observing depth and an FRB that either comes from one of these galaxies, or from a galaxy that is unseen (not detected) in the given catalog\footnote{There are also more exotic FRB progenitor theories, like those involving cosmic strings \citep[e.g.,][]{brandenberger+17,ye+17}, which predict that some fraction of FRBs might be produced outside of the confines of a galaxy (truly hostless). These theories are not accounted for in the current PATH formulation.}. Let $O_i$ represent the event that the FRB originates from galaxy $i$ and let $U$ represent the event that the true host of the FRB is unseen in the catalog. Given a vector $x$ representing the observed properties of the FRB (e.g., the localization region), PATH then uses Bayes' rule to calculate the posterior probability that the FRB came from each galaxy $i$, $P(O_i{\mid}x)$, and the posterior probability that the FRB's host is unseen, $P(U{\mid}x)$, such that 
\begin{equation}
    \smm_i \pox + \pux = 1 \,.
\label{eqn:norm}
\end{equation}
In FRB literature thus-far, a $P(O_i{\mid}x) > 90\%$ is considered a ``confident'' association to galaxy $O_i$ \citep[e.g.,][]{kko_catalog}. Figure~\ref{fig:path_review} provides a quick reference for the assumed likelihoods and priors in this Bayes' calculation. Here we review each component:
\begin{itemize}
    \item \textit{$P(O_i)$, Prior on the host being galaxy $i$:} What prior knowledge can we use to constrain whether a given galaxy is the host? So far, FRBs have been localized to host galaxies with a wide array of properties \citep[e.g.,][]{gordon+23}. Thus, the ideal prior would be as agnostic to host galaxy type as possible, while still being discerning. By default, PATH uses an ``inverse magnitude'' prior that down-weights the association probability of fainter galaxies, based on their number density on-sky: $P(O_i) \propto 1 / \Sigma ({<}m_i)$, where $\Sigma ({<}m_i)$ is the observed number density of galaxies brighter than the magnitude $m_i$ of galaxy $O_i$ (with galaxy number densities derived from \citealt{driver+16}). This is the same probability of chance coincidence ($P_{cc}$) logic that has been used in GRB host association for over two decades \citep{bloom+02}. Although FRB PATH analyses have typically been conducted in $r$-band, \cite{driver+16} provides number counts in different bands that could be used to calibrate the inverse magnitude prior extending into the infrared. An alternative ``identical'' prior is also available, which applies an equal prior probability to all galaxies regardless of magnitude.

    \item \textit{$p(x{\mid}O_i)$, Likelihood of observed FRB given host is galaxy $i$:}\footnote{Although the phrasing here is intuitive, it is slightly misleading. \cite{bayesian_guidance} emphasizes that the likelihood is more properly conceptualized as a function of the parameters ($O_i$, in this case), given a fixed data measurement ($x$).} This likelihood term encapsulates information from the spatial coincidence between the localization and the candidate host galaxy $i$. The observed FRB localization, $x$, is a measurement of the true FRB position, $\omega$, with an associated uncertainty. The probability density function (PDF) of the localization region, $p(x{\mid}\omega)$, is weighed against a model of the probable distribution of true FRB offsets within the host galaxy, $p(\omega{\mid}O_i)$, by marginalizing over all possible locations of the FRB:
    \begin{equation}
        p(x{\mid}O_i) = \int d\omega \, p(x{\mid}\omega)\,p(\omega{\mid}O_i) \,.
    \end{equation}
    Although the underlying observed FRB offset distribution is uncertain, by default PATH assumes a normalized exponential radial drop-off from the host galaxy center: $p(\omega{\mid}O_i) \propto e^{-\theta / (\phi / n)}$ where $\theta$ is the radial angular offset, $\phi$ is the radius of the galaxy, and $n$ is a ``scale'' value typically set at $n{=}2$. In other words, PATH assumes FRBs follow the bulk stellar light profile of a galaxy, and are more likely to occur in the center of a galaxy compared to the outskirts. This prior assumption is motivated by the offset distribution of FRBs that have been confidently associated with CRAFT ICS so far \citep[see Figure~6 in][]{shannon+25}.\footnote{The FRB offset prior distribution can, in principle, be changed to any arbitrary function. In addition to the exponential model, the current iteration of PATH contains built-in options for a ``uniform'' and ``core'' model. See Section~4.3 of \cite{path} or the \href{https://astropath.readthedocs.io/en/latest/offset_function.html}{\texttt{astropath} documentation}.} A caveat is PATH currently assumes that galaxies are circles defined by a single radius, $\phi$, rather than ellipses.
    
    \item \textit{$P(U)$, Prior on the host being unseen:} What is the probability that the FRB host galaxy is unseen in the galaxy catalog? A galaxy is considered ``unseen'' when it has a sufficiently high redshift or sufficiently low intrinsic luminosity that it falls below the detection limit of the galaxy catalog. This value is difficult to determine, as it encompasses complex and uncertain properties like the depth of the galaxy catalog, the intrinsic luminosity distribution of FRB host galaxies, and the detected redshift distribution of the FRB radio survey. Typical values used in literature tend to vary between $0{-}20$\% depending on the galaxy catalog depth \citep[e.g.,][]{law+24,shannon+25,kko_catalog}. We describe a method for estimating $P(U)$ from our simulation framework in Section~\ref{sec:calibrating_PU}.
    
    \item \textit{$p(x{\mid}U)$, Likelihood of observed FRB given host is unseen:} This likelihood represents a PDF of the FRB location given that the host is unseen in the galaxy survey. Since an unseen FRB host could be located anywhere, this likelihood is taken to be uniform over the field of view of the galaxy catalog:
    \begin{equation}
        p(x{\mid}U) = \frac{1_{\Omega}(x)}{\Omega}
    \end{equation}
    where $1_{\Omega}(x)$ is equal to $1$ if $x$ is within the field of view and $0$ otherwise, and $\Omega$ normalizes the PDF.
\end{itemize}
Finally, $p(x)$ is the evidence, a normalizing constant that ensures that the posterior probabilities sum to unity. In the default PATH framework, the priors are also normalized such that $\sum_i P(O_i) = 1 - P(U)$. For more discussion of this prior normalization step, see Section~2.3 of \cite{james+26} or Appendix~\ref{app:mag_prior}.

Notably, the default PATH framework does not incorporate an FRB's dispersion measure (DM). However, \cite{james+26} recently extended PATH to construct DM-informed priors by combining the redshift distribution implied by an FRB's DM, $\rm P(z|DM)$, with models for the apparent magnitude distribution of FRB hosts as a function of redshift, $\rm P(m|z)$. Future iterations could include more FRB observables (e.g., scattering) or information about FRB host galaxies (e.g., star formation rate, stellar mass, metallicity).

\section{Simulation Framework} \label{sec:simulation_framework}
The goal of these simulations is to use a Monte Carlo approach to recreate the host association scenario for a given FRB experiment as accurately as possible, encompassing relevant aspects from both the FRB-detecting survey and the galaxy catalog observing strategy. In short, the recipe is as follows:
\begin{enumerate}
    \item \textit{Simulating FRBs from a Radio Survey:} Using the observed DM distribution and the $z$-DM relation \citep[e.g.,][]{macquart+20,james+22_zdm}, sample a single FRB redshift as detected by a particular FRB experiment. Sample an absolute $r$-band magnitude, $M_r$, from the intrinsic luminosity distribution of FRB host galaxies that have been confidently associated to-date, and scale by the modeled redshift to derive a host apparent magnitude, $m_r$.
    \item \textit{Distributing FRBs in Host Galaxies:} Selecting from existing wide-field galaxy catalogs covering a range of magnitudes, place the FRB in a host galaxy on-sky matching the derived $m_r$. Offset the FRB from the host galaxy center by sampling from an assumed true FRB host offset distribution, $p(\omega{\mid}O_i)$. Simulate an observed position and uncertainty based on the localization capabilities of the FRB experiment. 
    \item Repeat steps 1$+$2 $N_{\rm{FRB}}$ times to derive a sample of simulated localizations. In this work, we choose $N_{\rm{FRB}} = 100{,}000$. 
    \item \textit{Running PATH:} Run the PATH framework on each localization using a chosen galaxy catalog of limited imaging depth.
\end{enumerate}
The result of the simulation is a distribution of scenarios as a function of all modeled parameters (i.e., localization, FRB offset, host candidate magnitude) and PATH outputs (i.e., $P(O_i{\mid}x)$, $P(U{\mid}x)$) that can be used to quantify PATH's performance and biases for a particular FRB experiment and set of prior assumptions. A key difference between our simulations and those from \cite{path} and \cite{seebeck+21} is our use of real wide-field optical surveys. We place FRBs in galaxies spanning the wide range of host magnitudes expected from the CHIME/FRB survey ($10 < m_r < 28$) using a combination of the Siena Galaxy Atlas 2020 \citep[SGA20;][]{sga20}, Pan-STARRS, the Legacy Surveys, and the Hyper Suprime-Cam Subaru Strategic Program \citep[HSC-SSP;][]{hsc_pdr3}. Overlapping sections of Pan-STARRS ($m_r < 22$) and the Legacy Surveys ($m_r < 24$) are then used to run PATH, realistically simulating the effects of limited survey depth and on-sky galaxy clustering. 

In this section, we describe how each of the steps listed above are implemented in detail for the CHIME/FRB Outriggers survey. For more information about how these steps are implemented in code, see the \href{https://astropath.readthedocs.io/en/latest/simulations.html}{\texttt{Simulations}} section of the \texttt{astropath} repository documentation.

\begin{figure*}
    \centering
    \includegraphics[width=.9\textwidth]{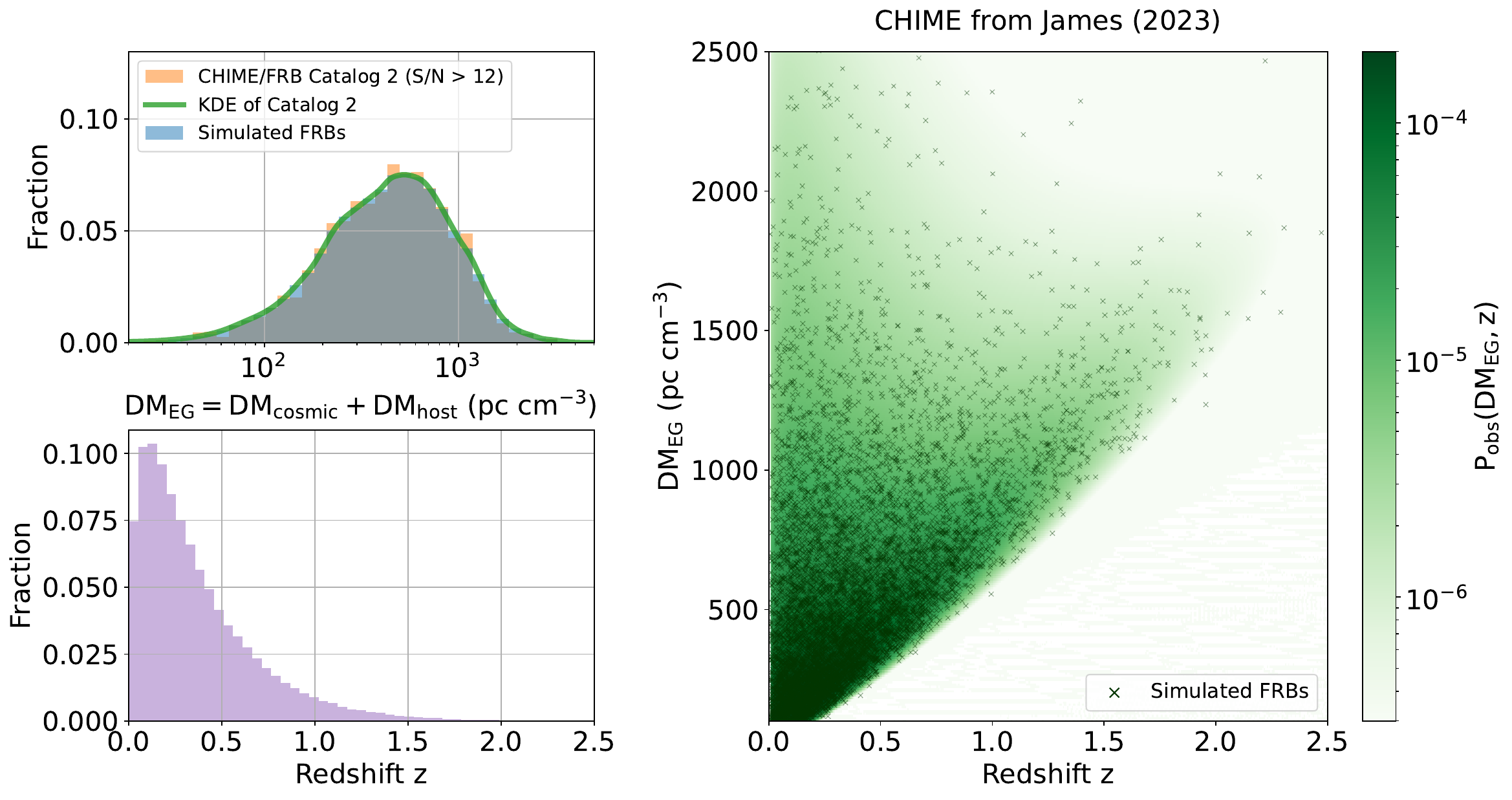}
    \caption{Simulated extragalactic DMs and redshifts for $100{,}000$ FRBs detected by the CHIME/FRB Outriggers experiment, as described in Section~\ref{sec:simulating_frbs_from_radio_survey}. (top left) The orange histogram shows the extragalactic DM distribution for FRBs in the second CHIME/FRB catalog \citep{chimefrbcatalog2} above the $S/N > 12$ threshold required to save the voltage data necessary for outriggers localizations. The green line is a kernel density estimation (KDE) of the catalog distribution. The blue histogram shows the distribution of simulated FRBs drawn from the KDE. (right) The predicted z-DM distribution observed by CHIME/FRB from \cite{james_chime}. The green x's show the sampled redshift for each simulated FRB extragalactic DM. (bottom left) A 1D histogram of the simulated redshifts.} \label{fig:frb_props}
\end{figure*}

\begin{figure*}
    \centering
    \includegraphics[width=.8\textwidth]{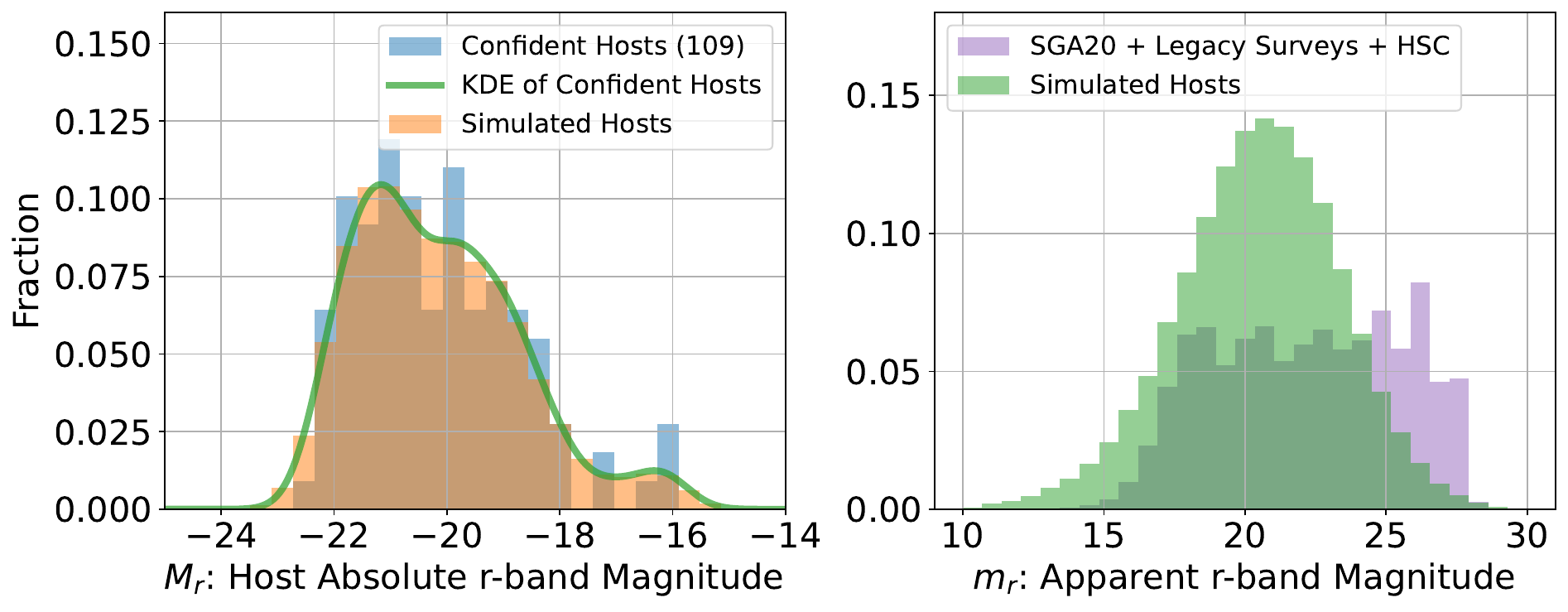}
    \caption{Simulated distributions of absolute $r$-band magnitudes, $M_r$, and apparent magnitudes, $m_r$ for $100{,}000$ FRBs detected by the CHIME/FRB Outriggers experiment, as described in Section~\ref{sec:simulating_frbs_from_radio_survey}. (left) In blue is the extinction-corrected $M_r$ distribution for $109$ confidently-associated FRB hosts. The green line shows a kernel density estimation (KDE) of this distribution. In orange is the distribution of simulated FRB hosts drawn from the KDE. (right) In green is the $m_r$ distribution for CHIME/FRB hosts after the sampled $M_r$ values from the left-hand panel are scaled to the simulated redshifts in Figure~\ref{fig:frb_props}. In purple is the $m_r$ distribution for the catalog of potential host galaxies combined from the SGA20, Pan-STARRS/Legacy, and HSC-SSP surveys as described in Section~\ref{sec:placing_frbs_in_host_galaxies}.} \label{fig:Mr_dist}
\end{figure*}

\subsection{Simulating FRBs from a Radio Survey} \label{sec:simulating_frbs_from_radio_survey}

First, we derive DMs for our simulated FRBs using the distribution of extragalactic DMs ($\rm DM_{EG}$) for FRBs in the second CHIME/FRB catalog \citep{chimefrbcatalog2} with \texttt{bonsai} detection $\rm{S/N} > 12$, the threshold used for triggering raw voltage data at all outrigger sites \citep{outriggers_overview}. We estimate a continuous probability density from our observed sample of $\rm DM_{EG}$ in logarithmic space using Gaussian kernel density estimation (KDE) from the \texttt{scipy}\footnote{Using \texttt{scipy} version 1.7.3 and the default bandwidth selected by the \texttt{gaussian\_kde} function.} package. For each FRB, we randomly sample a $\rm DM_{EG}$ from the KDE, and then use the probability distribution of DM and redshift, $\rm p_{obs}(DM_{EG},z)$, from \cite{james_chime} to sample a corresponding redshift. This is accomplished using the \texttt{ZDM}\footnote{\href{https://github.com/FRBs/zdm/tree/main}{https://github.com/FRBs/zdm/tree/main}, version: \texttt{0.2.dev159+gb7374ea.d20220114}, date accessed: 01-12-2024} codebase \citep{zdm_repo}. In this framework, \cite{james_chime} models the CHIME/FRB $z$-DM distribution accounting for radio selection biases from CHIME's beam sensitivity and the response of the FRB detection algorithm (\texttt{bonsai}) as a function of burst DM, spectral characteristics, and temporal width \citep{injections}. This model also includes estimates of contributions to the FRB DM from the host galaxy ($\rm DM_{host}$) and redshift-dependent scatter in the cosmic DM ($\rm DM_{cosmic}$) from intervening halos.  After repeating this $N_{\rm{FRB}} = 100{,}000$ times, the resulting distribution of simulated DMs and redshifts is shown in Figure~\ref{fig:frb_props}. The vast majority ($92\%$) of CHIME-detected FRBs will be at $z < 1$ \citep[][]{shin+23,james_chime}.

Next, we construct an empirical absolute $r$-band magnitude, $M_r$, distribution from a compilation of confidently associated FRB host galaxies with measured redshifts and $r$-band magnitudes from literature. This set of $109$ hosts includes associations made using both PATH ($P(O_i|x) > 90\%$) and Pcc ($P_{cc} < 10\%$) methods and localizations from a wide array of instruments: the DSA-110 \citep[$39$ hosts;][]{ravi+19,ravi+23,law+24,sharma+24,connor+25}, ASKAP \citep[$34$ hosts;][]{gordon+23,leewaddell+23,gordon+24,shannon+25}, CHIME \citep[$26$ hosts;][]{bhardwaj+24,ibik+24,kko_catalog,shah+25,eftekhari+25}, the EVN \citep[$3$ hosts;][]{marcote+20,kirsten+22,moroianu+26}, MeerKAT \citep[$4$ hosts;][]{caleb+23,rajwade+24,tian+24}, and the VLA \citep[$3$ hosts;][]{chatterjee+17,bhandari+22,niu+22}. The resulting extinction-corrected $M_r$ distribution is shown in the left panel of Figure~\ref{fig:Mr_dist}. Our procedure is similar to the simulation of $\rm DM_{EG}$: to derive host apparent magnitudes, we first convert the discrete $M_r$ histogram into a continuous probability density using a KDE. For each simulated FRB, we randomly sample an $M_r$ from the KDE, and then scale this value by the distance modulus\footnote{For the sake of simplicity, we do not take into account $k$-corrections when converting between absolute and apparent magnitudes at different simulated redshifts. Over half ($52\%$) of our simulated CHIME FRBs are at $z < 0.3$, where the $r$-band $k$-correction is approximately $\Delta m_r < 0.4$ \citep{chilingarian+10}. The primary impact will be an underestimate of $\Delta m_r > 1$ in the measured apparent magnitude when scaling $M_r$ to simulated redshifts $z > 0.5$. Future simulations could account for $k$-corrections more robustly by scaling spectra representative of FRB host galaxies to simulated redshifts, like the procedure in Section~3.4 of \cite{marnoch+23}.} to derive an apparent magnitude. The resulting apparent magnitude distribution for the CHIME/FRB survey is shown in the right panel of Figure~\ref{fig:Mr_dist}, spanning from $10 < m_r < 28$ and peaking around $m_r \sim 21$.

\subsection{Distributing FRBs in Host Galaxies} \label{sec:placing_frbs_in_host_galaxies}

Next, we distribute FRBs within real galaxies on-sky using existing wide-field optical surveys. First, we match FRBs to host galaxies according to the simulated apparent magnitude for each FRB. Since the derived apparent magnitude distribution is broad ($10 < m_r < 28$; Figure~\ref{fig:Mr_dist}), and optical surveys have both saturation and depth limits that constrain the brightest and faintest detectable sources, we construct a catalog of potential hosts from multiple surveys to cover the full range. Specifically, we use the Pan-STARRS1 $3\pi$ Survey \citep{ps1_3pi} or the Legacy Survey Data Release 8 (DR8\footnote{\href{https://www.legacysurvey.org/dr8/description/}{https://www.legacysurvey.org/dr8/description/}}) for the majority of hosts at intermediate magnitudes; the HSC-SSP public data release 3 (PDR3\footnote{See the \href{https://hsc-release.mtk.nao.ac.jp/doc/index.php/available-data__pdr3/}{HSC-SSP PDR3 data page}}) for unseen hosts fainter than the depth limit of Pan-STARRS or Legacy \citep{hsc_pdr3}; and the SGA20 catalog to obtain accurate parameters for extended, bright galaxies. 

\begin{figure}
    \centering
    \includegraphics[width=.45\textwidth]{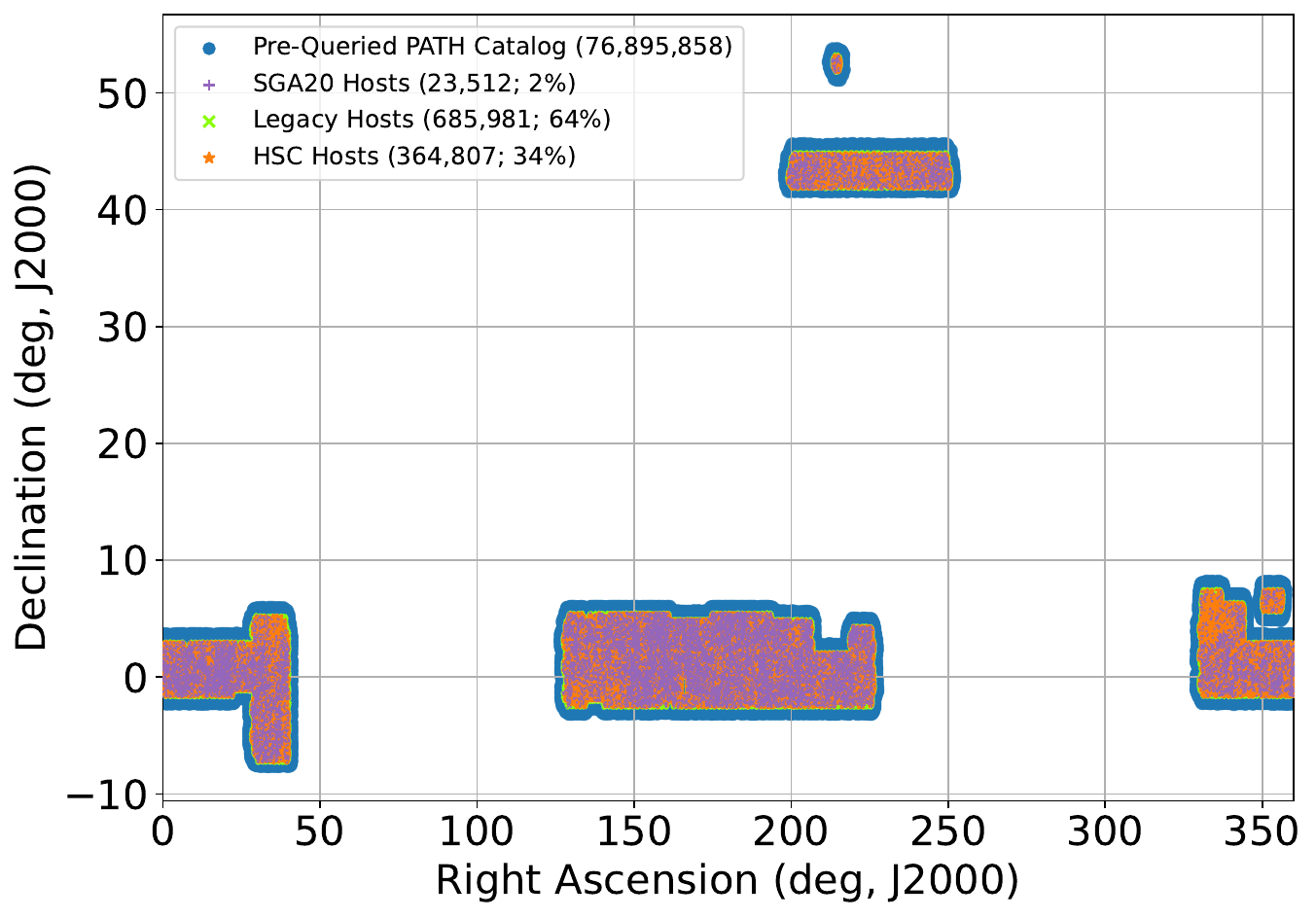}
    \caption{The sky distribution of potential simulated host galaxies from the SGA20, Pan-STARRS/Legacy, and HSC-SSP surveys. The blue circles indicate regions where we have pre-queried Pan-STARRS and the Legacy Survey for the purposes of running PATH on simulated host scenarios. The pre-queried PATH catalogs encompass the possible host catalogs with a $7$-arcminute buffer.} \label{fig:selected_hosts}
\end{figure}

In constructing this host catalog, we address several subtleties that arise when combining data from heterogeneous surveys. First, to realistically simulate the unseen host rate and spatial coincidences between galaxies across the entire magnitude range, all surveys must be sub-selected to cover the same footprint. Because unseen hosts come only from HSC-SSP, a host placed outside the HSC-SSP footprint is, by construction, never unseen. For example, if SGA20 galaxies are selected from a wide swath of the sky without corresponding HSC-SSP coverage, then simulated scenarios near an SGA20 galaxy would falsely have zero probability of having an unseen host. Thus, our simulations would artificially never recover scenarios where the true host is unseen but PATH picks a bright interloper. Due to the small number density of $m_r < 14$ galaxies on-sky, this footprint must also be large enough to encompass a representative sample of bright galaxies to act as potential hosts or interlopers. To meet these two criteria, we query all surveys across all four fields (AEGIS, Autumn, HECTOMAP, and Spring) of the ${\sim}1{,}300$\,deg$^2$ HSC-SSP Wide $r$-band footprint. This footprint has the benefit of reaching an HSC-SSP PDR3 $5\sigma$ limiting magnitude of $m_r = 26.5$ \citep[with a sparse tail of fainter detections extending to $m_r{\sim}28$, see Table 1 in][]{hsc_pdr3}, while also falling completely within the footprints of Pan-STARRS and the Legacy Surveys. Figure~\ref{fig:selected_hosts} shows the spread of resulting possible hosts across the northern sky.

For each survey, we query the basic source properties necessary for placing FRBs in host galaxies and running PATH: right ascension, declination, $r$-band magnitude, and half-light radius. We also query a variety of fields pertaining to data quality and source morphology to facilitate catalog cleaning steps. For a detailed description of our catalog creation process, see Appendix~\ref{app:catalog_creation}. In short, we use parameters that quantify the extendedness and surface brightness of a source to cut stars from our host sample (e.g., $\texttt{r\_extendedness\_value} > 0.5$ for HSC). A particularly nefarious failure mode of automated source-fitting algorithms is ``galaxy shredding,'' where errors in the deblending process can cause bright, extended galaxies to be split into multiple overlapping sources \citep[e.g.,][]{gagliano+21,sga20}. We remove these shreds from our catalog via cuts on parameters quantifying the amount of shared flux between sources (e.g., $\texttt{fracflux\_r} < 0.5$ for the Legacy Surveys), and by pruning spurious sources overlapping with SGA20 galaxies. Finally, we spatially cross-match and remove any duplicate objects between the surveys, preferentially keeping duplicate entries from SGA20 first, then Pan-STARRS or the Legacy Surveys, then HSC-SSP. 

Differences in the automated source-fitting algorithms between the Pan-STARRS and Legacy Surveys can occasionally lead to very different measurements of RA/Dec and angular size for the same galaxy \citep[for more discussion see Section~2.4 of][]{gagliano+21}. Any discrepancies between the catalogs will undermine the accuracy of simulations that rely on comparing the ``true'' host properties from Pan-STARRS to those of PATH candidates identified in the Legacy Surveys, or vice-versa. To mitigate the impact of these differences, we make two separate host catalogs: one using only Pan-STARRS to place FRBs in intermediate-magnitude galaxies, and one using only the Legacy Surveys. As discussed in Section~\ref{sec:running_path}, a simulation using Pan-STARRS as the input PATH galaxy catalog is run on the simulated hosts derived using Pan-STARRS, and the same for the Legacy Surveys. 

To reduce the size of the resulting catalogs in memory, we randomly subsample to cap each 1-magnitude bin at $100{,}000$ galaxies across magnitudes $17 < m_r < 28$. The resulting combined host catalogs each comprise $1.1$ million galaxies with magnitudes ranging over $10 < m_r < 28$, as shown in the right panel of Figure~\ref{fig:Mr_dist}. We make these combined catalogs of possible hosts available in our code release\footnote{See Step~2 in \href{https://astropath.readthedocs.io/en/latest/simulations.html}{\texttt{Simulations}} section of the \texttt{astropath} repository documentation}. Ideally, each simulated FRB is placed in the galaxy from the host catalog that is closest in apparent magnitude without duplicating host assignments. However, while the sky area covered by the HSC-SSP Wide footprint is substantial, the number of galaxies at $m_r < 14$ is still only ${\sim}840$. Since a simulation of $N_{\rm{FRB}} = 100{,}000$ CHIME-detected FRBs requires ${\sim}1{,}800$ hosts with $m_r < 14$, a small fraction of bright hosts are used to host multiple simulated FRBs.

Once a mock FRB is associated with a host on a global scale, it must then be placed \textit{within} the host. First, we simulate the true offset of the FRB from the center of the host galaxy by randomly sampling from a chosen distribution. For most simulations in this paper, we adopt a distribution that is consistent with PATH's default assumption of a normalized exponential drop off from the host galaxy center: $p(\omega{\mid}O_i) \propto e^{-\theta / (\phi / 2)}$, where $\theta$ is the radial angular offset and $\phi$ is the half-light radius of the galaxy. In addition, we complete one run with a uniform distribution out to $\theta/\phi = 8$.

Finally, an observed FRB localization is simulated as an additional offset from the true FRB position, sampled from the PDF of an elliptical Gaussian localization region defined by the semi-major axis (\texttt{a}, in arcsec), the semi-minor axis (\texttt{b}, in arcsec), and the position angle (\texttt{PA}, in degrees East of North). We simulate localization regions for the CHIME/FRB Outriggers array as each Outrigger station was commissioned in sequence: first {\kkoname} (KKO), then the Green Bank Observatory (GBO), then Hat Creek Radio Observatory (HCRO; see Figure~\ref{fig:outrigger}). Specifically, the $1\sigma$ localization precision of the combined array improves from approximately $25'' \times 25''$\footnote{This is the median localization size from the first CHIME/FRB baseband catalog \citep{basecat1}.} (CHIME-only) to $2'' \times 25''$ (CHIME-KKO) to $50\,\rm{mas} \times 15''$ (CHIME-KKO-GBO) to $50\,\rm{mas} \times 100\,\rm{mas}$ (CHIME-KKO-GBO-HCRO, or ``full-array''). Henceforth, we refer to these localizations throughout the paper in shorthand according to the combined stations: ``C'' for CHIME-Only, ``CK'' for CHIME-KKO, ``CKG'' for CHIME-KKO-GBO, and ``CKGH'' for CHIME-KKO-GBO-HCRO, as visualized in Figure~\ref{fig:sim_pdf} and listed in Table~\ref{tab:sims}. We also simulate a generic arcsecond-level localization, similar to the typical localization from CRAFT ICS or the DSA-110.

\subsection{Running PATH}\label{sec:running_path}
Next, we run PATH on all $100{,}000$ simulated localization scenarios using Pan-STARRS and the Legacy Surveys. As each PATH run is independent, this constitutes an embarrassingly parallel computational load. We use the \texttt{multiprocessing} Python module to distribute the work as asynchronous subprocesses over multiple cores. 

To reduce PATH run latency, we pre-query the Pan-STARRS and Legacy Survey object catalogs over the HSC-SSP Wide footprint plus a 7-arcminute margin, enabling efficient simulation of a range of localization sizes. For Pan-STARRS, we query the $3\pi$ Survey and use the steps described in Section~\ref{sec:placing_frbs_in_host_galaxies} to clean the catalog and remove stars (see Appendix~\ref{app:catalog_creation} for more details). We do the same for the Legacy Surveys DR8. For each catalog, we obtain measurements of right ascension, declination, $r$-band magnitude, and angular size fields to use as inputs into PATH. The resulting total catalogs contain $10.6$ million and $76.9$ million objects for Pan-STARRS and the Legacy Surveys, respectively. These pre-queried catalogs are available for use with our code release\footnote{See Step~3 in \href{https://astropath.readthedocs.io/en/latest/simulations.html}{\texttt{Simulations}} section of the \texttt{astropath} repository documentation}.

{\setlength{\tabcolsep}{4pt}  
\begin{deluxetable*}{lcccccccc}[t]
\tabletypesize{\footnotesize}
\tablewidth{\textwidth}
\caption{Details for each simulation presented in this paper, including the simulated localization sizes, host offset distributions, assumed priors, and galaxy survey used when running PATH. Localization position angles (PA) are measured east of north. When multiple values are presented in a column, a simulation is run for each combination of values.
\label{tab:sims}}
\tablecolumns{9}
\tablehead{
Label & \multicolumn{3}{c}{Localization}  &  \multicolumn{2}{c}{Host Offset, $p(\omega{\mid}O_i)$} &  Magnitude Prior &  Unseen Prior & PATH Survey \\
 & \texttt{a} ($^{\prime\prime}$) & \texttt{b} ($^{\prime\prime}$) & \texttt{PA} ($^{\circ}$) & \texttt{Simulated} & \texttt{Prior} & $P(O_i)$ & $P(U)$ & 
}
\startdata
default-C       & 25  & 25   & 0  & exp  & exp & inverse   & 0.10, 0.30 & Legacy Surveys, Pan-STARRS \\
default-CK      & 25  & 2    & 12 & exp  & exp & inverse   & 0.10, 0.30 & Legacy Surveys, Pan-STARRS \\
default-CKG     & 15  & 0.05 & 5  & exp  & exp & inverse   & 0.10, 0.30 & Legacy Surveys, Pan-STARRS \\
default-1arcsec & 1   & 1    & 0  & exp  & exp & inverse   & 0.10, 0.30 & Legacy Surveys, Pan-STARRS \\
default-CKGH    & 0.1 & 0.05 & 10 & exp  & exp & inverse   & 0.10, 0.30 & Legacy Surveys, Pan-STARRS \\
\hline
mismatch-CKGH   & 0.1 & 0.05 & 10 & unif & exp & inverse   & 0.10 & Legacy Surveys \\
\hline
ident-C         & 25  & 25   & 0  & exp  & exp & identical & 0.10 & Legacy Surveys \\
ident-CK        & 25  & 2    & 12 & exp  & exp & identical & 0.10 & Legacy Surveys \\
ident-CKG       & 15  & 0.05 & 5  & exp  & exp & identical & 0.10 & Legacy Surveys \\
ident-1arcsec   & 1   & 1    & 0  & exp  & exp & identical & 0.10 & Legacy Surveys \\
ident-CKGH      & 0.1 & 0.05 & 10 & exp  & exp & identical & 0.10 & Legacy Surveys \\
\hline
PU-C            & 25  & 25   & 0  & exp  & exp & inverse   & 0--1 & Legacy Surveys \\
PU-CK           & 25  & 2    & 12 & exp  & exp & inverse   & 0--1 & Legacy Surveys \\
PU-CKG          & 15  & 0.05 & 5  & exp  & exp & inverse   & 0--1 & Legacy Surveys \\
PU-1arcsec      & 1   & 1    & 0  & exp  & exp & inverse   & 0--1 & Legacy Surveys \\
PU-CKGH         & 0.1 & 0.05 & 10 & exp  & exp & inverse   & 0--1 & Legacy Surveys \\
\enddata
\tablecomments{exp = exponential; unif = uniform.}
\end{deluxetable*}
}

\section{Results \& Discussion} \label{sec:results_discussion}

Using the infrastructure in Section~\ref{sec:simulation_framework}, we run many simulations for the CHIME/FRB outriggers host association scenario, changing the localization size ($p(x{\mid}\omega)$), magnitude prior ($P(O_i)$), assumed host offset distribution ($p(\omega{\mid}O_i)$), prior on the host being unseen ($P(U)$), and the optical survey used to run PATH. The setup for each of these simulations is summarized in Table~\ref{tab:sims}.

Here we introduce terminology that is used in analyzing the simulation results throughout the rest of this paper. First, the ``true host'' is the host galaxy determined in the simulation framework, whereas the ``best candidate'' is the galaxy that was chosen by PATH with the highest posterior probability $P(O_i|x)$. If we choose a $P(O_i|x)$ threshold to identify a ``confident'' host association, then we categorize three possible outcomes for each simulated FRB:
\begin{itemize}
    \item \textit{Correct Association (CA):} PATH has chosen the ``correct'' galaxy above the confidence threshold. The best candidate matches the true host and the $P(O_i|x)$ is above the confidence threshold.
    \item \textit{Incorrect Association (IA):} PATH has chosen the ``incorrect'' galaxy above the confidence threshold. The best candidate does not match the true host and the $P(O_i|x)$ is above the confidence threshold.
    \item \textit{Non-Association (NA):} The best candidate $P(O_i|x)$ is below the confidence threshold, regardless of whether the best candidate matches the true host. A ``confident'' association cannot be made.
\end{itemize}
An ideal algorithm would maximize correct associations and minimize incorrect associations and non-associations. In these simulations, we identify if PATH has chosen the correct galaxy by spatially cross-matching the best candidate and the true host.

\begin{figure*}
    \centering
    \includegraphics[width=1.\textwidth]{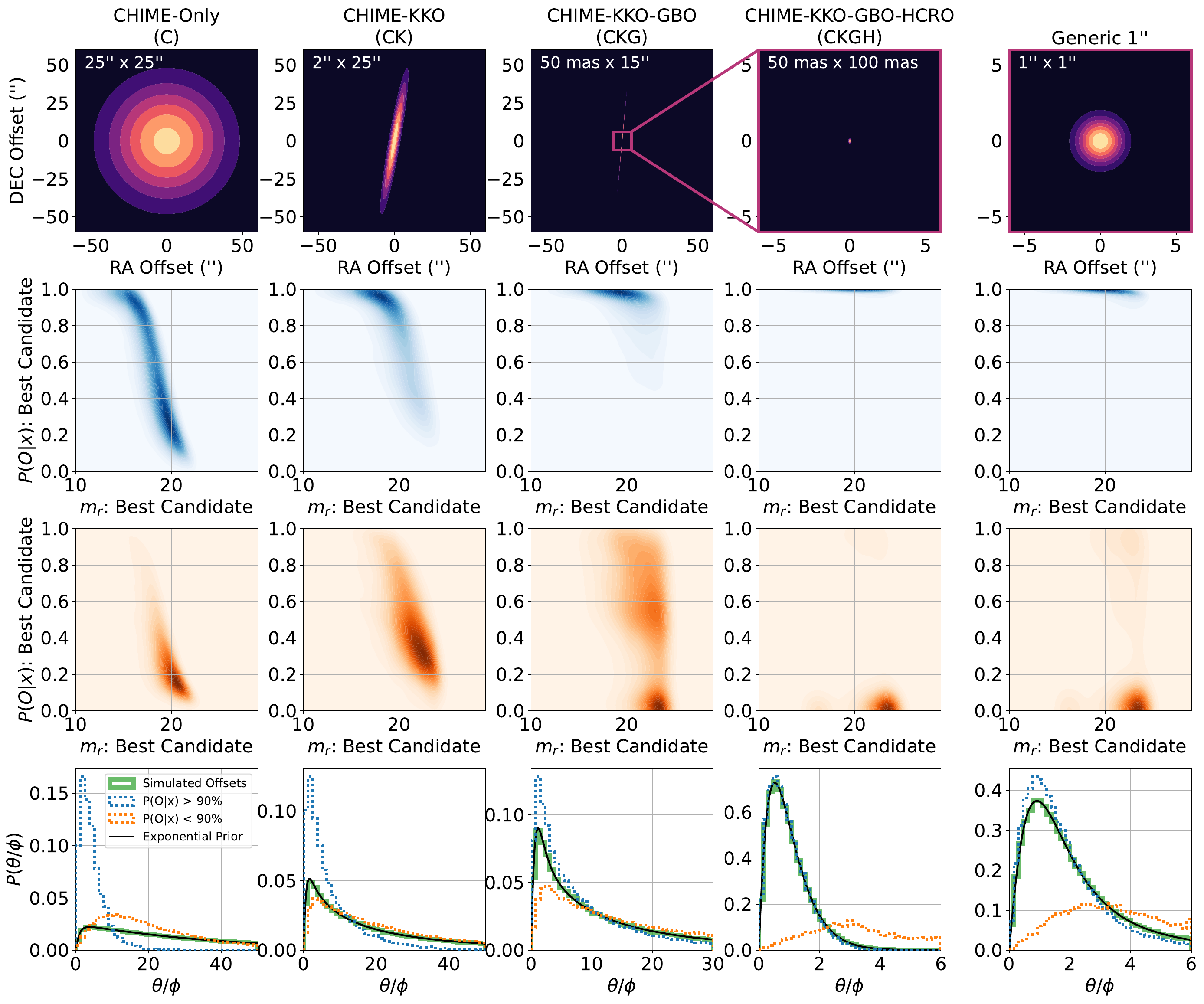}
    \caption{A summary of PATH's response for the ``default'' simulations in Table~\ref{tab:sims}, where each column corresponds to the results for a different localization region. (top row) The localization regions assumed for each simulation. (second row) $P(O_i|x)$ values assigned as a function of best candidate apparent magnitude for simulated events where PATH has assigned highest probability to the correct galaxy. (third row) Same as the second row, but for simulated events where PATH has assigned highest probability to the incorrect galaxy. (bottom row) The distribution of normalized galactocentric offsets. Note that offsets are measured as the separation between the galaxy and the center of the localization, and thus represent the exponential galactocentric offset distribution convolved with the localization region. Plotted separately are the true host offsets (solid green), the offsets for candidates with $P(O_i|x) > 90\%$ (dotted blue), and the offsets for those with $P(O_i|x) < 90\%$ (dotted orange). The exponential prior assumed by PATH, convolved with the localization offset, is shown as a solid black line.} \label{fig:sim_pdf}
\end{figure*}

Figure~\ref{fig:sim_pdf} provides a visual summary of results from the set of ``default'' simulations. These simulations serve as a best-case test for PATH's performance, where the simulated host offset distribution and unseen fraction exactly match PATH's prior assumptions. The prior assumptions in this set are those typically used in PATH analyses in the FRB field: an exponential offset distribution with a scale length of $\phi / 2$, an inverse magnitude prior, and an unseen host prior of $P(U) = 0.10$. Each column corresponds to the results for a different localization region. The rows summarize the distribution of $P(O_i|x)$ values as a function of candidate magnitude for correct and incorrect associations, as well as the recovered offset distribution for high-confidence associations. Table~\ref{tab:rates} lists the overall rate of correct associations, incorrect associations, and non-associations for a $P(O_i|x) > 90\%$ threshold as a function of localization size. Broadly, these initial results reveal an expected trend: PATH becomes more discerning with decreasing localization size. A smaller localization leads to an increased rate of correct associations (including to fainter host candidates), a decreased rate of non-associations, and a less biased offset distribution for confident associations. For all localizations, the incorrect association rate remains relatively low (${<}2\%$).

\begin{deluxetable}{cccc}
\tablewidth{0pt}
\tablecaption{Percentage of host association scenarios that result in a correct association (CA), incorrect association (IA), or non-association (NA) for a $P(O_i|x) > 90\%$ confidence threshold across different localization sizes in the ``default'' simulations (defined in Table~\ref{tab:sims}). Rows are sorted in order of decreasing localization size.
\label{tab:rates}}
\tablecolumns{4}
\tablehead{
 Label & CA Rate & IA Rate & NA Rate
 }
\startdata
  default-C  & $7\%$  & $1\%$ & $92\%$ \\
  default-CK & $25\%$  & $1\%$ & $74\%$ \\
  default-CKG & $55\%$  & $2\%$ & $43\%$ \\
  default-1arcsec  & $82\%$  & $1\%$ & $17\%$ \\
  default-CKGH  & $86\%$  & $1\%$ & $13\%$ \\
\enddata
\vspace{-1cm}
\end{deluxetable}

In the following sections, we examine these results in detail and summarize lessons learned in the application of PATH and the interpretation of its outputs (essentially, a prior sensitivity analysis; \citealt{bayesian_guidance}). As a road-map, here are the specific questions that we address:
\begin{itemize}
    \item \textit{Section~\ref{sec:calibrating_PU}, Estimating P(U):} How should we determine the value of the prior that the host is unseen, $P(U)$? What are the specific values for CHIME/FRB when using Pan-STARRS or the Legacy Surveys to run PATH? What is the effect of varying $P(U)$?
    \item \textit{Section~\ref{sec:posterior_calibration}, Posterior Calibration:} Are PATH's posterior probabilities properly calibrated? In other words, if my association has a $P(O_i|x) = 90\%$, will it be correct $90\%$ of the time?
    \item \textit{Section~\ref{sec:mag_bias}, Galaxy Magnitude Bias:} How is PATH biased against faint galaxies, as a function of CHIME/FRB Outriggers localization sizes? More generally, would it be better to use an ``identical'' prior instead of the standard ``inverse'' magnitude prior to reduce this bias?
    \item \textit{Section~\ref{sec:offset_bias}, FRB Offset Bias:} How is PATH biasing the observed galactocentric offset distribution for FRBs? Are we missing FRBs with large offsets?
    \item \textit{Section~\ref{sec:correcting_for_biases}, Strategies for Mitigating Biases:} How should we choose a threshold for determining a ``confident'' association? Is $P(O_i|x) > 90\%$ too stringent? Is $P(O_i|x) > 60\%$ too lax? Or would it be more effective to use the full distribution of PATH's posterior probabilities $P(O_i|x)$ to correct for biases in population-wide analyses?
\end{itemize}

\subsection{$P(U)$ Prior of an Unseen Host} \label{sec:calibrating_PU}
As described in Section~\ref{sec:path_review}, the prior on the host being unseen is a difficult quantity to determine, but it can have a significant impact on the confidence of host identifications using PATH (see the comparison of posterior probabilities between $P(U) = 0$ and $P(U) = 0.1$ for some CHIME-detected FRBs discussed by \citealt{ibik+24}). Conceptually, calculation of this prior comes down to determining the fraction of FRB hosts with apparent magnitudes above the galaxy catalog imaging limit: $P(U) = P(m > m_{\rm limit}) = N_{\rm unseen} / N_{\rm host}$. The difficulty comes in estimating the likely apparent magnitudes of detected hosts, which will depend on both the redshift distribution of the FRB survey and the intrinsic luminosity distribution of FRB host galaxies.

\begin{figure}
    \centering
    \includegraphics[width=.5\textwidth]{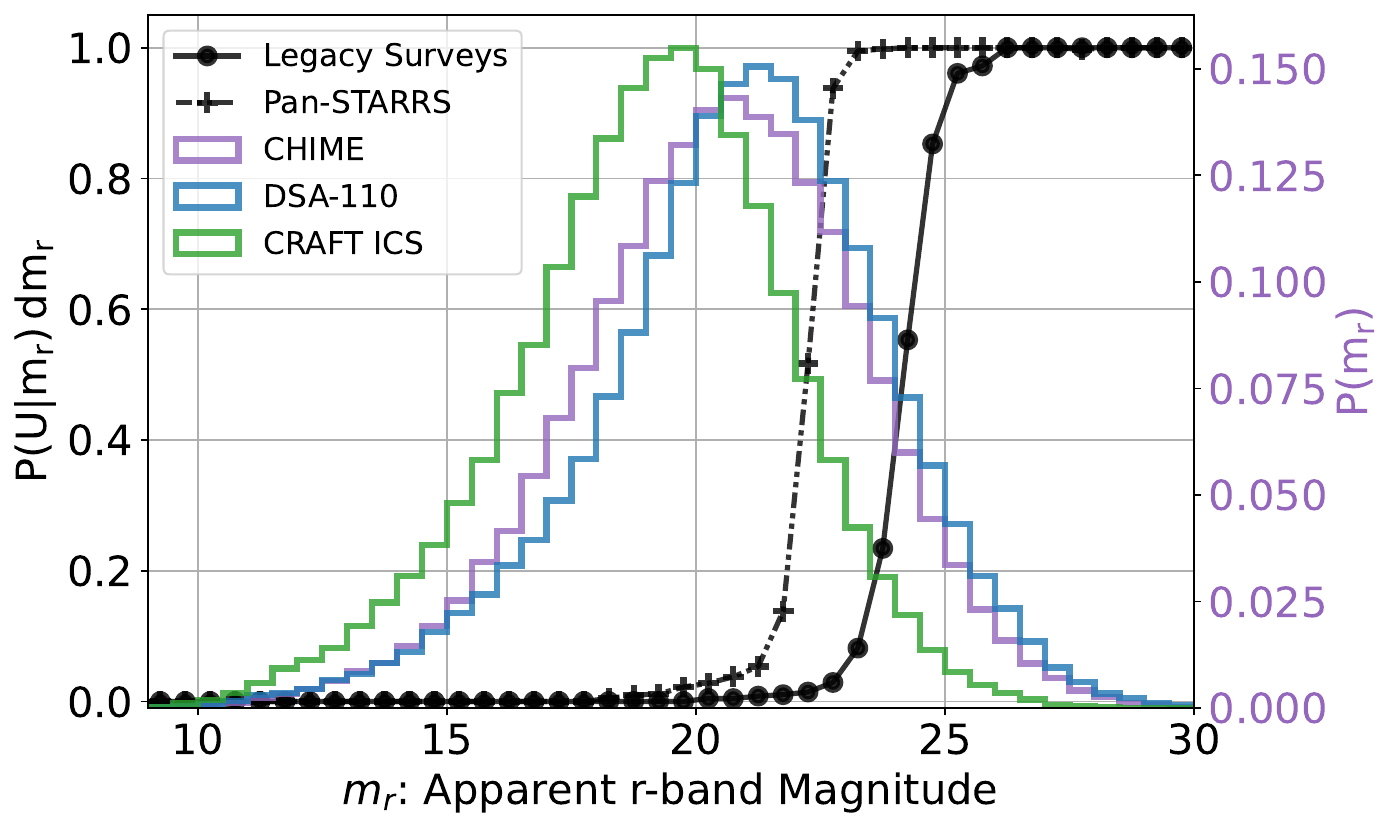}
    \caption{A visual demonstration of the estimation of $P(U)$, the prior probability that the host of an FRB is unseen in a galaxy catalog of limited imaging depth. The fraction of galaxies that are unseen in the catalog as a function of apparent magnitude, $p(U|m_r)\,dm_r$, is shown for the Legacy Surveys and Pan-STARRS as black solid and dash-dotted lines, respectively. The estimated apparent magnitude distributions of FRB hosts, $P(m_r)$ detected by CHIME/FRB, the DSA-110, and CRAFT ICS are over-plotted as purple, blue, and green solid lines. The value of $P(U)$ for a given survey and galaxy catalog can be calculated as: $P(U) = \int\,dm_r\,p_{\rm catalog}(U|m_r)\,P_{\rm survey}(m_r)$.} \label{fig:PU}
\end{figure}

\subsubsection{Estimating $P(U)$ for Different Surveys}

In our framework, we have seeded FRBs into hosts as faint as $m_r = 28$ based on the simulated CHIME/FRB apparent magnitude distribution (shown in Figure~\ref{fig:Mr_dist}) and queried shallower overlapping galaxy catalogs to use for running PATH (Pan-STARRS, $m_r < 22$, and the Legacy Surveys, $m_r < 24$). With this setup, we can calculate $P(U)$ for the population of CHIME-detected FRBs by spatially cross-matching seeded hosts to determine how many have a detected counterpart in Pan-STARRS/Legacy Surveys, $N_{\rm seen}$. The resulting prior on a CHIME/FRB host being unseen is then given by $P(U) = 1 - N_{\rm seen} / N_{\rm host}$. For the Pan-STARRS1 $3\pi$ Survey we find $P(U) = 0.30$, meaning $30\%$ of our simulated hosts have no detected counterpart in Pan-STARRS. For the deeper Legacy Surveys, we find $P(U) = 0.10$. 

Another way to think about this calculation is as a convolution of the differential unseen function $p(U|m_r)$ for a galaxy survey with the magnitude distribution for a given FRB survey telescope, $P(m_r)$. For example, Figure~\ref{fig:PU} shows the differential function for Pan-STARRS, $p_{\rm PS1}(U|m_r)$, and the Legacy Surveys, $p_{\rm Legacy}(U|m_r)$. Each bin shows what fraction of galaxies at that magnitude are unseen in the indicated survey. As expected, the number of unseen galaxies increases rapidly near the imaging limit of each survey. The magnitude distribution of CHIME/FRB, $P_{\rm CHIME}(m_r)$, is also plotted. The value of $P(U)$ for CHIME and Pan-STARRS can then be calculated as: $P_{\rm PS1}(U) = \int\,dm_r\,p_{\rm PS1}(U|m_r)\,P_{\rm CHIME}(m_r)$. This process can be repeated for any combination of FRB-detecting telescope and galaxy catalog. For example, using our framework to simulate $P(m_r)$ for DSA-110, we find $P_{\rm PS1}(U) = 0.35$ for Pan-STARRS and $P_{\rm Legacy}(U) = 0.13$ for the Legacy Surveys. For the deeper imaging conducted to identify hosts for CRAFT ICS \citep{shannon+25}, we calculate $P(U) = 0.01$ for a survey cutoff of $m_r < 25$. We summarize our recommended $P(U)$ values in Table~\ref{tab:PU}.

\begin{deluxetable}{cccc}[t]
\tablewidth{\textwidth}
\tablecaption{Recommended $P(U)$ values for different combinations of FRB survey and optical imaging depth. 
\label{tab:PU}}
\tablecolumns{4}
\tablehead{
 Survey & Pan-STARRS & Legacy Surveys & Deeper Imaging\\
 & $m_r < 22$ & $m_r < 24$ & $m_r < 25$}
\startdata
  CHIME/FRB  & 0.30  & 0.10 & 0.05 \\
  DSA-110  & 0.35  & 0.13 & 0.07 \\
  CRAFT ICS  & 0.13 & 0.03 & 0.01 \\
\enddata
\end{deluxetable}

\subsubsection{The Effect of Varying $P(U)$}

\begin{figure}
    \centering
    \includegraphics[width=.5\textwidth]{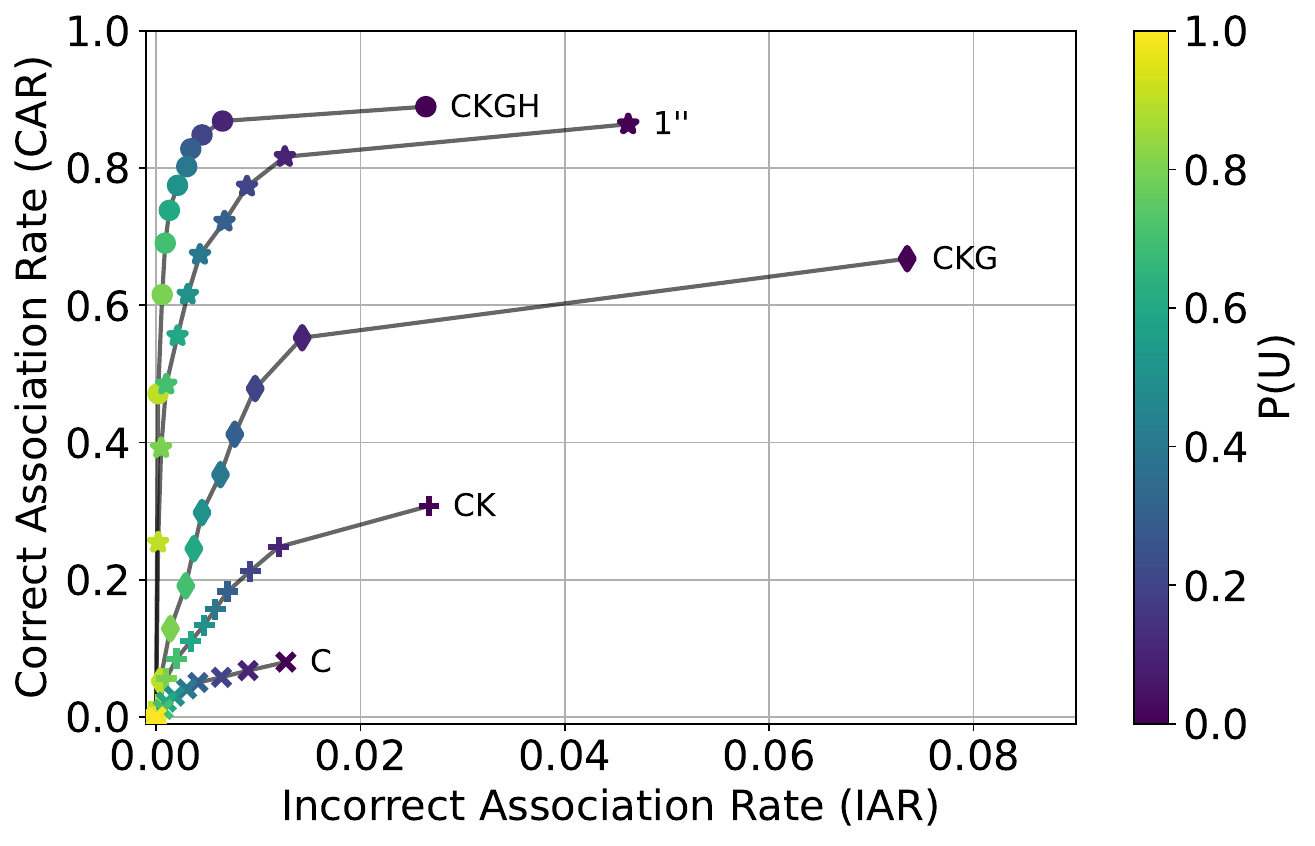}
    \caption{The effect of varying $P(U)$ and localization size on the overall rate of correct associations (CA) and incorrect associations (IA). Different symbols show the curves for different localization regions. $P(U)$ is varied from $0$ to $1$. Note that the incorrect association rate rapidly increases when $P(U) = 0$.} \label{fig:FP_TP_vs_PU}
\end{figure}

Next, we answer a more general question: how does varying $P(U)$ affect our correct and incorrect association rates? To explore this, we run multiple simulations for each of the localization regions in Figure~\ref{fig:sim_pdf}, varying $P(U)$ from $0$ to $1$ in increments of $0.1$ (see the ``PU'' simulations in Table~\ref{tab:sims}). In Figure~\ref{fig:FP_TP_vs_PU}, we plot curves of the overall correct and incorrect association rates (CAR and IAR\footnote{To clarify: correct association rate $\rm CAR = CA / (CA + IA + NA)$ and incorrect association rate $\rm IAR = IA / (CA + IA + NA)$}, respectively) for each localization region assuming a threshold of $P(O_i|x) > 0.9$. Generally, we see that, as $P(U)$ increases, $P(U|x)$ accounts for a larger fraction of $\sum P(O_i{\mid}x) + P(U{\mid}x) = 1$, which systematically decreases $P(O_i{\mid}x)$ and leads to a lower correct association rate. Notably, the incorrect association rate remains fairly low (${<}2\%$) for all localization regions until $P(U) = 0$, where the rate rapidly increases. This makes sense: if $P(U) = 0$, then $P(U|x)$ will be fixed at zero, causing an artificially high $P(O_i{\mid}x)$ to be awarded to the best candidate (see Equation~\ref{eqn:norm}), even if the true host is unseen. Based on these results, we caution against setting $P(U) = 0$, as has historically been done for CRAFT ICS host associations \citep[e.g.,][]{shannon+25}. Even with the $m_r {\sim} 25$ imaging depth that typically accompanies CRAFT ICS associations, our simulations indicate that a value of $P(U) = 0.01$ would reduce the rate of incorrect associations (Table~\ref{tab:PU}).

\cite{seebeck+21} constructed a similar plot (see their Figure~6), but showing curves for different galaxy catalog depths rather than localization regions.\footnote{Note a subtle difference between Figure~6 in \cite{seebeck+21} and Figure~\ref{fig:FP_TP_vs_PU}: rather than showing overall correct and incorrect association rates, \cite{seebeck+21} shows the ``sensitivity'' and ``specificity'' in analogy to receiver operating characteristic (ROC) curves, resulting in quantitatively different values between the two plots. We opt instead for overall rates, and avoid traditional hypothesis testing terminology (e.g., ``true positive,'' ``false positive'') as these terms do not map cleanly onto the host association scenario.} They used these curves to find the ``optimal'' value of $P(U)$ for each catalog depth that sets the rates closest to $\rm CAR = 1$ and $\rm IAR = 0$, resulting in $P(U) = 0.2$ for the depth of Pan-STARRS. This value has been generally adopted in DSA-110 PATH analyses \citep[e.g.,][]{law+24}. Although \cite{seebeck+21} indicate that this value is close to the number of hosts in their simulation fainter than the Pan-STARRS magnitude cutoff, we do not recommend this method of tuning $P(U)$ based on the posterior performance, as this may lead to the selection of unrealistic priors. For example, if we were to derive $P(U)$ in a similar manner for CHIME-Only localizations in Figure~\ref{fig:FP_TP_vs_PU}, we would set $P(U) = 0$ even though there is a nonzero chance that a given CHIME/FRB host is unseen in the Legacy Surveys. As another caveat, the \cite{seebeck+21} $P(U)$ was estimated by simulating the CHIME/FRB DM distribution, but is being applied to association scenarios with the DSA-110, which has a slightly deeper apparent magnitude distribution (see Figure~\ref{fig:PU}). Instead, we recommend adopting the values in Table~\ref{tab:PU}.

\begin{figure*}
    \centering
    \includegraphics[width=.8\textwidth]{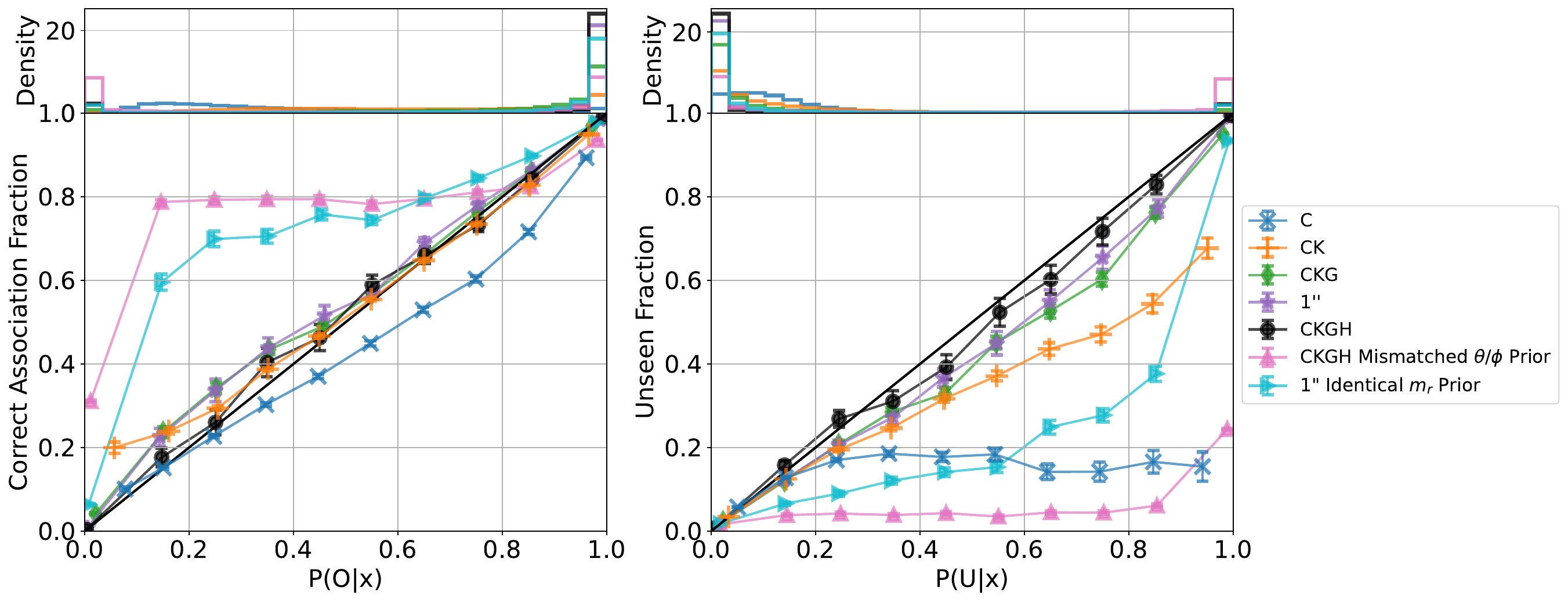}
    \caption{A check of the calibration of PATH's posterior probabilities $P(O_i|x)$ and $P(U|x)$. For each bin of assigned $P(O_i|x)$ or $P(U|x)$, each point shows what fraction of associations in that bin are correct associations or unseen in the galaxy survey, respectively. The different symbols show the calibration for the ``default'' simulations in Table~\ref{tab:sims}, as well as the ``ident-1arcsec'' and ``mismatch-CKGH'' simulations. If the posteriors are properly calibrated, then we would expect the relationship between these quantities to be 1-to-1.} \label{fig:post_cal}
\end{figure*}

\subsection{Posterior Calibration} \label{sec:posterior_calibration}
Next, we investigate whether the posterior probabilities assigned by PATH are well-calibrated. If PATH assigns a probability of $P(O_i|x) = 90\%$ to a given host association, will it be a correct association $90\%$ of the time? If PATH assigns $P(U|x) = 50\%$, will the host be unseen $50\%$ of the time?

First, we evaluate this using the ``default'' simulations in Table~\ref{tab:sims} where the host offset distribution and unseen fraction exactly match prior assumptions. Figure~\ref{fig:post_cal} shows, for each bin of assigned $P(O_i|x)$ or $P(U|x)$, what fraction of associations in that bin are correct associations or unseen in the galaxy survey, respectively. If the posteriors are properly calibrated, then we would expect the relationship between these quantities to be 1-to-1. We find that, for the smallest localization, CKGH, both $P(O_i|x)$ and $P(U|x)$ appear to be well-calibrated to within ${\sim}5\%$. As localization size increases, the CKG and $1^{\prime\prime}$ localizations appear to be similarly well-calibrated at $P(O_i|x) > 50\%$, where the majority of associations land, but show a modest ${\sim}10\%$ under-estimation at $P(O_i|x) < 50\%$ and over-estimation at $P(U|x) > 10\%$. In other words, in these regimes, PATH assigns a higher $P(U|x)$ value than the actual unseen fraction, and a lower $P(O_i|x)$ value than the actual fraction of correct associations. The miscalibration becomes even more striking for the C and CK localizations. While CK is fairly well-calibrated for $P(O_i|x) > 50\%$, it over-estimates the $P(U|x) > 20\%$ regime by anywhere from ${\sim}5{-}20\%$. The C localization has an even worse $P(U|x)$ calibration while also being overly-optimistic in $P(O_i|x)$: assigning a higher $P(O_i|x)$ than the true correct association fraction by ${\sim}10{-}20\%$.

What is causing this miscalibration for large localizations? We emphasize that good posterior calibration is contingent on the accuracy of our assumed priors. To demonstrate this, we run two additional simulations: 1) ``ident-1arcsec'' where we run the same $1^{\prime\prime}$ simulation but with an ``identical'' prior $P(O_i)$ that gives the same probability to every candidate galaxy regardless of magnitude, and 2) ``mismatch-CKGH'' where we use a full-array localization but with a uniform simulated offset distribution rather than an exponential that matches the prior (see Figure~\ref{fig:uniform_offsets}). As shown in Figure~\ref{fig:post_cal}, for these cases where the priors clearly do not match the underlying distributions, PATH tends to systematically underestimate $P(O_i|x)$, yielding a calibration that is ${\sim}20-60\%$ offset in some bins. This outcome is expected for the ``mismatch-CKGH'' simulation: simulated FRBs are assigned larger offsets than those favored by the prior, leading PATH to overestimate $P(U|x)$ relative to the true fraction of unseen hosts.

For the C and CK ``default'' simulations, where the large localizations yield less informative likelihoods, PATH relies more heavily on the inverse magnitude prior. Absent more descriptive information about the types of galaxies that FRBs call home, the prior makes a simple geometric argument about the distribution of field galaxies: the observed number density is higher for fainter galaxies than brighter. While this prior captures the distribution of galaxies on the sky accurately enough (modulo galaxy clustering), it does not encapsulate the fact that detected FRB hosts will also follow an apparent magnitude distribution shaped by the intrinsic properties of the host population (e.g., luminosity distribution and redshift distribution) and the FRB-detecting survey (e.g., selection function biases). By not accounting for this, the inverse magnitude prior is mismatched with the simulated distribution (the right-hand panel of Figure~\ref{fig:Mr_dist}), leading to miscalibration in the posteriors. Recent work by \cite{james+26} creates $P(O_i)$ and $P(U)$ priors that account for the apparent magnitude distribution of FRB hosts by pairing the \texttt{ZDM} framework with models of FRB cosmic evolution that track star formation and stellar mass. For a demonstration of how a corrected magnitude prior improves the posterior calibration of our simulations, see Appendix~\ref{app:mag_prior}.

In general, how can we know if our magnitude and offset priors reflect the reality of the FRB population? In short, we cannot be sure. An ``identical'' magnitude prior is not well-motivated by the reality of on-sky galaxy density increasing with magnitude. A uniform offset distribution is not well-motivated by the preponderance of models that predict FRBs come from stellar sources or compact objects that would roughly track the stellar light profile of a galaxy \citep[e.g.,][]{metzger+19,lu+20}. However, making such assumptions always carries the risk of excluding exotic scenarios like FRBs originating from globular clusters in situ \citep[e.g.,][]{kirsten+22} or FRBs in faint dwarf galaxies \citep[e.g.,][]{chatterjee+17}. Ultimately, our priors will be informed and continually updated from the data that we observe. As we describe in the next two sections, the influence of our priors will also be reduced with a larger number of subarcsecond-level localizations from the full CHIME/FRB Outriggers array (``CKGH'' localizations in Figure~\ref{fig:sim_pdf}). In Section~\ref{sec:correcting_for_biases} we discuss some possible strategies for mitigating PATH biases while making updated prior estimates.

\subsection{Galaxy Magnitude Bias} \label{sec:mag_bias}

\begin{figure}
    \centering
    \includegraphics[width=.4\textwidth]{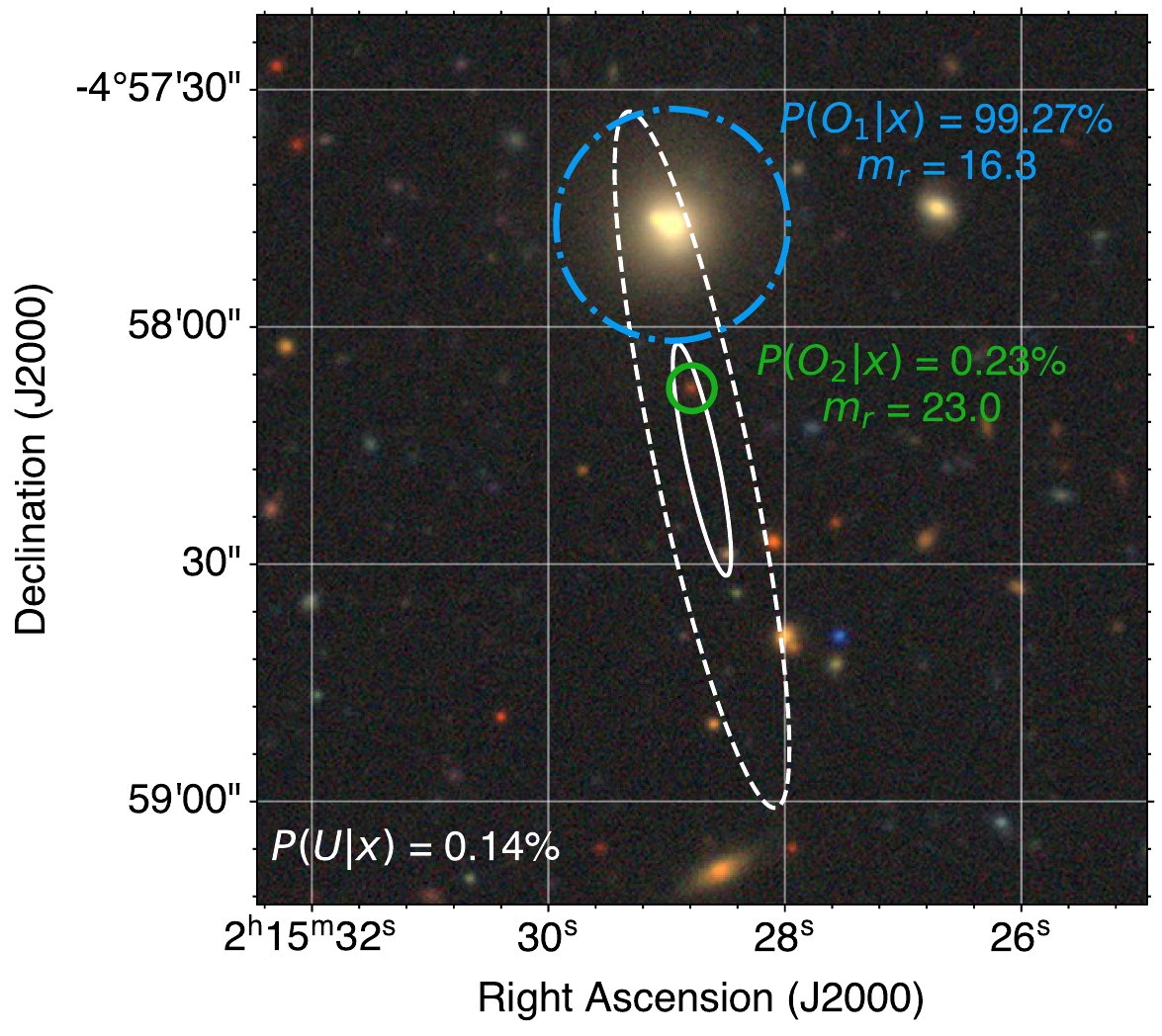}
    \caption{An example incorrect association scenario from the ``default-CK'' simulation. The localization region is shown as white ellipses encompassing the $1\sigma$ (solid) and $3\sigma$ (dashed) errors. The faint true host ($O_2$) is surrounded by a solid green circle. The best candidate chosen by PATH ($O_1$) is enclosed by a dash-dotted blue circle. The posterior probability that the FRB came from a given galaxy, $P(O_i|x)$, is labeled for the true host and the candidate, as well as the probability that the host is unseen $P(U|x)$. In this case, PATH has chosen the incorrect galaxy with high confidence $P(O_1|x) > 99\%$.} \label{fig:FP_example}
\end{figure}

One of the primary concerns in making FRB host associations with PATH is that the standard inverse magnitude prior is biasing the sample away from faint dwarf galaxies, like those that make up the majority of the superluminous supernova (SLSNe) and LGRB host populations \citep[e.g.,][]{perley+16,schulze+21}. Of particular concern is the scenario where a bright galaxy happens to be coincident with a localization region that is actually centered on a true host that is a faint dwarf, and PATH assigns a $P(O_i|x) > 90\%$ to the bright interloper (see Figure~\ref{fig:FP_example}). How often does this particular type of incorrect association occur?

\subsubsection{Inverse versus Identical $P(O_i)$ Prior}

\begin{figure*}
    \centering
    \includegraphics[width=.85\textwidth]{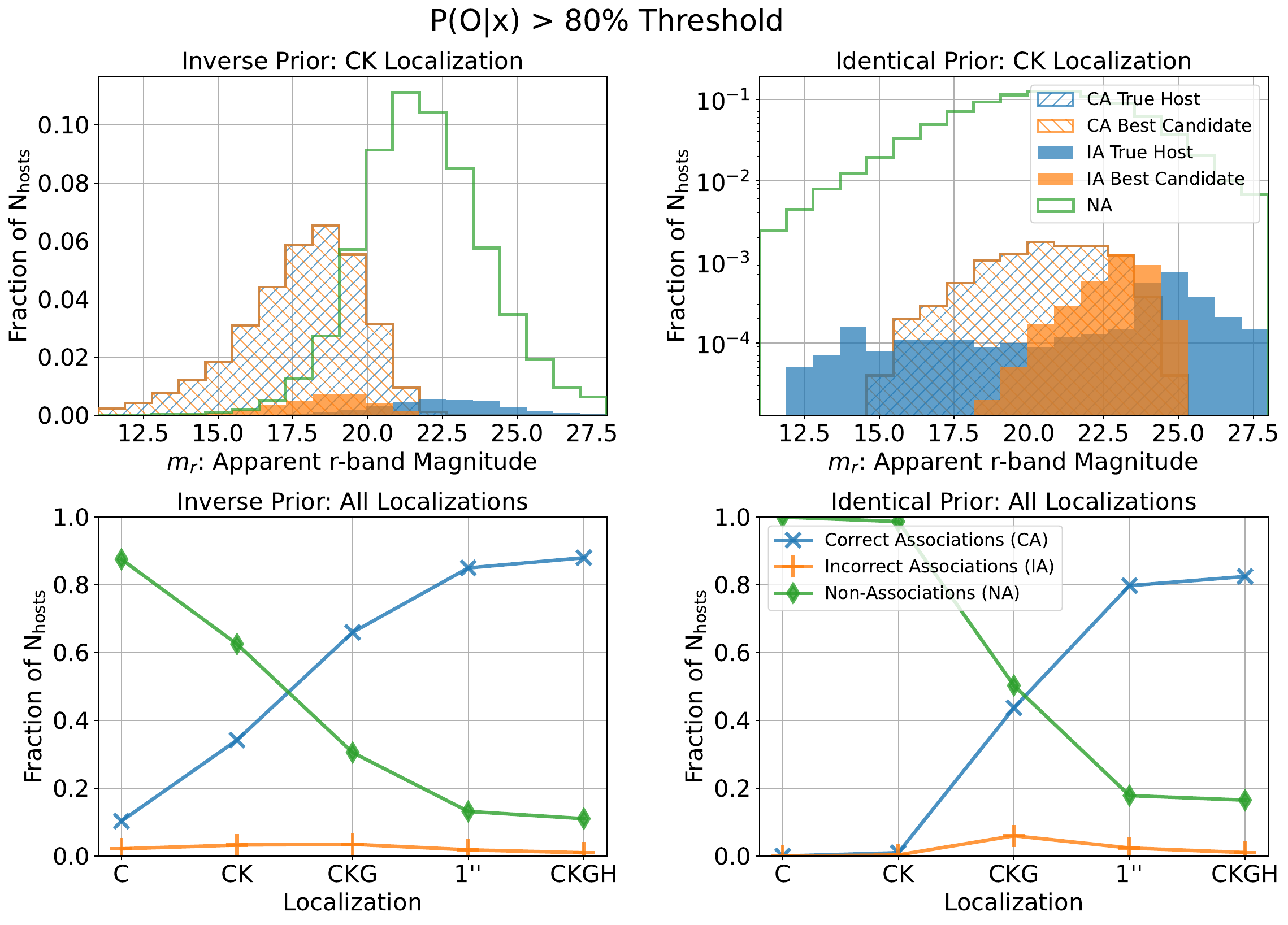}
    \caption{A comparison of the association rates and magnitude biases when using an ``inverse magnitude'' (left column, ``default'' simulations in Table~\ref{tab:sims}) versus an ``identical'' (right column, ``ident'' simulations) prior that a given galaxy is the host, $P(O_i)$. (top row) Distribution of magnitudes of host galaxies chosen by PATH for the CHIME-KKO localization. The solid histograms show scenarios that resulted in incorrect associations for a confidence threshold of $P(O_i|x) > 80\%$, with the magnitudes of the true hosts shown in blue and the magnitudes of the incorrectly-chosen best candidates in orange. The magnitudes for the true hosts and best candidates of correct associations are similarly shown as blue and orange hashed histograms. Non-associations, where PATH fails to associate with $P(O_i|x) > 80\%$, are shown in green. (bottom row) A summary of the top plot for each localization (C, CK, CKG, $1^{\prime\prime}$, CKGH), showing the number of correct, incorrect, and non-associations out of $100{,}000$ simulated scenarios as the localization size decreases.} \label{fig:inverse_vs_identical}
\end{figure*}

\begin{figure*}
    \centering
    \includegraphics[width=.9\textwidth]{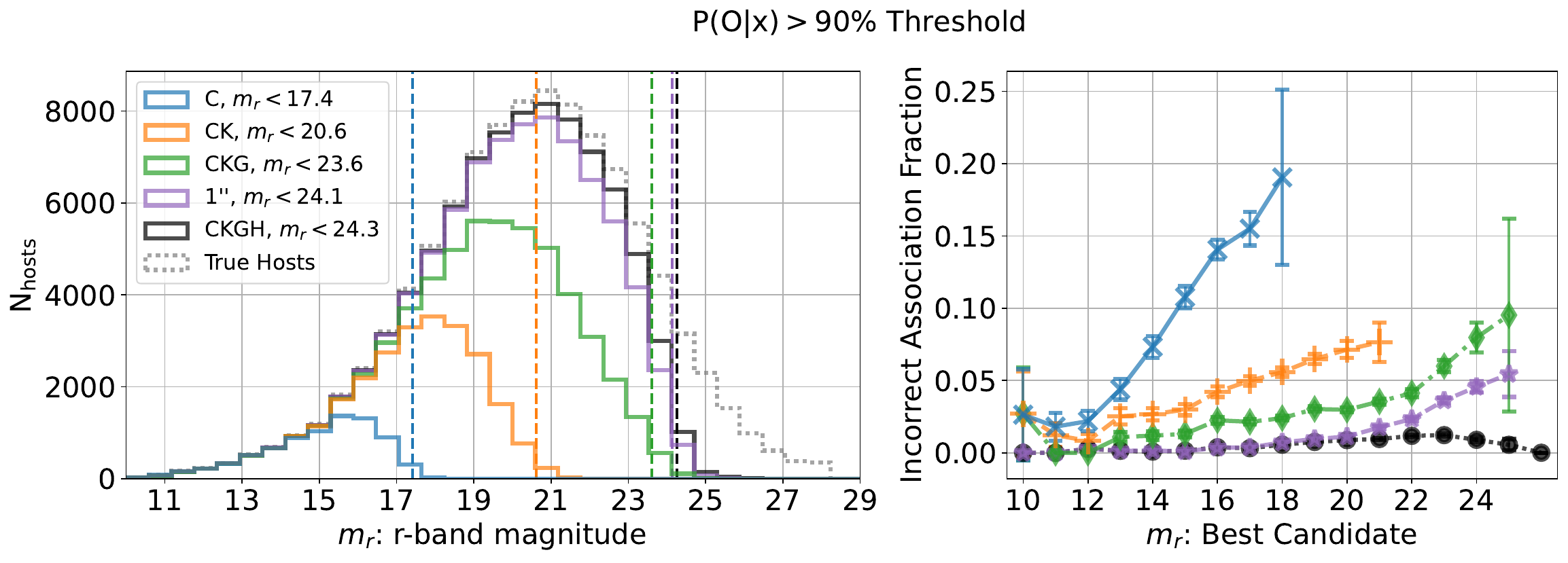}
    \caption{An overview of PATH's magnitude bias using the ``default'' simulations. (left) Recovered magnitude distributions for associations $P(O_i|x) > 90\%$ are shown as colored solid lines for each localization. The dotted gray line shows the true simulated distribution for all $100{,}000$ FRB hosts. The vertical dashed lines indicate the magnitude limit $\rm m_{limit}$ for each localization below which $99\%$ of associated hosts fall ($\rm m_r < m_{limit}$), with values listed in the legend. (right) The rate of incorrect association as a function of best candidate magnitude for $P(O_i|x) > 90\%$ threshold. We plot only bins with at least ten measurements, so the endpoint of each line marks where PATH no longer yields a significant number of associations above the $90\%$ threshold.} \label{fig:mag_bias_overview}
\end{figure*}

To explore this bias, we again examine the ``default'' simulations. In the top left panel of Figure~\ref{fig:inverse_vs_identical}, we plot the magnitude distributions for the ``default-CK'' simulation. In the solid histograms, we show the scenarios that resulted in incorrect associations (for a secure threshold of $P(O_i|x) > 80\%$), with the magnitudes of the true hosts shown in orange and the magnitudes of the incorrectly-chosen best candidates in blue. From these distributions, we confirm the expected magnitude bias: when an incorrect association occurs, PATH usually chooses a candidate that is brighter than the true host. However, when compared to the overall number of correct (hatched histograms) or non-associations (green histogram), such incorrect associations are small in number. For faint true hosts, rather than assigning high probability to a brighter galaxy, PATH is more likely to just not identify a confident candidate. In other words, the magnitude bias arises more from non-associations, where PATH fails to make a confident association for faint hosts, than from incorrect matches to bright interlopers.

One may be motivated to alleviate this magnitude bias by adopting an ``identical'' prior that assigns equal probability to each candidate galaxy, regardless of magnitude. To explore this option, we run the ``ident'' simulations in Table~\ref{tab:sims}. As shown in the upper right panel of Figure~\ref{fig:inverse_vs_identical}, using this prior that ignores the increasing number density of faint galaxies actually biases the incorrect association distribution towards galaxies at $m_r{\sim}22$. In addition, using such an uninformative prior significantly decreases the number of confident associations. In the lower right panel, we show the number of correct, incorrect, and non-associations for each ``ident'' simulation, assuming a confidence threshold of $P(O|x) > 80\%$. For the $100{,}000$ FRBs in the ``ident-CK'' simulation, $1\%$ are correct, $0.3\%$ are incorrect, and an overwhelming $98.7\%$ are non-associations. In comparison, the ``default-CK'' simulation has more discerning power: $34.2\%$ correct, $3.2\%$ incorrect, and $62.6\%$ non-associations (bottom left panel of Figure~\ref{fig:inverse_vs_identical}). To put it simply: with an identical prior, not only is the magnitude distribution still biased, but the confident association rate plummets. As expected, the difference in priors has the largest impact for localizations ${>}1^{\prime\prime}$ (comparing the bottom panels). Regardless, from these plots we also see that the rate of incorrect associations remains low for all localization regions, ranging from $0.5{-}3\%$ for the inverse magnitude prior.

\subsubsection{Implications for the Lack of Low-Mass Hosts in the DSA-110 Sample} \label{sec:sharma}

As highlighted by \cite{eftekhari+17}, the size of the localization limits the magnitude depth at which confident associations can be made when using traditional $P_{cc}$ logic. Since PATH encodes this same logic in the inverse magnitude prior, we expect it to follow the same behavior. In this next analysis, we quantify the limiting magnitude depth for the improving localization regions that are obtained as each CHIME/FRB Outrigger station is commissioned. In addition, we are interested in determining whether the lack of low-mass hosts at $z < 0.2$ in the DSA-110 sample \citep{sharma+24} could be due to a bias from the limited statistical power of an arcsecond-level localization in the PATH framework.

The effect of localization size on PATH's limiting magnitude is qualitatively shown in the middle two rows of Figure~\ref{fig:sim_pdf}. As the localization size decreases (left to right), correct associations are assigned a higher $P(O_i|x)$ at fainter magnitudes and incorrect associations are assigned lower $P(O_i|x)$. This trend is also evident in the left panel of Figure~\ref{fig:mag_bias_overview}, which shows the magnitude distribution of confident ($P(O_i|x) > 90\%$) associations for different localizations in the ``default'' simulations. The smaller the localization region, the deeper we can associate with confidence. We calculate the magnitude limit $\rm m_{limit}$ below which $99\%$ of associated hosts fall ($\rm m_r < m_{limit}$); these limits are shown as vertical lines and listed in the figure legend for each localization. For large arcminute-level localizations, like those from CHIME by itself, associations are limited to galaxies $m_r < 17.4$. For subarcsecond localizations, like those from the full outrigger array (``CKGH''), the association depth ($m_r < 24.3$) is largely limited by the imaging depth of the Legacy Surveys. However, the $1^{\prime\prime}$ distribution falls off faster than the full-array distribution, indicating that its magnitude limit is around $m_r \sim 24.1$.

In the right panel of Figure~\ref{fig:mag_bias_overview}, we show the rate of incorrect associations as a function of magnitude above a $P(O_i|x) > 90\%$ threshold. We plot only bins with at least ten measurements, so the endpoints of each line marks where PATH no longer yields a significant number of associations with $P(O_i|x) > 90\%$. This plot reveals another trend: the incorrect association rate remains low for bright galaxies but rises before the magnitude limit of each localization. Notably, for a DSA-110-like localization of $1^{\prime\prime}$, the rate increases at $m_r \sim 22$, while the rate for the $50\,\rm{mas} \times 100\,\rm{mas}$ localization remains nearly constant at ${\sim}0{-}1\%$.\footnote{Also of note: CHIME's arcminute-scale localizations result in a modest incorrect association rate of ${\lesssim}15\%$ for all magnitudes where associations are made. This bodes well for using PATH to identify nearby host galaxies in future CHIME/FRB baseband catalogs (see, e.g., \citealt{basecat1}).} These results support the predictions of \cite{eftekhari+17}: to probe deeper than $m_r \sim 24$, subarcsecond-level localizations are required. Just how faint can we associate with the $50\,\rm{mas} \times 100\,\rm{mas}$ full-array Outrigger localizations? The current simulations are limited in their predicting power beyond $m_r > 24$ by the depth of the Legacy Surveys. However, future simulations within this framework could constrain the full-array depth by using deeper galaxy catalogs to run PATH (e.g., the COSMOS survey; \citealt{cosmos}).

With these predictions in hand, we turn towards the analysis of \cite{sharma+24}. Examining Figure~3a from that study, the practical question is whether PATH is biasing the \cite{sharma+24} sample away from hosts fainter than $m_r \sim 18$ at $z = 0.05$, creating a void at the line tracing $0.01$\,L$_{\star}$ galaxies. Figure~\ref{fig:mag_bias_overview} indicates that this is not the case: for arcsecond-level localizations, the association rate starts dropping rapidly at a much deeper magnitude, $m_r \sim 22$. This is consistent with the findings of \cite{james+25}, who re-ran CRAFT ICS PATH host associations with different localization sizes to determine when the measured FRB host galaxy magnitude distribution is shifted significantly brighter. They found that there was no significant effect for localizations ${<}2^{\prime\prime}$. However, we note that \cite{sharma+24} use four hosts in their $z < 0.2$ sample ($20$ hosts in total) with CHIME-Only arcminute-level localizations from \cite{bhardwaj+24} that are biased to magnitudes $m_r < 17.4$. We also note that an additional two out of the $20$ hosts in the \cite{sharma+24} sample were DSA-110 FRBs associated using Pan-STARRS, which rapidly drops off at $m_r \sim 21$ due to the limited depth of Pan-STARRS. With these caveats, \cite{sharma+24} highlight a potentially interesting trend that appears to be robust to PATH-related biases, albeit with a small number of hosts. 

\subsection{FRB Offset Bias} \label{sec:offset_bias}
Next, we explore how PATH might bias the measured galactocentric offset distribution. The offset of transients within their hosts has historically been an important clue towards the origin of their progenitors. For example, the large offsets observed in short-duration GRBs (SGRBs), extending up to tens of kpc from their host galaxy centers, hinted towards their delayed formation channel through neutron star mergers \citep{fong+13}. Studies have been conducted comparing the offsets of a limited number of FRBs to the offsets of other transients, demonstrating that FRBs tend to be offset ${<}10$\,kpc, or $\theta / \phi < 2$ when normalized by the radius of the host \citep[e.g.,][]{heintz+20,shannon+25,gordon+25}. However, recently, an FRB detected by CHIME/FRB Outriggers, FRB~20240209A, was localized at an unusually large offset of $40$\,kpc, more than five times the radius of the host galaxy \citep{shah+25,eftekhari+25}.

As described in Section~\ref{sec:path_review}, PATH assumes an exponential radial drop-off from the host galaxy center in its calculation of the posterior probability $P(O_i|x)$. How influential is this prior? Are we excluding more FRBs like FRB~20240209A in our population-wide analyses by selecting a $P(O_i|x)$ cutoff of $90\%$?

The bottom row of Figure~\ref{fig:sim_pdf} shows the distribution of normalized offsets measured for different localization regions in the ``default'' simulations. Note that the offsets are plotted as they would be measured in practice: as the separation between the galaxy centroid and the center of the localization region. Thus, the measured offset distribution is the exponential galactocentric offset distribution convolved with the localization region. For comparison, we separately plot the true host offsets (solid green), the offsets for candidates with $P(O_i|x) > 90\%$ (dotted blue), and the offsets for those with $P(O_i|x) < 90\%$ (dotted orange). The assumed exponential prior, convolved with the localization offset, is shown as a solid black line. From this set of plots, we see that the sample of hosts with $P(O_i|x) > 90\%$ is biased towards lower offsets than the true distribution. This is the case even for localizations of $1^{\prime\prime}$, like those from DSA-110 and CRAFT ICS. However, with smaller subarcsecond-level localizations (``CKGH''), we are able to faithfully recover the true distribution.

Upon closer examination, there is a subtle effect at play in the measured offsets beyond the influence of the exponential prior. Fainter galaxies tend to have smaller observed radii on-sky. For these smaller galaxies, the measured total offset, $\theta$, is mostly dominated by the localization size, which results in a larger $\theta/\phi$. Since the inverse magnitude prior assigns lower $P(O_i|x)$ to fainter galaxies, the $P(O_i|x) > 90\%$ cut preferentially removes these galaxies, additionally biasing the recovered distribution towards smaller measured offsets. This bias also applies to galaxies so faint that they are unseen: the larger the unseen fraction, the stronger the bias will be. In short, mitigating this effect requires both smaller localization regions and deeper optical imaging.

\begin{figure}
    \centering
    \includegraphics[width=.45\textwidth]{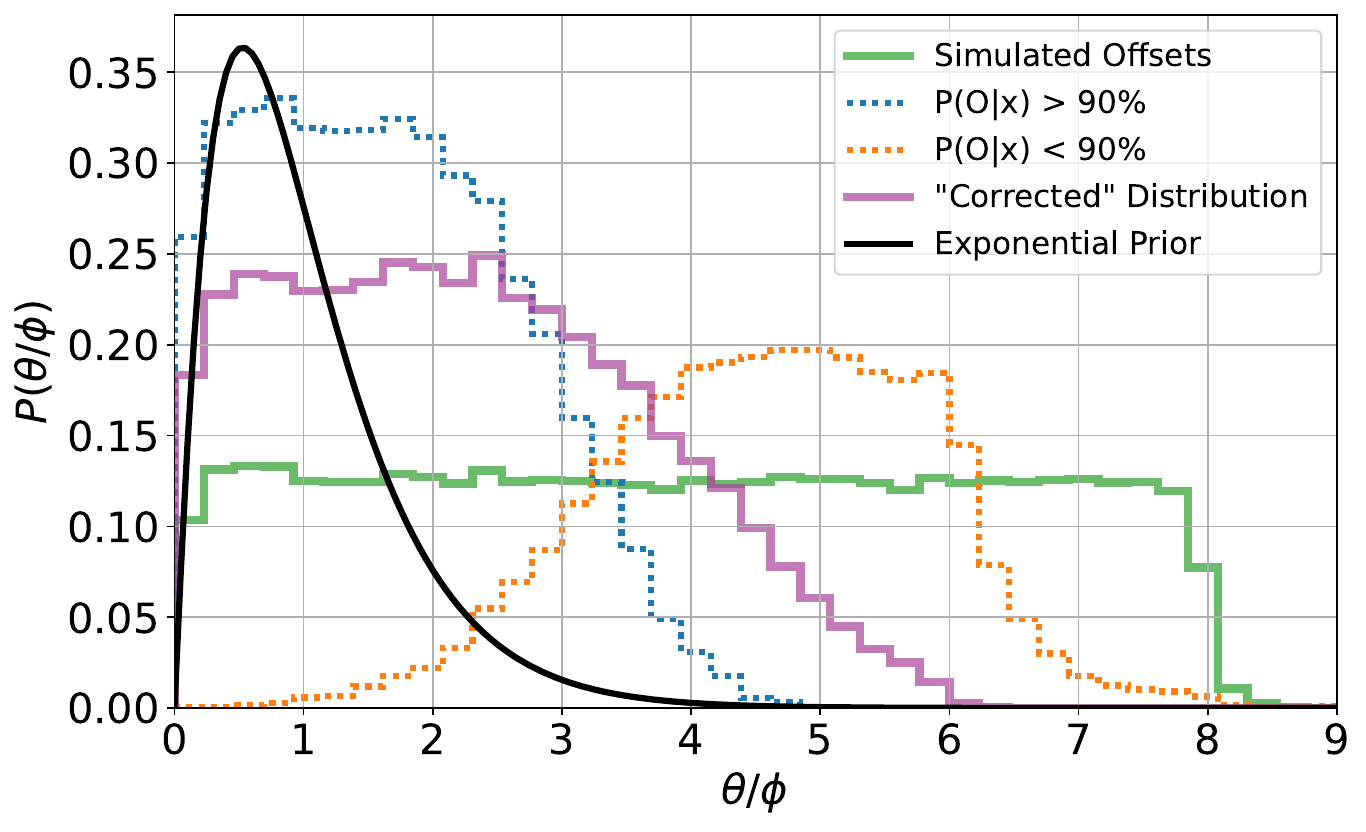}
    \caption{The distribution of recovered offsets for the ``mismatch-CKGH'' simulation, where PATH's exponential offset prior is applied to a uniform distribution out to $\theta/\phi = 8$. Plotted separately are the true host offsets (solid green), the offsets for candidates with $P(O_i|x) > 90\%$ (dotted blue), and the offsets for those with $P(O_i|x) < 90\%$ (dotted orange). The exponential prior assumed by PATH, convolved with the localization offset, is shown as a solid black line. The purple line shows the offset distribution corrected by weighting the contribution of each candidate by its $P(O_i|x)$, as described in Section~\ref{sec:weighting}.} \label{fig:uniform_offsets}
\end{figure}

The simulations in Figure~\ref{fig:sim_pdf} assume that the offset prior exactly matches the underlying distribution. How does PATH perform if this is not the case? Figure~\ref{fig:uniform_offsets} shows the distribution of normalized offsets when PATH's exponential prior is applied to a uniform offset distribution extending out to $\theta/\phi = 8$ with a full-array subarcsecond-level localization (the ``mismatch-CKGH'' simulation). In this scenario, the small localization is informative enough to derive a measured distribution that is wider than the prior. However, the distribution is still biased towards lower offsets where the prior becomes stronger, tending to zero at $\theta/\phi > 4$.

Finally, we note that PATH-related biases are not the only possible biases impacting the measured offset distributions. Simulations from \cite{seebeck+21} indicate that radio selection biases may be more influential. Building on this, \cite{bhardwaj+24b} proposed that radio selection as a function of DM and scattering may be causing FRBs located near the centers of their host galaxies to be less likely to be detected. However, more recently, \cite{glowacki+25} found that CRAFT ICS-associated FRBs do not exhibit a corresponding trend between host galaxy inclination and scattering timescale, suggesting this selection effect may be less significant than proposed.

\subsection{Strategies for Mitigating Biases} \label{sec:correcting_for_biases}

In FRB host studies thus far, it is standard procedure to choose a threshold probability to denote ``confident'' associations, often $P(O_i|x) > 90\%$, and remove associations with probabilities below this threshold from scientific analyses. This is also common in the GRB field, where a low probability of chance coincidence threshold is chosen, usually $P_{cc} < 1-10\%$ \citep[e.g.,][]{blanchard+16}. Adopting such an arbitrary value is useful for reducing the number of incorrect associations in a sample. However, as we have demonstrated in Section~\ref{sec:mag_bias} and Section~\ref{sec:offset_bias}, this process introduces biases in the derived host property distributions. We have shown that subarcsecond-level localizations, like those derived from the full CHIME/FRB Outrigger array, can substantially mitigate these effects. In this section, we discuss other potential methods for reducing such biases in the case of large localization uncertainties or mismatched priors.

\subsubsection{Lowering the $P(O_i|x)$ Threshold} \label{sec:reducing_threshold}

\begin{figure*}
    \centering
    \includegraphics[width=.8\textwidth]{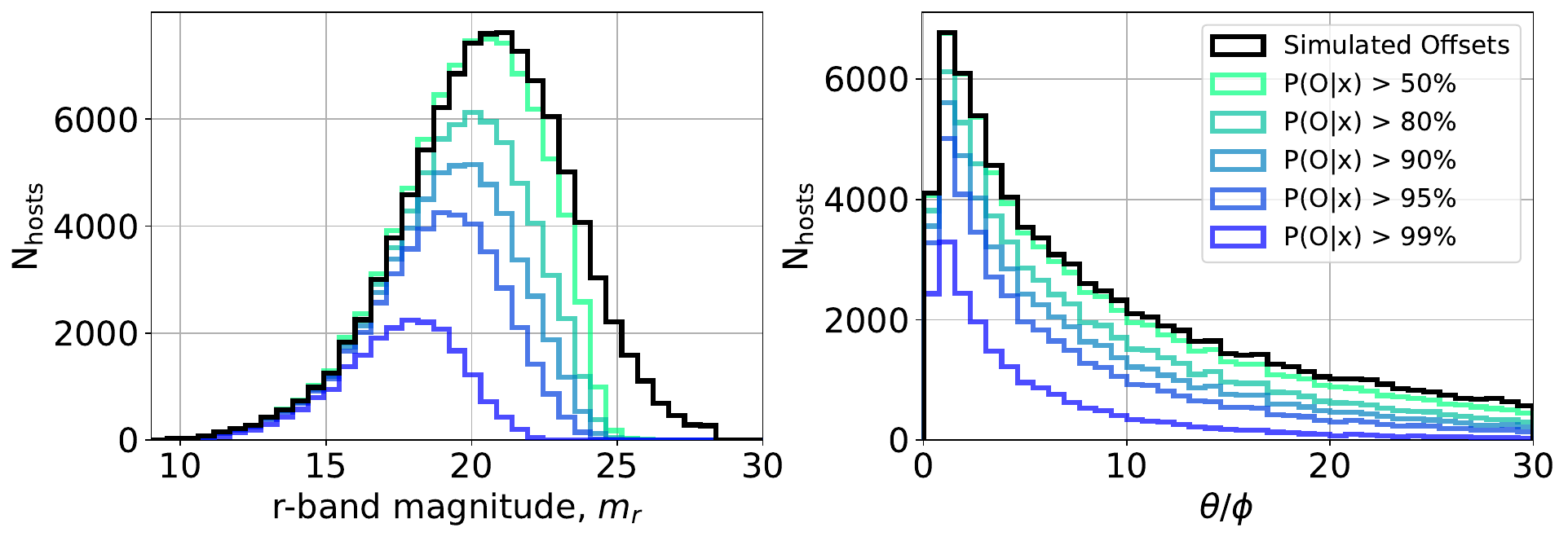}
    \caption{The strengthening of magnitude and offset biases with increased $P(O_i|x)$ thresholds for the ``default-CK'' simulation. Each color shows the recovered magnitude (left) and offset (right) distributions for different $P(O_i|x)$ cutoffs.} \label{fig:vary_pox}
\end{figure*}

As the GRB field has matured, it has been suggested to increase the $P_{cc}$ threshold for determining whether an association is ``secure.'' \cite{fong+22} demonstrated that increasing the $P_{cc}$ threshold to $20\%$ would derive a more representative sample for SGRBs, including bursts in more extreme host environments: further redshifts ($z \gtrsim 1$), lower-luminosities ($L_R \lesssim 10^{10}$\,L$_{\odot}$), and larger offsets (on average $3$\,kpc farther from the host center). Figure~\ref{fig:vary_pox} shows that the same is true when using PATH: lowering the $P(O_i|x)$ threshold reveals fainter hosts and higher-offset FRBs. The fundamental tradeoff is a higher rate of incorrect associations contaminating the sample.

\begin{figure}
    \centering
    \includegraphics[width=.4\textwidth]{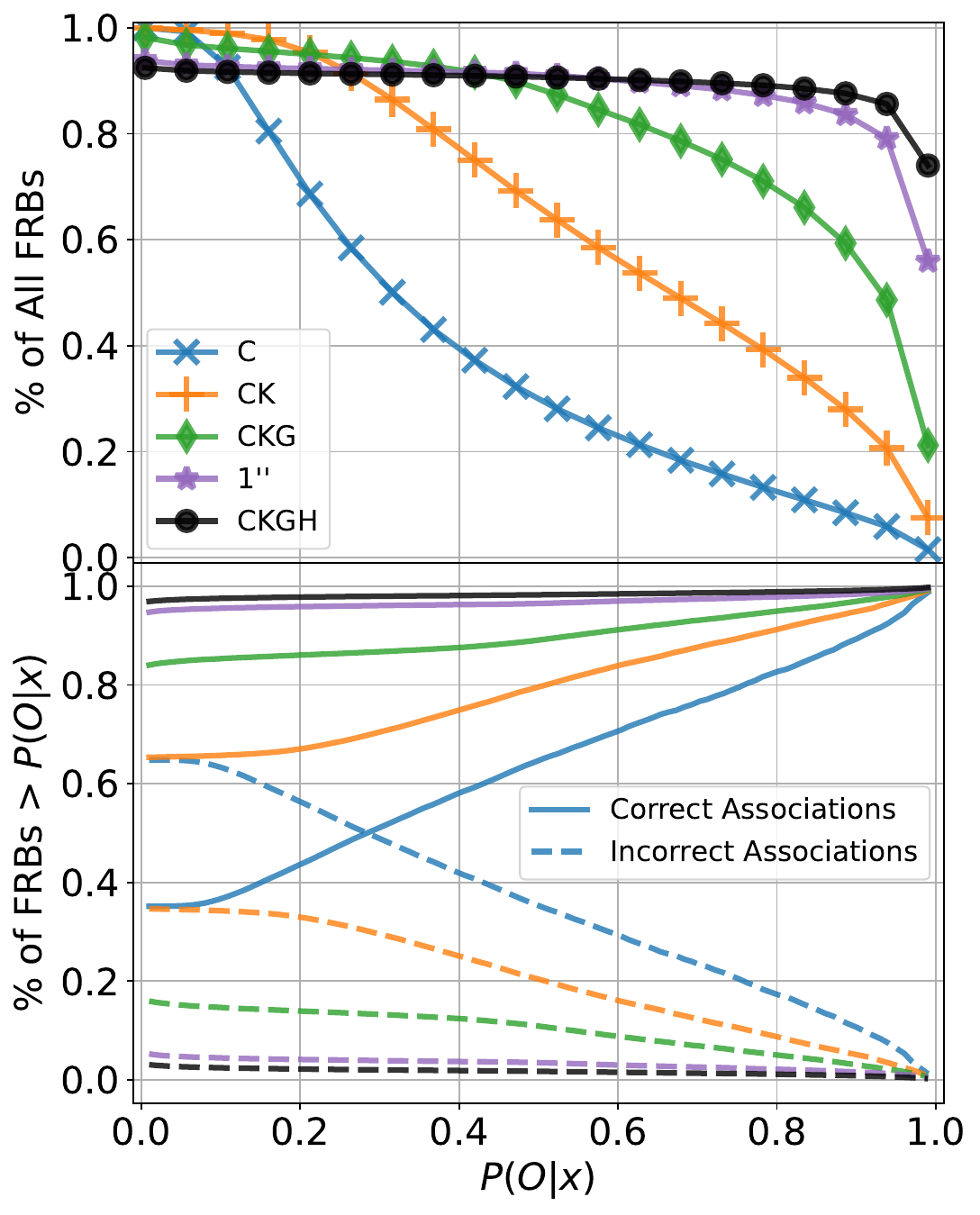}
    \caption{Association rates as a function of the $P(O_i|x)$ threshold used to determine a ``confident'' association in the ``default'' simulations. Lines of different color correspond to each localization region. (top) The fraction of all simulated FRB hosts with an associated $P(O_i|x)$ greater than the threshold given on the x-axis. (bottom) The percent of FRB hosts with a $P(O_i|x)$ greater than the x-axis threshold that are correct (solid) versus incorrect (dashed) associations.} \label{fig:assoc_rates}
\end{figure}

We could follow the same route in the FRB field, gradually decreasing our $P(O_i|x)$ threshold to explore more extreme hosts. Figure~\ref{fig:assoc_rates} shows the expected overall association rate above a given $P(O_i|x)$ threshold for each localization region in the ``default'' simulations, as well as the fraction of associations above the threshold that are correct versus incorrect. As the $P(O_i|x)$ threshold is reduced, Figure~\ref{fig:assoc_rates} shows that we gain a higher association rate, but also a higher incorrect association rate. This is an especially viable option for arcsecond and subarcsecond localizations, where the number of incorrect associations remains ${\lesssim}10\%$ all the way down to a $P(O_i|x) > 1\%$ threshold. Ultimately, it comes down to the judgment of the FRB community to determine how much incorrect contamination is permissible for different science analyses. For example, studies that hinge on a single notable FRB host ``gem,'' like the globular cluster FRB (FRB~20200120E; \citealt{kirsten+22}) or a hyperactive repeater \citep[e.g.,][]{hewitt+24,bhardwaj+25}, may require a higher association confidence. For population-level analyses, like those that attempt to constrain FRB offset distributions \citep[e.g.,][]{gordon+25} or FRB evolution as a function of cosmic star formation \citep[e.g.,][]{james+22_sf}, simulation frameworks like the one presented in this paper could be used to estimate the error imparted for different incorrect association fractions. In the meantime, associations could be presented as gold, silver, and bronze samples by threshold, following the approach of \cite{kko_catalog} or \cite{fong+22}.

\subsubsection{Weighting by $P(O_i|x)$} \label{sec:weighting}

\begin{figure*}
    \centering
    \includegraphics[width=.8\textwidth]{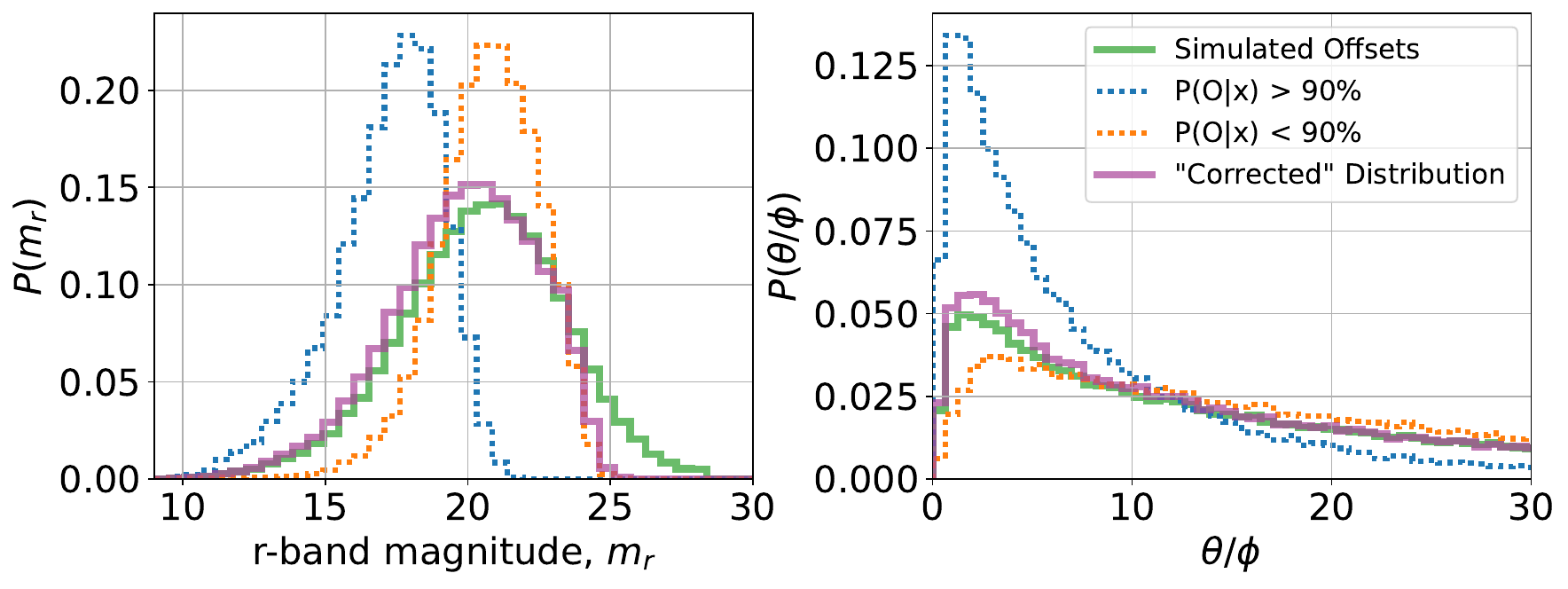}
    \caption{Correcting the magnitude and offset distributions measured in the ``default-CK'' simulation using $P(O_i|x)$ to weight candidate host galaxy contributions as described in Section~\ref{sec:weighting}. The line colors and styles are the same as in Figure~\ref{fig:uniform_offsets}.} \label{fig:recovering}
\end{figure*}

Here, we propose an alternative approach for addressing bias by shifting perspective: instead of labeling associations as ``secure'' or ``insecure'' based on an arbitrary threshold, we treat host associations as falling along a spectrum of certainty, with the $P(O_i|x)$ output from PATH providing a quantitative measure of that certainty. One of the major advantages of PATH over the traditional $P_{cc}$ framework is that the posterior probabilities sum to $1$, meaning that one can use $P(O_i|x)$ to prefer one candidate over another with particular odds.

From this perspective, we can derive more complete host property distributions by incorporating information from the full PATH probability distribution over all candidate galaxies. Specifically, we can weight the contribution of each candidate host in the distribution by its $P(O_i|x)$, allowing fainter or more offset hosts to contribute proportionally rather than being excluded entirely. This is equivalent to sampling from a weighted cumulative distribution function (CDF). For example, consider the normalized FRB offset distribution, taking $\gamma = \theta / \phi$ where $\theta$ is the radial angular offset and $\phi$ is the radius of the galaxy. Then the CDF is given by:
\begin{equation*}
    \textrm{CDF}(\gamma) = \sum_{\gamma_i < \gamma} p(\gamma_i) = \sum_{O_j} \sum_{\gamma_i < \gamma} P(O_j|\gamma_i)
\end{equation*}
where $O_j$ iterates over all candidate galaxies in all PATH runs in one's sample. Sampling from this CDF to derive a PDF, we recover a ``corrected'' offset distribution with less bias.

This is demonstrated in Figure~\ref{fig:recovering} for the ``default-CK'' simulation, where the solid purple line shows the weighted distribution. Although this distribution is closer to the intrinsic distribution, it is not in perfect agreement because the weighting cannot account for unseen hosts, where $P(U|x) = 1$ and $P(O_i|x) = 0$. As a result, the magnitude still drops off at $m_r > 24$, reflecting the depth limits of the Legacy Survey, and the offset distribution remains slightly biased toward lower offsets.

In cases where the priors are severely mismatched with the reality of the FRB population, this weighting scheme will also not result in a perfect correction. The purple line in Figure~\ref{fig:uniform_offsets} shows the correction for the measured offset distribution when PATH's exponential prior is applied to a uniform input sample with full-array localizations (the ``mismatch-CKGH'' simulation). The correction results in a wider offset distribution than the $P(O_i|x) > 90\%$ cut, but does not fully recover the uniform behavior. In this scenario, can we ever recover the true underlying distribution? A possible way forward could be to iteratively update our priors based on new datasets; essentially using the corrected distribution in Figure~\ref{fig:uniform_offsets} as a data-dependent prior for future PATH analyses. A procedure like this has already been suggested by \cite{shannon+25}, updating the scaling of the exponential prior from $\phi$ to $\phi/2$ based on a larger sample of CRAFT ICS associations. However, caution should be taken to avoid updating our priors based on biased posterior distributions (``over-fitting'' or even ``double-dipping,'' using the same dataset to estimate priors and update posteriors, could lead to falsely overconfident or increasingly biased results; \citealt{darnieder2011bayesian}). 

This method of correcting distributions by weighting contributions from the full posterior could be applied to associations from any FRB instrument. However, in practice, this method is expensive, as it requires obtaining observations for all candidates in all PATH runs for one's full FRB sample. Future studies could explore whether using only the top candidate, or the top two candidates, could provide sufficient correction in practice. It is also worth noting that using this method to correct for magnitude biases should, in principle, also correct correlated intrinsic quantities like galaxy redshift and stellar mass. The robustness of these secondary corrections can be evaluated in future simulations. In the meantime, for either this method or the one described in Section~\ref{sec:reducing_threshold}, the best practice is to report all associations with their corresponding $P(O_i|x)$, so that thresholds and correction methods can be adapted to suit specific analyses.

\subsection{Caveats}\label{sec:caveats}

Our simulations are limited in that they rely on slightly circular logic: the luminosity distribution of FRB hosts that we are using to test PATH's biases was partially derived using PATH-associated FRBs (details in Section~\ref{sec:simulating_frbs_from_radio_survey}). Because of PATH's inverse magnitude prior, the most concerning possible impact would be if PATH's bias against fainter galaxies causes low-luminosity galaxies to be underrepresented in our simulated sample. However, this is unlikely to be a large effect. $76\%$ of our sample is composed of DSA-110, CRAFT ICS, EVN, MeerKAT, and VLA associations with arcsecond- or subarcsecond-precision. As we discussed in Section~\ref{sec:sharma}, magnitude biases are largely mitigated in this regime. Furthermore, if there were a preponderance of low-luminosity hosts not encapsulated in these samples, then we would expect to see an excess of ``unseen'' or low-$P(O_i|x)$ scenarios amongst the CRAFT ICS associations, despite the consistently deep optical imaging used to identify their hosts \citep[$5\sigma$ depth of $m_r \sim 24{-}26$;][]{shannon+25}. Yet of the $36$ arcsecond-localized CRAFT ICS FRBs with deep optical imaging, only two have not been confidently associated with a host: one at low Galactic latitude where high extinction impedes optical follow-up and one with a high DM \citep[$\rm{DM} = 1200$\,pc\,cm$^{-3}$;][]{marnoch+23,shannon+25}. Future studies could try to reduce this potential bias, either by using the large sample of subarcsecond-localized hosts from CHIME/FRB Outriggers to empirically estimate the intrinsic luminosity distribution or by modeling the luminosity distribution assuming FRB hosts track cosmic star formation or stellar mass (as in \citealt{james+26}).

Another empirical test of our intrinsic host luminosity distribution is given by the accuracy of the predicted association rates in Figure~\ref{fig:assoc_rates}. For comparison, in the recent CHIME/FRB Outriggers host galaxy catalog using CHIME-KKO localizations, $21$ out of $81$ ($26\%$) bursts could be associated with a host galaxy with $P(O_i|x) > 90\%$ \citep{kko_catalog}, consistent with the $26\%$ prediction from our simulations in Figure~\ref{fig:assoc_rates} and Table~\ref{tab:rates}. A caveat with this comparison is that the real localizations in \cite{kko_catalog} range from $11''$ to $152''$ along the semi-major axis (with a mean of $26''$) rather than the fixed $25''$ assumed in our simulations.

\section{Conclusions} \label{sec:conclusions}
We have presented simulations of FRB host association scenarios to explore the performance and biases of the PATH statistical association framework for identifying FRB host galaxies. Here we summarize lessons learned in the application of PATH and the interpretation of its outputs:
\begin{itemize}
    \item \textit{Creation of the Simulation Framework:} We have developed a first-pass framework for simulating hosts expected from a given FRB-detecting survey, placing FRBs in real host galaxies on-sky using wide-field galaxy catalogs, and efficiently running PATH on thousands of simulated scenarios. The code and queried catalogs are available in the \texttt{astropath} GitHub repository\footnote{See \href{https://astropath.readthedocs.io/en/latest/simulations.html}{https://astropath.readthedocs.io/en/latest/simulations.html}}. We encourage others in the community to use this framework to explore PATH's performance in particular regimes relevant to their experiments and to test the impact of alternative priors.
    
    \item \textit{Estimating $P(U)$:} We have used our framework to make informed estimates of the prior probability that a host is unseen, $P(U)$, for CHIME/FRB Outriggers, the DSA-110, and CRAFT ICS in combination with optical imaging of limited depth like that from Pan-STARRS ($m_r < 22$), the Legacy Surveys ($m_r < 24$), and a deeper $m_r < 25$ survey. These estimates are summarized in Table~\ref{tab:PU}. We recommend that these values be used in future PATH analyses, or that a similar procedure should be used to calculate $P(U)$ for upcoming FRB surveys and deeper optical imaging. We also caution against setting $P(U) = 0$, even in the case of deep imaging, as this artificially inflates $P(O_i|x)$ estimates, causing a significant increase in the rate of incorrect associations.
    
    \item \textit{Calibration of $P(O_i|x)$ and $P(U|x)$:} We have demonstrated that the posterior probabilities that PATH outputs, $P(O_i|x)$ and $P(U|x)$, are calibrated to within ${\sim}10\%$ for localizations that are an arcsecond or smaller along at least one axis: $50\,\rm{mas} \times 15''$, $1''$, $50\,\rm{mas} \times 100\,\rm{mas}$. For these localization sizes, when an FRB is associated with $P(O_i|x) = 90\%$ confidence, it will be a correct association $80-100\%$ of the time. However, for larger localizations (e.g., $2'' \times 25''$ or $25'' \times 25''$), the posteriors become miscalibrated because the inverse magnitude prior is agnostic to the apparent magnitude distribution of FRB hosts. In general, calibration is contingent upon the priors closely matching the true properties of the FRB host population. This limitation should be considered when using PATH outputs in host galaxy analyses or cosmological studies involving FRBs.
    
    \item \textit{Small Risk of Bright Interlopers:} Scenarios where PATH incorrectly assigns a high probability to a bright galaxy coincident with a faint true host are very rare, on the level of ${<}2\%$, for a $P(O_i|x) > 90\%$ cutoff and localizations ranging in size from $50\,\rm{mas} \times 100\,\rm{mas}$ up to $25'' \times 25''$. For faint true hosts, rather than assigning high probability to a brighter galaxy, PATH is more likely to not identify a confident candidate.
    
    \item \textit{Smaller Localizations Enable Fainter Associations:} The smaller the localization, the more hosts and fainter one can associate with ${>}90\%$ confidence. We obtain limiting magnitudes for each of the outriggers localization regions: $m_r < 17.4$ for CHIME-Only ($25'' \times 25''$), $20.6$ for CK ($2'' \times 25''$), and $23.6$ for CKG ($50\,\rm{mas} \times 15''$). For a DSA-110- or CRAFT ICS-like localization of $1^{\prime\prime} \times 1^{\prime\prime}$, associations are limited to $m_r < 24.1$. To robustly associate with galaxies fainter than $24$th magnitude, subarcsecond localizations, like those expected from the full CHIME/FRB Outriggers array, are required.

    
    \item \textit{Questionable Benefit of the ``Identical'' Magnitude Prior:} Using an ``identical'' magnitude prior $P(O_i)$, which applies an equal probability to all possible host galaxies regardless of magnitude, is not a straightforward solution to PATH's bias towards brighter magnitudes. Using this prior instead biases the sample towards $m_r{\sim}22$ galaxies, and severely limits the number of associations that can be made with localization sizes greater than $1^{\prime\prime}$.
    
    \item \textit{Bias Towards Smaller Offsets:} PATH's exponential offset and inverse magnitude priors, as well as the non-detection of faint unseen hosts, bias the distribution of normalized galactocentric offsets towards lower values when a $P(O_i|x) > 90\%$ cut is imposed. This is a significant effect for localizations $1^{\prime\prime}$ and larger. However, this effect is largely mitigated with deep imaging and/or subarcsecond-level localizations.
    
    \item \textit{Lowering the $P(O_i|x)$ Threshold:} The magnitude and offset biases are made worse by larger localization regions and higher $P(O_i|x)$ cutoffs. Keeping the association threshold at $P(O_i|x) > 90\%$ will limit our ability to detect faint dwarf hosts, high-redshift hosts, and FRB progenitor environments with large offsets, like globular clusters or dwarf satellites. These biases may be partially mitigated by lowering the $P(O_i|x)$ threshold, especially for arcsecond and subarcsecond localizations where the incorrect association fraction remains $\lesssim 10\%$ even for a $P(O_i|x) > 1\%$ threshold.
    
    \item \textit{Weighting by $P(O_i|x)$:} We propose an alternative method for mitigating biases in population-wide studies by weighting each candidate host's contribution to host property distributions by its PATH-assigned $P(O_i|x)$. We show that, for reasonable priors, this method can partially correct host magnitude and galactocentric offset distributions. Some bias remains due to unseen hosts for which $P(U|x) = 1$ and $P(O_i|x) = 0$.
    
    \item \textit{Report \textbf{All} Associations:} Regardless of the bias mitigation method used, we emphasize that the best practice for FRB progenitor and cosmological science going forward is to report all PATH outputs for all host associations, not only those above an arbitrary $P(O_i|x) > 90\%$ threshold.
\end{itemize}

With CHIME/FRB Outriggers now online and actively localizing, along with CHORD \citep{chord_overview}, CRACO \citep{craco_overview}, the DSA-2000 \citep{dsa2000_overview}, and SKA \citep{ska_frbs} on longer timelines, the FRB field is entering a new era with an emphasis on host galaxy association for FRB progenitor science and cosmology. This study lays the groundwork for the accurate interpretation of host property distributions, accounting for the biases introduced by PATH. 

Future developments to the simulation framework could range from minor enhancements to more substantial expansions. Minor enhancements could include incorporating $k$-corrections to improve modeling of FRB host magnitude distributions, increasing the Monte Carlo sample size ($N_{\rm{FRB}}$ in Section~\ref{sec:simulation_framework}), or simulating the FRB repeater population. On a more ambitious scale, the framework could evolve from its current empirical approach to a more predictive one, simulating FRB host populations based on correlations with properties like star formation rate or stellar mass. It could also be extended to forward-model the entire host association process by incorporating radio selection effects such as scattering and DM biases. Comparing the outputs of such simulations to observed host distributions could offer constraints on FRB progenitor scenarios. Further work could also explore the effects of incorporating an FRB DM or scattering prior into PATH or other priors informed by progenitor models. Finally, the framework could be easily modified to test PATH's performance for both FRBs and other transients using galaxy catalogs and localizations from deeper upcoming wide-field surveys, like the Euclid Wide Survey \citep[EWS;][]{euclid_wide} and the Legacy Survey of Space and Time \citep[LSST;][]{lsst}.

\software{
{\tt astropy} \citep{astropy13, astropy18, astropy22},
{\tt matplotlib} \citep{matplotlib},
{\tt numpy} \citep{numpy}, 
{\tt pandas} \citep{reback2020pandas}, 
{\tt scipy} \citep{scipy},
{\tt FRBs/zdm} \citep{james+22_zdm, zdm_repo},
{\tt FRBs/FRB} \citep{FRB_repo},
{\tt astropath} \citep{path,astropath_repo},
{\tt mastcasjobs} \citep{white_mastcasjobs},
{\tt astroquery} \citep{astroquery},
{\tt astro-datalab/datalab} \citep{astrodatalab}
}

\section*{Acknowledgments}

We thank Clancy James for useful discussions about weighting FRB population distributions by the PATH posterior probability, $P(O_i|x)$, to reduce bias. We also thank Clancy for pointing out multiple bugs in the first-draft simulations infrastructure.

Claude Opus 5.5 was used under author supervision to assist with cleaning, refactoring, and documenting the simulation code released in the \texttt{astropath} package; all code and documentation were reviewed and verified by the authors, who take full responsibility for their accuracy.

We acknowledge that CHIME and the \kkoname{} Outrigger (KKO) are built on the traditional, ancestral, and unceded territory of the Syilx Okanagan people. KKO is situated on land leased from the Imperial Metals Corporation. We are grateful to the staff of the Dominion Radio Astrophysical Observatory, which is operated by the National Research Council of Canada. CHIME operations are funded by a grant from the NSERC Alliance Program and by support from McGill University, University of British Columbia, and University of Toronto. CHIME/FRB Outriggers are funded by a grant from the Gordon \& Betty Moore Foundation. We are grateful to Robert Kirshner for early support and encouragement of the CHIME/FRB Outriggers Project, and to Dusan Pejakovic of the Moore Foundation for continued support. CHIME was funded by a grant from the Canada Foundation for Innovation (CFI) 2012 Leading Edge Fund (Project 31170) and by contributions from the provinces of British Columbia, Qu{\'e}bec and Ontario. The CHIME/FRB Project was funded by a grant from the CFI 2015 Innovation Fund (Project 33213) and by contributions from the provinces of British Columbia and Qu{\'e}bec, and by the Dunlap Institute for Astronomy and Astrophysics at the University of Toronto. Additional support was provided by the Canadian Institute for Advanced Research (CIFAR), the Trottier Space Institute at McGill University, and the University of British Columbia. The CHIME/FRB baseband recording system is funded in part by a CFI John R. Evans Leaders Fund award to IHS.

The Legacy Surveys consist of three individual and complementary projects: the Dark Energy Camera Legacy Survey (DECaLS; Proposal ID \#2014B-0404; PIs: David Schlegel and Arjun Dey), the Beijing-Arizona Sky Survey (BASS; NOAO Prop. ID \#2015A-0801; PIs: Zhou Xu and Xiaohui Fan), and the Mayall z-band Legacy Survey (MzLS; Prop. ID \#2016A-0453; PI: Arjun Dey). DECaLS, BASS and MzLS together include data obtained, respectively, at the Blanco telescope, Cerro Tololo Inter-American Observatory, NSF’s NOIRLab; the Bok telescope, Steward Observatory, University of Arizona; and the Mayall telescope, Kitt Peak National Observatory, NOIRLab. Pipeline processing and analyses of the data were supported by NOIRLab and the Lawrence Berkeley National Laboratory (LBNL). The Legacy Surveys project is honored to be permitted to conduct astronomical research on Iolkam Du'ag (Kitt Peak), a mountain with particular significance to the Tohono O’odham Nation.

NOIRLab is operated by the Association of Universities for Research in Astronomy (AURA) under a cooperative agreement with the National Science Foundation. LBNL is managed by the Regents of the University of California under contract to the U.S. Department of Energy.

This project used data obtained with the Dark Energy Camera (DECam), which was constructed by the Dark Energy Survey (DES) collaboration. Funding for the DES Projects has been provided by the U.S. Department of Energy, the U.S. National Science Foundation, the Ministry of Science and Education of Spain, the Science and Technology Facilities Council of the United Kingdom, the Higher Education Funding Council for England, the National Center for Supercomputing Applications at the University of Illinois at Urbana-Champaign, the Kavli Institute of Cosmological Physics at the University of Chicago, Center for Cosmology and Astro-Particle Physics at the Ohio State University, the Mitchell Institute for Fundamental Physics and Astronomy at Texas A\&M University, Financiadora de Estudos e Projetos, Fundacao Carlos Chagas Filho de Amparo, Financiadora de Estudos e Projetos, Fundacao Carlos Chagas Filho de Amparo a Pesquisa do Estado do Rio de Janeiro, Conselho Nacional de Desenvolvimento Cientifico e Tecnologico and the Ministerio da Ciencia, Tecnologia e Inovacao, the Deutsche Forschungsgemeinschaft and the Collaborating Institutions in the Dark Energy Survey. The Collaborating Institutions are Argonne National Laboratory, the University of California at Santa Cruz, the University of Cambridge, Centro de Investigaciones Energeticas, Medioambientales y Tecnologicas-Madrid, the University of Chicago, University College London, the DES-Brazil Consortium, the University of Edinburgh, the Eidgenossische Technische Hochschule (ETH) Zurich, Fermi National Accelerator Laboratory, the University of Illinois at Urbana-Champaign, the Institut de Ciencies de l'Espai (IEEC/CSIC), the Institut de Fisica d'Altes Energies, Lawrence Berkeley National Laboratory, the Ludwig Maximilians Universitat Munchen and the associated Excellence Cluster Universe, the University of Michigan, NSF’s NOIRLab, the University of Nottingham, the Ohio State University, the University of Pennsylvania, the University of Portsmouth, SLAC National Accelerator Laboratory, Stanford University, the University of Sussex, and Texas A\&M University.

BASS is a key project of the Telescope Access Program (TAP), which has been funded by the National Astronomical Observatories of China, the Chinese Academy of Sciences (the Strategic Priority Research Program ``The Emergence of Cosmological Structures'' Grant \#XDB09000000), and the Special Fund for Astronomy from the Ministry of Finance. The BASS is also supported by the External Cooperation Program of Chinese Academy of Sciences (Grant \#114A11KYSB20160057), and Chinese National Natural Science Foundation (Grant \#12120101003, \#11433005).

The Legacy Survey team makes use of data products from the Near-Earth Object Wide-field Infrared Survey Explorer (NEOWISE), which is a project of the Jet Propulsion Laboratory/California Institute of Technology. NEOWISE is funded by the National Aeronautics and Space Administration.

The Legacy Surveys imaging of the DESI footprint is supported by the Director, Office of Science, Office of High Energy Physics of the U.S. Department of Energy under Contract No. DE-AC02-05CH1123, by the National Energy Research Scientific Computing Center, a DOE Office of Science User Facility under the same contract; and by the U.S. National Science Foundation, Division of Astronomical Sciences under Contract No. AST-0950945 to NOAO.

The Pan-STARRS1 Surveys (PS1) and the PS1 public science archive have been made possible through contributions by the Institute for Astronomy, the University of Hawaii, the Pan-STARRS Project Office, the Max-Planck Society and its participating institutes, the Max Planck Institute for Astronomy, Heidelberg and the Max Planck Institute for Extraterrestrial Physics, Garching, The Johns Hopkins University, Durham University, the University of Edinburgh, the Queen's University Belfast, the Harvard-Smithsonian Center for Astrophysics, the Las Cumbres Observatory Global Telescope Network Incorporated, the National Central University of Taiwan, the Space Telescope Science Institute, the National Aeronautics and Space Administration under Grant No. NNX08AR22G issued through the Planetary Science Division of the NASA Science Mission Directorate, the National Science Foundation Grant No. AST–1238877, the University of Maryland, Eotvos Lorand University (ELTE), the Los Alamos National Laboratory, and the Gordon and Betty Moore Foundation.

The Hyper Suprime-Cam (HSC) collaboration includes the astronomical communities of Japan and Taiwan, and Princeton University. The HSC instrumentation and software were developed by the National Astronomical Observatory of Japan (NAOJ), the Kavli Institute for the Physics and Mathematics of the Universe (Kavli IPMU), the University of Tokyo, the High Energy Accelerator Research Organization (KEK), the Academia Sinica Institute for Astronomy and Astrophysics in Taiwan (ASIAA), and Princeton University. Funding was contributed by the FIRST program from Japanese Cabinet Office, the Ministry of Education, Culture, Sports, Science and Technology (MEXT), the Japan Society for the Promotion of Science (JSPS), Japan Science and Technology Agency (JST), the Toray Science Foundation, NAOJ, Kavli IPMU, KEK, ASIAA, and Princeton University. 

This research uses services or data provided by the Astro Data Lab, which is part of the Community Science and Data Center (CSDC) Program of NSF NOIRLab. NOIRLab is operated by the Association of Universities for Research in Astronomy (AURA), Inc. under a cooperative agreement with the U.S. National Science Foundation.

\allacks


\bibliographystyle{aasjournal}
\bibliography{references}

@ARTICLE{astropy13,
       author = {{Astropy Collaboration} and {Robitaille}, Thomas P. and {Tollerud}, Erik J. and {Greenfield}, Perry and {Droettboom}, Michael and {Bray}, Erik and {Aldcroft}, Tom and {Davis}, Matt and {Ginsburg}, Adam and {Price-Whelan}, Adrian M. and {Kerzendorf}, Wolfgang E. and {Conley}, Alexander and {Crighton}, Neil and {Barbary}, Kyle and {Muna}, Demitri and {Ferguson}, Henry and {Grollier}, Fr{\'e}d{\'e}ric and {Parikh}, Madhura M. and {Nair}, Prasanth H. and {Unther}, Hans M. and {Deil}, Christoph and {Woillez}, Julien and {Conseil}, Simon and {Kramer}, Roban and {Turner}, James E.~H. and {Singer}, Leo and {Fox}, Ryan and {Weaver}, Benjamin A. and {Zabalza}, Victor and {Edwards}, Zachary I. and {Azalee Bostroem}, K. and {Burke}, D.~J. and {Casey}, Andrew R. and {Crawford}, Steven M. and {Dencheva}, Nadia and {Ely}, Justin and {Jenness}, Tim and {Labrie}, Kathleen and {Lim}, Pey Lian and {Pierfederici}, Francesco and {Pontzen}, Andrew and {Ptak}, Andy and {Refsdal}, Brian and {Servillat}, Mathieu and {Streicher}, Ole},
        title = "{Astropy: A community Python package for astronomy}",
      journal = {\aap},
         year = 2013,
        month = oct,
       volume = {558},
          eid = {A33},
        pages = {A33},
          doi = {10.1051/0004-6361/201322068},
archivePrefix = {arXiv},
       eprint = {1307.6212},
 primaryClass = {astro-ph.IM},
       adsurl = {https://ui.adsabs.harvard.edu/abs/2013A&A...558A..33A}
}

@ARTICLE{astropy18,
       author = {{Astropy Collaboration} and {Price-Whelan}, A.~M. and {Sip{\H{o}}cz}, B.~M. and {G{\"u}nther}, H.~M. and {Lim}, P.~L. and {Crawford}, S.~M. and {Conseil}, S. and {Shupe}, D.~L. and {Craig}, M.~W. and {Dencheva}, N. and {Ginsburg}, A. and {VanderPlas}, J.~T. and {Bradley}, L.~D. and {P{\'e}rez-Su{\'a}rez}, D. and {de Val-Borro}, M. and {Aldcroft}, T.~L. and {Cruz}, K.~L. and {Robitaille}, T.~P. and {Tollerud}, E.~J. and {Ardelean}, C. and {Babej}, T. and {Bach}, Y.~P. and {Bachetti}, M. and {Bakanov}, A.~V. and {Bamford}, S.~P. and {Barentsen}, G. and {Barmby}, P. and {Baumbach}, A. and {Berry}, K.~L. and {Biscani}, F. and {Boquien}, M. and {Bostroem}, K.~A. and {Bouma}, L.~G. and {Brammer}, G.~B. and {Bray}, E.~M. and {Breytenbach}, H. and {Buddelmeijer}, H. and {Burke}, D.~J. and {Calderone}, G. and {Cano Rodr{\'\i}guez}, J.~L. and {Cara}, M. and {Cardoso}, J.~V.~M. and {Cheedella}, S. and {Copin}, Y. and {Corrales}, L. and {Crichton}, D. and {D'Avella}, D. and {Deil}, C. and {Depagne}, {\'E}. and {Dietrich}, J.~P. and {Donath}, A. and {Droettboom}, M. and {Earl}, N. and {Erben}, T. and {Fabbro}, S. and {Ferreira}, L.~A. and {Finethy}, T. and {Fox}, R.~T. and {Garrison}, L.~H. and {Gibbons}, S.~L.~J. and {Goldstein}, D.~A. and {Gommers}, R. and {Greco}, J.~P. and {Greenfield}, P. and {Groener}, A.~M. and {Grollier}, F. and {Hagen}, A. and {Hirst}, P. and {Homeier}, D. and {Horton}, A.~J. and {Hosseinzadeh}, G. and {Hu}, L. and {Hunkeler}, J.~S. and {Ivezi{\'c}}, {\v{Z}}. and {Jain}, A. and {Jenness}, T. and {Kanarek}, G. and {Kendrew}, S. and {Kern}, N.~S. and {Kerzendorf}, W.~E. and {Khvalko}, A. and {King}, J. and {Kirkby}, D. and {Kulkarni}, A.~M. and {Kumar}, A. and {Lee}, A. and {Lenz}, D. and {Littlefair}, S.~P. and {Ma}, Z. and {Macleod}, D.~M. and {Mastropietro}, M. and {McCully}, C. and {Montagnac}, S. and {Morris}, B.~M. and {Mueller}, M. and {Mumford}, S.~J. and {Muna}, D. and {Murphy}, N.~A. and {Nelson}, S. and {Nguyen}, G.~H. and {Ninan}, J.~P. and {N{\"o}the}, M. and {Ogaz}, S. and {Oh}, S. and {Parejko}, J.~K. and {Parley}, N. and {Pascual}, S. and {Patil}, R. and {Patil}, A.~A. and {Plunkett}, A.~L. and {Prochaska}, J.~X. and {Rastogi}, T. and {Reddy Janga}, V. and {Sabater}, J. and {Sakurikar}, P. and {Seifert}, M. and {Sherbert}, L.~E. and {Sherwood-Taylor}, H. and {Shih}, A.~Y. and {Sick}, J. and {Silbiger}, M.~T. and {Singanamalla}, S. and {Singer}, L.~P. and {Sladen}, P.~H. and {Sooley}, K.~A. and {Sornarajah}, S. and {Streicher}, O. and {Teuben}, P. and {Thomas}, S.~W. and {Tremblay}, G.~R. and {Turner}, J.~E.~H. and {Terr{\'o}n}, V. and {van Kerkwijk}, M.~H. and {de la Vega}, A. and {Watkins}, L.~L. and {Weaver}, B.~A. and {Whitmore}, J.~B. and {Woillez}, J. and {Zabalza}, V. and {Astropy Contributors}},
        title = "{The Astropy Project: Building an Open-science Project and Status of the v2.0 Core Package}",
      journal = {\aj},
         year = 2018,
        month = sep,
       volume = {156},
       number = {3},
          eid = {123},
        pages = {123},
          doi = {10.3847/1538-3881/aabc4f},
archivePrefix = {arXiv},
       eprint = {1801.02634},
 primaryClass = {astro-ph.IM},
       adsurl = {https://ui.adsabs.harvard.edu/abs/2018AJ....156..123A}
}

@ARTICLE{astropy22,
       author = {{Astropy Collaboration} and {Price-Whelan}, Adrian M. and {Lim}, Pey Lian and {Earl}, Nicholas and {Starkman}, Nathaniel and {Bradley}, Larry and {Shupe}, David L. and {Patil}, Aarya A. and {Corrales}, Lia and {Brasseur}, C.~E. and {N{\"o}the}, Maximilian and {Donath}, Axel and {Tollerud}, Erik and {Morris}, Brett M. and {Ginsburg}, Adam and {Vaher}, Eero and {Weaver}, Benjamin A. and {Tocknell}, James and {Jamieson}, William and {van Kerkwijk}, Marten H. and {Robitaille}, Thomas P. and {Merry}, Bruce and {Bachetti}, Matteo and {G{\"u}nther}, H. Moritz and {Aldcroft}, Thomas L. and {Alvarado-Montes}, Jaime A. and {Archibald}, Anne M. and {B{\'o}di}, Attila and {Bapat}, Shreyas and {Barentsen}, Geert and {Baz{\'a}n}, Juanjo and {Biswas}, Manish and {Boquien}, M{\'e}d{\'e}ric and {Burke}, D.~J. and {Cara}, Daria and {Cara}, Mihai and {Conroy}, Kyle E. and {Conseil}, Simon and {Craig}, Matthew W. and {Cross}, Robert M. and {Cruz}, Kelle L. and {D'Eugenio}, Francesco and {Dencheva}, Nadia and {Devillepoix}, Hadrien A.~R. and {Dietrich}, J{\"o}rg P. and {Eigenbrot}, Arthur Davis and {Erben}, Thomas and {Ferreira}, Leonardo and {Foreman-Mackey}, Daniel and {Fox}, Ryan and {Freij}, Nabil and {Garg}, Suyog and {Geda}, Robel and {Glattly}, Lauren and {Gondhalekar}, Yash and {Gordon}, Karl D. and {Grant}, David and {Greenfield}, Perry and {Groener}, Austen M. and {Guest}, Steve and {Gurovich}, Sebastian and {Handberg}, Rasmus and {Hart}, Akeem and {Hatfield-Dodds}, Zac and {Homeier}, Derek and {Hosseinzadeh}, Griffin and {Jenness}, Tim and {Jones}, Craig K. and {Joseph}, Prajwel and {Kalmbach}, J. Bryce and {Karamehmetoglu}, Emir and {Ka{\l}uszy{\'n}ski}, Miko{\l}aj and {Kelley}, Michael S.~P. and {Kern}, Nicholas and {Kerzendorf}, Wolfgang E. and {Koch}, Eric W. and {Kulumani}, Shankar and {Lee}, Antony and {Ly}, Chun and {Ma}, Zhiyuan and {MacBride}, Conor and {Maljaars}, Jakob M. and {Muna}, Demitri and {Murphy}, N.~A. and {Norman}, Henrik and {O'Steen}, Richard and {Oman}, Kyle A. and {Pacifici}, Camilla and {Pascual}, Sergio and {Pascual-Granado}, J. and {Patil}, Rohit R. and {Perren}, Gabriel I. and {Pickering}, Timothy E. and {Rastogi}, Tanuj and {Roulston}, Benjamin R. and {Ryan}, Daniel F. and {Rykoff}, Eli S. and {Sabater}, Jose and {Sakurikar}, Parikshit and {Salgado}, Jes{\'u}s and {Sanghi}, Aniket and {Saunders}, Nicholas and {Savchenko}, Volodymyr and {Schwardt}, Ludwig and {Seifert-Eckert}, Michael and {Shih}, Albert Y. and {Jain}, Anany Shrey and {Shukla}, Gyanendra and {Sick}, Jonathan and {Simpson}, Chris and {Singanamalla}, Sudheesh and {Singer}, Leo P. and {Singhal}, Jaladh and {Sinha}, Manodeep and {Sip{\H{o}}cz}, Brigitta M. and {Spitler}, Lee R. and {Stansby}, David and {Streicher}, Ole and {{\v{S}}umak}, Jani and {Swinbank}, John D. and {Taranu}, Dan S. and {Tewary}, Nikita and {Tremblay}, Grant R. and {de Val-Borro}, Miguel and {Van Kooten}, Samuel J. and {Vasovi{\'c}}, Zlatan and {Verma}, Shresth and {de Miranda Cardoso}, Jos{\'e} Vin{\'\i}cius and {Williams}, Peter K.~G. and {Wilson}, Tom J. and {Winkel}, Benjamin and {Wood-Vasey}, W.~M. and {Xue}, Rui and {Yoachim}, Peter and {Zhang}, Chen and {Zonca}, Andrea and {Astropy Project Contributors}},
        title = "{The Astropy Project: Sustaining and Growing a Community-oriented Open-source Project and the Latest Major Release (v5.0) of the Core Package}",
      journal = {\apj},
         year = 2022,
        month = aug,
       volume = {935},
       number = {2},
          eid = {167},
        pages = {167},
          doi = {10.3847/1538-4357/ac7c74},
archivePrefix = {arXiv},
       eprint = {2206.14220},
 primaryClass = {astro-ph.IM},
       adsurl = {https://ui.adsabs.harvard.edu/abs/2022ApJ...935..167A}
}

@ARTICLE{matplotlib,
       author = {{Hunter}, John D.},
        title = "{Matplotlib: A 2D Graphics Environment}",
      journal = {Computing in Science and Engineering},
         year = 2007,
        month = may,
       volume = {9},
       number = {3},
        pages = {90-95},
          doi = {10.1109/MCSE.2007.55},
       adsurl = {https://ui.adsabs.harvard.edu/abs/2007CSE.....9...90H}
}

@ARTICLE{numpy,
       author = {{Harris}, Charles R. and {Millman}, K. Jarrod and {van der Walt}, St{\'e}fan J. and {Gommers}, Ralf and {Virtanen}, Pauli and {Cournapeau}, David and {Wieser}, Eric and {Taylor}, Julian and {Berg}, Sebastian and {Smith}, Nathaniel J. and {Kern}, Robert and {Picus}, Matti and {Hoyer}, Stephan and {van Kerkwijk}, Marten H. and {Brett}, Matthew and {Haldane}, Allan and {del R{\'\i}o}, Jaime Fern{\'a}ndez and {Wiebe}, Mark and {Peterson}, Pearu and {G{\'e}rard-Marchant}, Pierre and {Sheppard}, Kevin and {Reddy}, Tyler and {Weckesser}, Warren and {Abbasi}, Hameer and {Gohlke}, Christoph and {Oliphant}, Travis E.},
        title = "{Array programming with NumPy}",
      journal = {\nat},
         year = 2020,
        month = sep,
       volume = {585},
       number = {7825},
        pages = {357-362},
          doi = {10.1038/s41586-020-2649-2},
archivePrefix = {arXiv},
       eprint = {2006.10256},
 primaryClass = {cs.MS},
       adsurl = {https://ui.adsabs.harvard.edu/abs/2020Natur.585..357H}
}

@ARTICLE{scipy,
  author  = {Virtanen, Pauli and Gommers, Ralf and Oliphant, Travis E. and
            Haberland, Matt and Reddy, Tyler and Cournapeau, David and
            Burovski, Evgeni and Peterson, Pearu and Weckesser, Warren and
            Bright, Jonathan and {van der Walt}, St{\'e}fan J. and
            Brett, Matthew and Wilson, Joshua and Millman, K. Jarrod and
            Mayorov, Nikolay and Nelson, Andrew R. J. and Jones, Eric and
            Kern, Robert and Larson, Eric and Carey, C J and
            Polat, {\.I}lhan and Feng, Yu and Moore, Eric W. and
            {VanderPlas}, Jake and Laxalde, Denis and Perktold, Josef and
            Cimrman, Robert and Henriksen, Ian and Quintero, E. A. and
            Harris, Charles R. and Archibald, Anne M. and
            Ribeiro, Ant{\^o}nio H. and Pedregosa, Fabian and
            {van Mulbregt}, Paul and {SciPy 1.0 Contributors}},
  title   = {{{SciPy} 1.0: Fundamental Algorithms for Scientific
            Computing in Python}},
  journal = {Nature Methods},
  year    = {2020},
  volume  = {17},
  pages   = {261--272},
  adsurl  = {https://rdcu.be/b08Wh},
  doi     = {10.1038/s41592-019-0686-2},
}

@misc{white_mastcasjobs,
  author = {White, Richard L.},
  title  = {{mastcasjobs: A Python interface to the MAST CasJobs server}},
  year   = 2021,
  url    = {https://github.com/rlwastro/mastcasjobs}
}

@article{astroquery,
  author  = {Ginsburg, Adam and Sip{\H o}cz, Brigitta M. and Brasseur, C.~E. and
             Cowperthwaite, Philip S. and Craig, Matthew W. and Deil, Christoph and
             Guillochon, James and Guzman, Giannina and Liedtke, Simon and
             Lim, Pey Lian and Lockhart, Kelly E. and Mommert, Michael and
             Morris, Brett M. and Norman, Henrik and Parikh, Madhura and
             Persson, Magnus V. and Robitaille, Thomas P. and Segovia, Juan-Carlos and
             Singer, Leo P. and Tollerud, Erik J. and de Val-Borro, Miguel and
             Valtchanov, Ivan and Woillez, Julien and
             {The Astroquery collaboration}},
  title   = {{Astroquery: An Astronomical Web-querying Package in Python}},
  journal = {AJ},
  year    = 2019,
  volume  = {157},
  pages   = {98},
  doi     = {10.3847/1538-3881/aafc33}
}

@MISC{reback2020pandas,
    author       = {{The Pandas Development Team}},
    title        = {pandas-dev/pandas: Pandas},
    month        = feb,
    year         = 2020,
    publisher    = {Zenodo},
    version      = {latest},
    doi          = {10.5281/zenodo.3509134},
    url          = {https://doi.org/10.5281/zenodo.3509134}
}

@ARTICLE{lsst,
       author = {{Ivezi{\'c}}, {\v{Z}}eljko and {Kahn}, Steven M. and {Tyson}, J. Anthony and {Abel}, Bob and {Acosta}, Emily and {Allsman}, Robyn and {Alonso}, David and {AlSayyad}, Yusra and {Anderson}, Scott F. and {Andrew}, John and {Angel}, James Roger P. and {Angeli}, George Z. and {Ansari}, Reza and {Antilogus}, Pierre and {Araujo}, Constanza and {Armstrong}, Robert and {Arndt}, Kirk T. and {Astier}, Pierre and {Aubourg}, {\'E}ric and {Auza}, Nicole and {Axelrod}, Tim S. and {Bard}, Deborah J. and {Barr}, Jeff D. and {Barrau}, Aurelian and {Bartlett}, James G. and {Bauer}, Amanda E. and {Bauman}, Brian J. and {Baumont}, Sylvain and {Bechtol}, Ellen and {Bechtol}, Keith and {Becker}, Andrew C. and {Becla}, Jacek and {Beldica}, Cristina and {Bellavia}, Steve and {Bianco}, Federica B. and {Biswas}, Rahul and {Blanc}, Guillaume and {Blazek}, Jonathan and {Blandford}, Roger D. and {Bloom}, Josh S. and {Bogart}, Joanne and {Bond}, Tim W. and {Booth}, Michael T. and {Borgland}, Anders W. and {Borne}, Kirk and {Bosch}, James F. and {Boutigny}, Dominique and {Brackett}, Craig A. and {Bradshaw}, Andrew and {Brandt}, William Nielsen and {Brown}, Michael E. and {Bullock}, James S. and {Burchat}, Patricia and {Burke}, David L. and {Cagnoli}, Gianpietro and {Calabrese}, Daniel and {Callahan}, Shawn and {Callen}, Alice L. and {Carlin}, Jeffrey L. and {Carlson}, Erin L. and {Chandrasekharan}, Srinivasan and {Charles-Emerson}, Glenaver and {Chesley}, Steve and {Cheu}, Elliott C. and {Chiang}, Hsin-Fang and {Chiang}, James and {Chirino}, Carol and {Chow}, Derek and {Ciardi}, David R. and {Claver}, Charles F. and {Cohen-Tanugi}, Johann and {Cockrum}, Joseph J. and {Coles}, Rebecca and {Connolly}, Andrew J. and {Cook}, Kem H. and {Cooray}, Asantha and {Covey}, Kevin R. and {Cribbs}, Chris and {Cui}, Wei and {Cutri}, Roc and {Daly}, Philip N. and {Daniel}, Scott F. and {Daruich}, Felipe and {Daubard}, Guillaume and {Daues}, Greg and {Dawson}, William and {Delgado}, Francisco and {Dellapenna}, Alfred and {de Peyster}, Robert and {de Val-Borro}, Miguel and {Digel}, Seth W. and {Doherty}, Peter and {Dubois}, Richard and {Dubois-Felsmann}, Gregory P. and {Durech}, Josef and {Economou}, Frossie and {Eifler}, Tim and {Eracleous}, Michael and {Emmons}, Benjamin L. and {Fausti Neto}, Angelo and {Ferguson}, Henry and {Figueroa}, Enrique and {Fisher-Levine}, Merlin and {Focke}, Warren and {Foss}, Michael D. and {Frank}, James and {Freemon}, Michael D. and {Gangler}, Emmanuel and {Gawiser}, Eric and {Geary}, John C. and {Gee}, Perry and {Geha}, Marla and {Gessner}, Charles J.~B. and {Gibson}, Robert R. and {Gilmore}, D. Kirk and {Glanzman}, Thomas and {Glick}, William and {Goldina}, Tatiana and {Goldstein}, Daniel A. and {Goodenow}, Iain and {Graham}, Melissa L. and {Gressler}, William J. and {Gris}, Philippe and {Guy}, Leanne P. and {Guyonnet}, Augustin and {Haller}, Gunther and {Harris}, Ron and {Hascall}, Patrick A. and {Haupt}, Justine and {Hernandez}, Fabio and {Herrmann}, Sven and {Hileman}, Edward and {Hoblitt}, Joshua and {Hodgson}, John A. and {Hogan}, Craig and {Howard}, James D. and {Huang}, Dajun and {Huffer}, Michael E. and {Ingraham}, Patrick and {Innes}, Walter R. and {Jacoby}, Suzanne H. and {Jain}, Bhuvnesh and {Jammes}, Fabrice and {Jee}, M. James and {Jenness}, Tim and {Jernigan}, Garrett and {Jevremovi{\'c}}, Darko and {Johns}, Kenneth and {Johnson}, Anthony S. and {Johnson}, Margaret W.~G. and {Jones}, R. Lynne and {Juramy-Gilles}, Claire and {Juri{\'c}}, Mario and {Kalirai}, Jason S. and {Kallivayalil}, Nitya J. and {Kalmbach}, Bryce and {Kantor}, Jeffrey P. and {Karst}, Pierre and {Kasliwal}, Mansi M. and {Kelly}, Heather and {Kessler}, Richard and {Kinnison}, Veronica and {Kirkby}, David and {Knox}, Lloyd and {Kotov}, Ivan V. and {Krabbendam}, Victor L. and {Krughoff}, K. Simon and {Kub{\'a}nek}, Petr and {Kuczewski}, John and {Kulkarni}, Shri and {Ku}, John and {Kurita}, Nadine R. and {Lage}, Craig S. and {Lambert}, Ron and {Lange}, Travis and {Langton}, J. Brian and {Le Guillou}, Laurent and {Levine}, Deborah and {Liang}, Ming and {Lim}, Kian-Tat and {Lintott}, Chris J. and {Long}, Kevin E. and {Lopez}, Margaux and {Lotz}, Paul J. and {Lupton}, Robert H. and {Lust}, Nate B. and {MacArthur}, Lauren A. and {Mahabal}, Ashish and {Mandelbaum}, Rachel and {Markiewicz}, Thomas W. and {Marsh}, Darren S. and {Marshall}, Philip J. and {Marshall}, Stuart and {May}, Morgan and {McKercher}, Robert and {McQueen}, Michelle and {Meyers}, Joshua and {Migliore}, Myriam and {Miller}, Michelle and {Mills}, David J.},
        title = "{LSST: From Science Drivers to Reference Design and Anticipated Data Products}",
      journal = {\apj},
         year = 2019,
        month = mar,
       volume = {873},
       number = {2},
          eid = {111},
        pages = {111},
          doi = {10.3847/1538-4357/ab042c},
archivePrefix = {arXiv},
       eprint = {0805.2366},
 primaryClass = {astro-ph},
       adsurl = {https://ui.adsabs.harvard.edu/abs/2019ApJ...873..111I}
}

@ARTICLE{euclid_wide,
       author = {{Euclid Collaboration} and {Scaramella}, R. and {Amiaux}, J. and {Mellier}, Y. and {Burigana}, C. and {Carvalho}, C.~S. and {Cuillandre}, J.-C. and {Da Silva}, A. and {Derosa}, A. and {Dinis}, J. and {Maiorano}, E. and {Maris}, M. and {Tereno}, I. and {Laureijs}, R. and {Boenke}, T. and {Buenadicha}, G. and {Dupac}, X. and {Gaspar Venancio}, L.~M. and {G{\'o}mez-{\'A}lvarez}, P. and {Hoar}, J. and {Lorenzo Alvarez}, J. and {Racca}, G.~D. and {Saavedra-Criado}, G. and {Schwartz}, J. and {Vavrek}, R. and {Schirmer}, M. and {Aussel}, H. and {Azzollini}, R. and {Cardone}, V.~F. and {Cropper}, M. and {Ealet}, A. and {Garilli}, B. and {Gillard}, W. and {Granett}, B.~R. and {Guzzo}, L. and {Hoekstra}, H. and {Jahnke}, K. and {Kitching}, T. and {Maciaszek}, T. and {Meneghetti}, M. and {Miller}, L. and {Nakajima}, R. and {Niemi}, S.~M. and {Pasian}, F. and {Percival}, W.~J. and {Pottinger}, S. and {Sauvage}, M. and {Scodeggio}, M. and {Wachter}, S. and {Zacchei}, A. and {Aghanim}, N. and {Amara}, A. and {Auphan}, T. and {Auricchio}, N. and {Awan}, S. and {Balestra}, A. and {Bender}, R. and {Bodendorf}, C. and {Bonino}, D. and {Branchini}, E. and {Brau-Nogue}, S. and {Brescia}, M. and {Candini}, G.~P. and {Capobianco}, V. and {Carbone}, C. and {Carlberg}, R.~G. and {Carretero}, J. and {Casas}, R. and {Castander}, F.~J. and {Castellano}, M. and {Cavuoti}, S. and {Cimatti}, A. and {Cledassou}, R. and {Congedo}, G. and {Conselice}, C.~J. and {Conversi}, L. and {Copin}, Y. and {Corcione}, L. and {Costille}, A. and {Courbin}, F. and {Degaudenzi}, H. and {Douspis}, M. and {Dubath}, F. and {Duncan}, C.~A.~J. and {Dusini}, S. and {Farrens}, S. and {Ferriol}, S. and {Fosalba}, P. and {Fourmanoit}, N. and {Frailis}, M. and {Franceschi}, E. and {Franzetti}, P. and {Fumana}, M. and {Gillis}, B. and {Giocoli}, C. and {Grazian}, A. and {Grupp}, F. and {Haugan}, S.~V.~H. and {Holmes}, W. and {Hormuth}, F. and {Hudelot}, P. and {Kermiche}, S. and {Kiessling}, A. and {Kilbinger}, M. and {Kohley}, R. and {Kubik}, B. and {K{\"u}mmel}, M. and {Kunz}, M. and {Kurki-Suonio}, H. and {Lahav}, O. and {Ligori}, S. and {Lilje}, P.~B. and {Lloro}, I. and {Mansutti}, O. and {Marggraf}, O. and {Markovic}, K. and {Marulli}, F. and {Massey}, R. and {Maurogordato}, S. and {Melchior}, M. and {Merlin}, E. and {Meylan}, G. and {Mohr}, J.~J. and {Moresco}, M. and {Morin}, B. and {Moscardini}, L. and {Munari}, E. and {Nichol}, R.~C. and {Padilla}, C. and {Paltani}, S. and {Peacock}, J. and {Pedersen}, K. and {Pettorino}, V. and {Pires}, S. and {Poncet}, M. and {Popa}, L. and {Pozzetti}, L. and {Raison}, F. and {Rebolo}, R. and {Rhodes}, J. and {Rix}, H.-W. and {Roncarelli}, M. and {Rossetti}, E. and {Saglia}, R. and {Schneider}, P. and {Schrabback}, T. and {Secroun}, A. and {Seidel}, G. and {Serrano}, S. and {Sirignano}, C. and {Sirri}, G. and {Skottfelt}, J. and {Stanco}, L. and {Starck}, J.~L. and {Tallada-Cresp{\'\i}}, P. and {Tavagnacco}, D. and {Taylor}, A.~N. and {Teplitz}, H.~I. and {Toledo-Moreo}, R. and {Torradeflot}, F. and {Trifoglio}, M. and {Valentijn}, E.~A. and {Valenziano}, L. and {Verdoes Kleijn}, G.~A. and {Wang}, Y. and {Welikala}, N. and {Weller}, J. and {Wetzstein}, M. and {Zamorani}, G. and {Zoubian}, J. and {Andreon}, S. and {Baldi}, M. and {Bardelli}, S. and {Boucaud}, A. and {Camera}, S. and {Di Ferdinando}, D. and {Fabbian}, G. and {Farinelli}, R. and {Galeotta}, S. and {Graci{\'a}-Carpio}, J. and {Maino}, D. and {Medinaceli}, E. and {Mei}, S. and {Neissner}, C. and {Polenta}, G. and {Renzi}, A. and {Romelli}, E. and {Rosset}, C. and {Sureau}, F. and {Tenti}, M. and {Vassallo}, T. and {Zucca}, E. and {Baccigalupi}, C. and {Balaguera-Antol{\'\i}nez}, A. and {Battaglia}, P. and {Biviano}, A. and {Borgani}, S. and {Bozzo}, E. and {Cabanac}, R. and {Cappi}, A.},
        title = "{Euclid preparation. I. The Euclid Wide Survey}",
      journal = {\aap},
         year = 2022,
        month = jun,
       volume = {662},
          eid = {A112},
        pages = {A112},
          doi = {10.1051/0004-6361/202141938},
archivePrefix = {arXiv},
       eprint = {2108.01201},
 primaryClass = {astro-ph.CO},
       adsurl = {https://ui.adsabs.harvard.edu/abs/2022A&A...662A.112E}
}

@software{astropath_repo,
  author       = {J. Xavier Prochaska and
                  Kshitij Aggarwal and
                  Lordrick A. Kahinga and
                  Shriharsh Tendulkar and
                  Clancy W. James},
  title        = {FRBs/astropath: Long overdue release of this
                   package
                  },
  month        = apr,
  year         = 2026,
  publisher    = {Zenodo},
  version      = {v1.0},
  doi          = {10.5281/zenodo.19629853},
  url          = {https://doi.org/10.5281/zenodo.19629853},
  swhid        = {swh:1:dir:27fc320bacb7f1ffdd352d43925c08c0efb9d824
                   ;origin=https://doi.org/10.5281/zenodo.19629852;vi
                   sit=swh:1:snp:2a051c02049a636b64b928e8e0242eee16e7
                   463a;anchor=swh:1:rel:795f81bd448a0f3c5ff34eb17178
                   e0063ea12c13;path=FRBs-astropath-4ab7d74
                  },
}

@article{astrodatalab,
  author  = {Nikutta, Robert and Fitzpatrick, Mike and Scott, Adam and Weaver, Benjamin A.},
  title   = {Data Lab -- A Community Science Platform},
  journal = {Astronomy and Computing},
  year    = 2020,
  volume  = {33},
  pages   = {100411},
  doi     = {10.1016/j.ascom.2020.100411}
}

@software{FRB_repo,
  author       = {J. Xavier Prochaska and
                  Sunil Simha and
                  Alexandra Mannings and
                  Kasper E. Heintz and
                  Lluis Mas-Ribas and
                  Casey Law and
                  Alexa Gordon and
                  Nicolas Tejos and
                  Jay S. Chittidi and
                  Shivani Bhandari and
                  Emma Platts and
                  Kshitij Aggarwal and
                  Yuxin Dong and
                  Lachlan Marnoch and
                  Mohit Bhardwaj and
                  Lordrick A. Kahinga and
                  Tarraneh Eftekhari and
                  Charles D. Kilpatrick and
                  Bridget C. Andersen and
                  Fabian Jankowski and
                  In{\'e}s Pastor-Marazuela and
                  Ryan M. Shannon and
                  Marcel Neeleman},
  title        = {FRBs/FRB: Release for Shannon+2025 (ICS) paper},
  month        = feb,
  year         = 2025,
  publisher    = {Zenodo},
  version      = {v2.2},
  doi          = {10.5281/zenodo.14804392},
  url          = {https://doi.org/10.5281/zenodo.14804392},
  swhid        = {swh:1:dir:0a505661ba7bb394f84d59902250f0bba276e39e
                   ;origin=https://doi.org/10.5281/zenodo.3403650;vis
                   it=swh:1:snp:18626462112ce84d6a08a00e2a3973860eeb4
                   649;anchor=swh:1:rel:c97b567efbdceedb932a2e4dd57a9
                   30b2fb94b29;path=FRBs-FRB-a2dd9e2
                  },
}

@software{zdm_repo,
  author       = {J. Xavier Prochaska and
                  Jay Baptista and
                  Esan Mouli Ghosh and
                  Clancy James},
  title        = {FRBs/zdm: Varying F paper},
  month        = jul,
  year         = 2023,
  publisher    = {Zenodo},
  version      = {0.3},
  doi          = {10.5281/zenodo.8192369},
  url          = {https://doi.org/10.5281/zenodo.8192369},
}

@ARTICLE{schulze+21,
       author = {{Schulze}, Steve and {Yaron}, Ofer and {Sollerman}, Jesper and {Leloudas}, Giorgos and {Gal}, Amit and {Wright}, Angus H. and {Lunnan}, Ragnhild and {Gal-Yam}, Avishay and {Ofek}, Eran O. and {Perley}, Daniel A. and {Filippenko}, Alexei V. and {Kasliwal}, Mansi M. and {Kulkarni}, Shrinivas R. and {Neill}, James D. and {Nugent}, Peter E. and {Quimby}, Robert M. and {Sullivan}, Mark and {Strotjohann}, Nora Linn and {Arcavi}, Iair and {Ben-Ami}, Sagi and {Bianco}, Federica and {Bloom}, Joshua S. and {De}, Kishalay and {Fraser}, Morgan and {Fremling}, Christoffer U. and {Horesh}, Assaf and {Johansson}, Joel and {Kelly}, Patrick L. and {Kne{\v{z}}evi{\'c}}, Nikola and {Kne{\v{z}}evi{\'c}}, Sladjana and {Maguire}, Kate and {Nyholm}, Anders and {Papadogiannakis}, Sem{\'e}li and {Petrushevska}, Tanja and {Rubin}, Adam and {Yan}, Lin and {Yang}, Yi and {Adams}, Scott M. and {Bufano}, Filomena and {Clubb}, Kelsey I. and {Foley}, Ryan J. and {Green}, Yoav and {Harmanen}, Jussi and {Ho}, Anna Y.~Q. and {Hook}, Isobel M. and {Hosseinzadeh}, Griffin and {Howell}, D. Andrew and {Kong}, Albert K.~H. and {Kotak}, Rubina and {Matheson}, Thomas and {McCully}, Curtis and {Milisavljevic}, Dan and {Pan}, Yen-Chen and {Poznanski}, Dovi and {Shivvers}, Isaac and {van Velzen}, Sjoert and {Verbeek}, Kars K.},
        title = "{The Palomar Transient Factory Core-collapse Supernova Host-galaxy Sample. I. Host-galaxy Distribution Functions and Environment Dependence of Core-collapse Supernovae}",
      journal = {\apjs},
         year = 2021,
        month = aug,
       volume = {255},
       number = {2},
          eid = {29},
        pages = {29},
          doi = {10.3847/1538-4365/abff5e},
archivePrefix = {arXiv},
       eprint = {2008.05988},
 primaryClass = {astro-ph.GA},
       adsurl = {https://ui.adsabs.harvard.edu/abs/2021ApJS..255...29S}
}

@ARTICLE{ps1_psc,
       author = {{Tachibana}, Yutaro and {Miller}, A.~A.},
        title = "{A Morphological Classification Model to Identify Unresolved PanSTARRS1 Sources: Application in the ZTF Real-time Pipeline}",
      journal = {\pasp},
         year = 2018,
        month = dec,
       volume = {130},
       number = {994},
        pages = {128001},
          doi = {10.1088/1538-3873/aae3d9},
archivePrefix = {arXiv},
       eprint = {1902.01935},
 primaryClass = {astro-ph.IM},
       adsurl = {https://ui.adsabs.harvard.edu/abs/2018PASP..130l8001T}
}

@ARTICLE{ps1_3pi,
       author = {{Flewelling}, H.~A. and {Magnier}, E.~A. and {Chambers}, K.~C. and {Heasley}, J.~N. and {Holmberg}, C. and {Huber}, M.~E. and {Sweeney}, W. and {Waters}, C.~Z. and {Calamida}, A. and {Casertano}, S. and {Chen}, X. and {Farrow}, D. and {Hasinger}, G. and {Henderson}, R. and {Long}, K.~S. and {Metcalfe}, N. and {Narayan}, G. and {Nieto-Santisteban}, M.~A. and {Norberg}, P. and {Rest}, A. and {Saglia}, R.~P. and {Szalay}, A. and {Thakar}, A.~R. and {Tonry}, J.~L. and {Valenti}, J. and {Werner}, S. and {White}, R. and {Denneau}, L. and {Draper}, P.~W. and {Hodapp}, K.~W. and {Jedicke}, R. and {Kaiser}, N. and {Kudritzki}, R.~P. and {Price}, P.~A. and {Wainscoat}, R.~J. and {Chastel}, S. and {McLean}, B. and {Postman}, M. and {Shiao}, B.},
        title = "{The Pan-STARRS1 Database and Data Products}",
      journal = {\apjs},
         year = 2020,
        month = nov,
       volume = {251},
       number = {1},
          eid = {7},
        pages = {7},
          doi = {10.3847/1538-4365/abb82d},
archivePrefix = {arXiv},
       eprint = {1612.05243},
 primaryClass = {astro-ph.IM},
       adsurl = {https://ui.adsabs.harvard.edu/abs/2020ApJS..251....7F}
}

@ARTICLE{hsc_pdr3,
       author = {{Aihara}, Hiroaki and {AlSayyad}, Yusra and {Ando}, Makoto and {Armstrong}, Robert and {Bosch}, James and {Egami}, Eiichi and {Furusawa}, Hisanori and {Furusawa}, Junko and {Harasawa}, Sumiko and {Harikane}, Yuichi and {Hsieh}, Bau-Ching and {Ikeda}, Hiroyuki and {Ito}, Kei and {Iwata}, Ikuru and {Kodama}, Tadayuki and {Koike}, Michitaro and {Kokubo}, Mitsuru and {Komiyama}, Yutaka and {Li}, Xiangchong and {Liang}, Yongming and {Lin}, Yen-Ting and {Lupton}, Robert H. and {Lust}, Nate B. and {MacArthur}, Lauren A. and {Mawatari}, Ken and {Mineo}, Sogo and {Miyatake}, Hironao and {Miyazaki}, Satoshi and {More}, Surhud and {Morishima}, Takahiro and {Murayama}, Hitoshi and {Nakajima}, Kimihiko and {Nakata}, Fumiaki and {Nishizawa}, Atsushi J. and {Oguri}, Masamune and {Okabe}, Nobuhiro and {Okura}, Yuki and {Ono}, Yoshiaki and {Osato}, Ken and {Ouchi}, Masami and {Pan}, Yen-Chen and {Plazas Malag{\'o}n}, Andr{\'e}s A. and {Price}, Paul A. and {Reed}, Sophie L. and {Rykoff}, Eli S. and {Shibuya}, Takatoshi and {Simunovic}, Mirko and {Strauss}, Michael A. and {Sugimori}, Kanako and {Suto}, Yasushi and {Suzuki}, Nao and {Takada}, Masahiro and {Takagi}, Yuhei and {Takata}, Tadafumi and {Takita}, Satoshi and {Tanaka}, Masayuki and {Tang}, Shenli and {Taranu}, Dan S. and {Terai}, Tsuyoshi and {Toba}, Yoshiki and {Turner}, Edwin L. and {Uchiyama}, Hisakazu and {Vijarnwannaluk}, Bovornpratch and {Waters}, Christopher Z. and {Yamada}, Yoshihiko and {Yamamoto}, Naoaki and {Yamashita}, Takuji},
        title = "{Third data release of the Hyper Suprime-Cam Subaru Strategic Program}",
      journal = {\pasj},
         year = 2022,
        month = apr,
       volume = {74},
       number = {2},
        pages = {247-272},
          doi = {10.1093/pasj/psab122},
archivePrefix = {arXiv},
       eprint = {2108.13045},
 primaryClass = {astro-ph.IM},
       adsurl = {https://ui.adsabs.harvard.edu/abs/2022PASJ...74..247A}
}

@ARTICLE{fong+13,
       author = {{Fong}, W. and {Berger}, E.},
        title = "{The Locations of Short Gamma-Ray Bursts as Evidence for Compact Object Binary Progenitors}",
      journal = {\apj},
         year = 2013,
        month = oct,
       volume = {776},
       number = {1},
          eid = {18},
        pages = {18},
          doi = {10.1088/0004-637X/776/1/18},
archivePrefix = {arXiv},
       eprint = {1307.0819},
 primaryClass = {astro-ph.HE},
       adsurl = {https://ui.adsabs.harvard.edu/abs/2013ApJ...776...18F}
}

@ARTICLE{ibik+24,
       author = {{Ibik}, Adaeze L. and {Drout}, Maria R. and {Gaensler}, B.~M. and {Scholz}, Paul and {Michilli}, Daniele and {Bhardwaj}, Mohit and {Kaspi}, Victoria M. and {Pleunis}, Ziggy and {Cassanelli}, Tomas and {Cook}, Amanda M. and {Dong}, Fengqiu A. and {Kaczmarek}, Jane F. and {Leung}, Calvin and {Lu}, Katherine J. and {Masui}, Kiyoshi W. and {Pearlman}, Aaron B. and {Rafiei-Ravandi}, Masoud and {Sand}, Ketan R. and {Shin}, Kaitlyn and {Smith}, Kendrick M. and {Stairs}, Ingrid H.},
        title = "{Proposed Host Galaxies of Repeating Fast Radio Burst Sources Detected by CHIME/FRB}",
      journal = {\apj},
         year = 2024,
        month = jan,
       volume = {961},
       number = {1},
          eid = {99},
        pages = {99},
          doi = {10.3847/1538-4357/ad0893},
archivePrefix = {arXiv},
       eprint = {2304.02638},
 primaryClass = {astro-ph.HE},
       adsurl = {https://ui.adsabs.harvard.edu/abs/2024ApJ...961...99I}
}

@ARTICLE{caleb+23,
       author = {{Caleb}, M. and {Driessen}, L.~N. and {Gordon}, A.~C. and {Tejos}, N. and {Bernales}, L. and {Qiu}, H. and {Chibueze}, J.~O. and {Stappers}, B.~W. and {Rajwade}, K.~M. and {Cavallaro}, F. and {Wang}, Y. and {Kumar}, P. and {Majid}, W.~A. and {Wharton}, R.~S. and {Naudet}, C.~J. and {Bezuidenhout}, M.~C. and {Jankowski}, F. and {Malenta}, M. and {Morello}, V. and {Sanidas}, S. and {Surnis}, M.~P. and {Barr}, E.~D. and {Chen}, W. and {Kramer}, M. and {Fong}, W. and {Kilpatrick}, C.~D. and {Prochaska}, J. Xavier and {Simha}, S. and {Venter}, C. and {Heywood}, I. and {Kundu}, A. and {Schussler}, F.},
        title = "{A subarcsec localized fast radio burst with a significant host galaxy dispersion measure contribution}",
      journal = {\mnras},
         year = 2023,
        month = sep,
       volume = {524},
       number = {2},
        pages = {2064-2077},
          doi = {10.1093/mnras/stad1839},
archivePrefix = {arXiv},
       eprint = {2302.09754},
 primaryClass = {astro-ph.HE},
       adsurl = {https://ui.adsabs.harvard.edu/abs/2023MNRAS.524.2064C}
}

@ARTICLE{rajwade+24,
       author = {{Rajwade}, K.~M. and {Driessen}, L.~N. and {Barr}, E.~D. and {Pastor-Marazuela}, I. and {Berezina}, M. and {Jankowski}, F. and {Muller}, A. and {Kahinga}, L. and {Stappers}, B.~W. and {Bezuidenhout}, M.~C. and {Caleb}, M. and {Deller}, A. and {Fong}, W. and {Gordon}, A. and {Kramer}, M. and {Malenta}, M. and {Morello}, V. and {Prochaska}, J.~X. and {Sanidas}, S. and {Surnis}, M. and {Tejos}, N. and {Wagner}, S.},
        title = "{A study of two FRBs with low polarization fractions localized with the MeerTRAP transient buffer system}",
      journal = {\mnras},
         year = 2024,
        month = aug,
       volume = {532},
       number = {4},
        pages = {3881-3892},
          doi = {10.1093/mnras/stae1652},
archivePrefix = {arXiv},
       eprint = {2407.02173},
 primaryClass = {astro-ph.HE},
       adsurl = {https://ui.adsabs.harvard.edu/abs/2024MNRAS.532.3881R}
}

@ARTICLE{gordon+24,
       author = {{Gordon}, Alexa C. and {Fong}, Wen-fai and {Simha}, Sunil and {Dong}, Yuxin and {Kilpatrick}, Charles D. and {Deller}, Adam T. and {Ryder}, Stuart D. and {Eftekhari}, Tarraneh and {Glowacki}, Marcin and {Marnoch}, Lachlan and {Muller}, August R. and {Nugent}, Anya E. and {Palmese}, Antonella and {Prochaska}, J. Xavier and {Rafelski}, Marc and {Shannon}, Ryan M. and {Tejos}, Nicolas},
        title = "{A Fast Radio Burst in a Compact Galaxy Group at z {\ensuremath{\sim}} 1}",
      journal = {\apjl},
         year = 2024,
        month = mar,
       volume = {963},
       number = {2},
          eid = {L34},
        pages = {L34},
          doi = {10.3847/2041-8213/ad2773},
archivePrefix = {arXiv},
       eprint = {2311.10815},
 primaryClass = {astro-ph.GA},
       adsurl = {https://ui.adsabs.harvard.edu/abs/2024ApJ...963L..34G}
}

@ARTICLE{bhandari+22,
       author = {{Bhandari}, Shivani and {Heintz}, Kasper E. and {Aggarwal}, Kshitij and {Marnoch}, Lachlan and {Day}, Cherie K. and {Sydnor}, Jessica and {Burke-Spolaor}, Sarah and {Law}, Casey J. and {Xavier Prochaska}, J. and {Tejos}, Nicolas and {Bannister}, Keith W. and {Butler}, Bryan J. and {Deller}, Adam T. and {Ekers}, R.~D. and {Flynn}, Chris and {Fong}, Wen-fai and {James}, Clancy W. and {Lazio}, T. Joseph W. and {Luo}, Rui and {Mahony}, Elizabeth K. and {Ryder}, Stuart D. and {Sadler}, Elaine M. and {Shannon}, Ryan M. and {Han}, JinLin and {Lee}, Kejia and {Zhang}, Bing},
        title = "{Characterizing the Fast Radio Burst Host Galaxy Population and its Connection to Transients in the Local and Extragalactic Universe}",
      journal = {\aj},
         year = 2022,
        month = feb,
       volume = {163},
       number = {2},
          eid = {69},
        pages = {69},
          doi = {10.3847/1538-3881/ac3aec},
archivePrefix = {arXiv},
       eprint = {2108.01282},
 primaryClass = {astro-ph.HE},
       adsurl = {https://ui.adsabs.harvard.edu/abs/2022AJ....163...69B}
}

@ARTICLE{ravi+23,
       author = {{Ravi}, Vikram and {Catha}, Morgan and {Chen}, Ge and {Connor}, Liam and {Faber}, Jakob T. and {Lamb}, James W. and {Hallinan}, Gregg and {Harnach}, Charlie and {Hellbourg}, Greg and {Hobbs}, Rick and {Hodge}, David and {Hodges}, Mark and {Law}, Casey and {Rasmussen}, Paul and {Sharma}, Kritti and {Sherman}, Myles B. and {Shi}, Jun and {Simard}, Dana and {Squillace}, Reynier and {Weinreb}, Sander and {Woody}, David P. and {Yadlapalli}, Nitika and {Ahumada}, Tomas and {Dong}, Dillon and {Fremling}, Christoffer and {Huang}, Yuping and {Karambelkar}, Viraj and {Miller}, Jessie M.},
        title = "{Deep Synoptic Array Science: Discovery of the Host Galaxy of FRB 20220912A}",
      journal = {\apjl},
         year = 2023,
        month = may,
       volume = {949},
       number = {1},
          eid = {L3},
        pages = {L3},
          doi = {10.3847/2041-8213/acc4b6},
archivePrefix = {arXiv},
       eprint = {2211.09049},
 primaryClass = {astro-ph.HE},
       adsurl = {https://ui.adsabs.harvard.edu/abs/2023ApJ...949L...3R}
}

@ARTICLE{macquart+10,
       author = {{Macquart}, Jean-Pierre and {Bailes}, M. and {Bhat}, N.~D.~R. and {Bower}, G.~C. and {Bunton}, J.~D. and {Chatterjee}, S. and {Colegate}, T. and {Cordes}, J.~M. and {D'Addario}, L. and {Deller}, A. and {Dodson}, R. and {Fender}, R. and {Haines}, K. and {Halll}, P. and {Harris}, C. and {Hotan}, A. and {Johnston}, S. and {Jones}, D.~L. and {Keith}, M. and {Koay}, J.~Y. and {Lazio}, T.~J.~W. and {Majid}, W. and {Murphy}, T. and {Navarro}, R. and {Phillips}, C. and {Quinn}, P. and {Preston}, R.~A. and {Stansby}, B. and {Stairs}, I. and {Stappers}, B. and {Staveley-Smith}, L. and {Tingay}, S. and {Thompson}, D. and {van Straten}, W. and {Wagstaff}, K. and {Warren}, M. and {Wayth}, R. and {Wen}, L. and {CRAFT Collaboration}},
        title = "{The Commensal Real-Time ASKAP Fast-Transients (CRAFT) Survey}",
      journal = {\pasa},
         year = 2010,
        month = jun,
       volume = {27},
       number = {3},
        pages = {272-282},
          doi = {10.1071/AS09082},
archivePrefix = {arXiv},
       eprint = {1001.2958},
 primaryClass = {astro-ph.HE},
       adsurl = {https://ui.adsabs.harvard.edu/abs/2010PASA...27..272M}
}

@ARTICLE{bhandari+20,
       author = {{Bhandari}, Shivani and {Sadler}, Elaine M. and {Prochaska}, J. Xavier and {Simha}, Sunil and {Ryder}, Stuart D. and {Marnoch}, Lachlan and {Bannister}, Keith W. and {Macquart}, Jean-Pierre and {Flynn}, Chris and {Shannon}, Ryan M. and {Tejos}, Nicolas and {Corro-Guerra}, Felipe and {Day}, Cherie K. and {Deller}, Adam T. and {Ekers}, Ron and {Lopez}, Sebastian and {Mahony}, Elizabeth K. and {Nu{\~n}ez}, Consuelo and {Phillips}, Chris},
        title = "{The Host Galaxies and Progenitors of Fast Radio Bursts Localized with the Australian Square Kilometre Array Pathfinder}",
      journal = {\apjl},
         year = 2020,
        month = jun,
       volume = {895},
       number = {2},
          eid = {L37},
        pages = {L37},
          doi = {10.3847/2041-8213/ab672e},
archivePrefix = {arXiv},
       eprint = {2005.13160},
 primaryClass = {astro-ph.GA},
       adsurl = {https://ui.adsabs.harvard.edu/abs/2020ApJ...895L..37B}
}

@ARTICLE{shannon+25,
       author = {{Shannon}, Ryan M. and {Bannister}, Keith W. and {Bera}, Apurba and {Bhandari}, Shivani and {Day}, Cherie K. and {Deller}, Adam T. and {Dial}, Tyson and {Dobie}, Dougal and {Ekers}, Ron D. and {Fong}, Wen-fai and {Glowacki}, Marcin and {Gordon}, Alexa C. and {Gourdji}, Kelly and {Jaini}, Akhil and {James}, Clancy W. and {Kumar}, Pravir and {Mahony}, Elizabeth K. and {Marnoch}, Lachlan and {Muller}, August R. and {Prochaska}, Xavier and {Qiu}, Hao and {Ryder}, Stuart D. and {Sadler}, Elaine M. and {Scott}, Danica R. and {Tejos}, N. and {Uttarkar}, Pavan A. and {Wang}, Yuanming},
        title = "{The commensal real-time ASKAP fast transient incoherent-sum survey}",
      journal = {\pasa},
         year = 2025,
        month = jan,
       volume = {42},
          eid = {e036},
        pages = {e036},
          doi = {10.1017/pasa.2025.8},
archivePrefix = {arXiv},
       eprint = {2408.02083},
 primaryClass = {astro-ph.HE},
       adsurl = {https://ui.adsabs.harvard.edu/abs/2025PASA...42...36S}
}

@ARTICLE{connor+25,
       author = {{Connor}, Liam and {Ravi}, Vikram and {Sharma}, Kritti and {Ocker}, Stella Koch and {Faber}, Jakob and {Hallinan}, Gregg and {Harnach}, Charlie and {Hellbourg}, Greg and {Hobbs}, Rick and {Hodge}, David and {Hodges}, Mark and {Kosogorov}, Nikita and {Lamb}, James and {Law}, Casey and {Rasmussen}, Paul and {Sherman}, Myles and {Somalwar}, Jean and {Weinreb}, Sander and {Woody}, David and {Konietzka}, Ralf M.},
        title = "{A gas-rich cosmic web revealed by the partitioning of the missing baryons}",
      journal = {Nature Astronomy},
         year = 2025,
        month = aug,
       volume = {9},
        pages = {1226-1239},
          doi = {10.1038/s41550-025-02566-y},
archivePrefix = {arXiv},
       eprint = {2409.16952},
 primaryClass = {astro-ph.CO},
       adsurl = {https://ui.adsabs.harvard.edu/abs/2025NatAs...9.1226C}
}

@ARTICLE{kirsten+22,
       author = {{Kirsten}, F. and {Marcote}, B. and {Nimmo}, K. and {Hessels}, J.~W.~T. and {Bhardwaj}, M. and {Tendulkar}, S.~P. and {Keimpema}, A. and {Yang}, J. and {Snelders}, M.~P. and {Scholz}, P. and {Pearlman}, A.~B. and {Law}, C.~J. and {Peters}, W.~M. and {Giroletti}, M. and {Paragi}, Z. and {Bassa}, C. and {Hewitt}, D.~M. and {Bach}, U. and {Bezrukovs}, V. and {Burgay}, M. and {Buttaccio}, S.~T. and {Conway}, J.~E. and {Corongiu}, A. and {Feiler}, R. and {Forss{\'e}n}, O. and {Gawro{\'n}ski}, M.~P. and {Karuppusamy}, R. and {Kharinov}, M.~A. and {Lindqvist}, M. and {Maccaferri}, G. and {Melnikov}, A. and {Ould-Boukattine}, O.~S. and {Possenti}, A. and {Surcis}, G. and {Wang}, N. and {Yuan}, J. and {Aggarwal}, K. and {Anna-Thomas}, R. and {Bower}, G.~C. and {Blaauw}, R. and {Burke-Spolaor}, S. and {Cassanelli}, T. and {Clarke}, T.~E. and {Fonseca}, E. and {Gaensler}, B.~M. and {Gopinath}, A. and {Kaspi}, V.~M. and {Kassim}, N. and {Lazio}, T.~J.~W. and {Leung}, C. and {Li}, D.~Z. and {Lin}, H.~H. and {Masui}, K.~W. and {Mckinven}, R. and {Michilli}, D. and {Mikhailov}, A.~G. and {Ng}, C. and {Orbidans}, A. and {Pen}, U.~L. and {Petroff}, E. and {Rahman}, M. and {Ransom}, S.~M. and {Shin}, K. and {Smith}, K.~M. and {Stairs}, I.~H. and {Vlemmings}, W.},
        title = "{A repeating fast radio burst source in a globular cluster}",
      journal = {\nat},
         year = 2022,
        month = feb,
       volume = {602},
       number = {7898},
        pages = {585-589},
          doi = {10.1038/s41586-021-04354-w},
archivePrefix = {arXiv},
       eprint = {2105.11445},
 primaryClass = {astro-ph.HE},
       adsurl = {https://ui.adsabs.harvard.edu/abs/2022Natur.602..585K}
}

@ARTICLE{path,
       author = {{Aggarwal}, Kshitij and {Budav{\'a}ri}, Tam{\'a}s and {Deller}, Adam T. and {Eftekhari}, Tarraneh and {James}, Clancy W. and {Prochaska}, J. Xavier and {Tendulkar}, Shriharsh P.},
        title = "{Probabilistic Association of Transients to their Hosts (PATH)}",
      journal = {\apj},
         year = 2021,
        month = apr,
       volume = {911},
       number = {2},
          eid = {95},
        pages = {95},
          doi = {10.3847/1538-4357/abe8d2},
archivePrefix = {arXiv},
       eprint = {2102.10627},
 primaryClass = {astro-ph.HE},
       adsurl = {https://ui.adsabs.harvard.edu/abs/2021ApJ...911...95A}
}

@ARTICLE{kirsten+24,
       author = {{Kirsten}, F. and {Ould-Boukattine}, O.~S. and {Herrmann}, W. and {Gawro{\'n}ski}, M.~P. and {Hessels}, J.~W.~T. and {Lu}, W. and {Snelders}, M.~P. and {Chawla}, P. and {Yang}, J. and {Blaauw}, R. and {Nimmo}, K. and {Puchalska}, W. and {Wolak}, P. and {van Ruiten}, R.},
        title = "{A link between repeating and non-repeating fast radio bursts through their energy distributions}",
      journal = {Nature Astronomy},
         year = 2024,
        month = mar,
       volume = {8},
        pages = {337-346},
          doi = {10.1038/s41550-023-02153-z},
archivePrefix = {arXiv},
       eprint = {2306.15505},
 primaryClass = {astro-ph.HE},
       adsurl = {https://ui.adsabs.harvard.edu/abs/2024NatAs...8..337K}
}

@ARTICLE{ouldboukattine+24,
       author = {{Ould-Boukattine}, O.~S. and {Chawla}, P. and {Hessels}, J.~W.~T. and {Cooper}, A.~J. and {Gawro{\'n}ski}, M.~P. and {Herrmann}, W. and {Kirsten}, F. and {Hewitt}, D.~M. and {Konijn}, D.~C. and {Nimmo}, K. and {Pleunis}, Z. and {Puchalska}, W. and {Snelders}, M.~P.},
        title = "{A probe of the maximum energetics of fast radio bursts through a prolific repeating source}",
      journal = {arXiv e-prints},
         year = 2024,
        month = oct,
          eid = {arXiv:2410.17024},
        pages = {arXiv:2410.17024},
          doi = {10.48550/arXiv.2410.17024},
archivePrefix = {arXiv},
       eprint = {2410.17024},
 primaryClass = {astro-ph.HE},
       adsurl = {https://ui.adsabs.harvard.edu/abs/2024arXiv241017024O}
}

@ARTICLE{niu+22,
       author = {{Niu}, C. -H. and {Aggarwal}, K. and {Li}, D. and {Zhang}, X. and {Chatterjee}, S. and {Tsai}, C. -W. and {Yu}, W. and {Law}, C.~J. and {Burke-Spolaor}, S. and {Cordes}, J.~M. and {Zhang}, Y. -K. and {Ocker}, S.~K. and {Yao}, J. -M. and {Wang}, P. and {Feng}, Y. and {Niino}, Y. and {Bochenek}, C. and {Cruces}, M. and {Connor}, L. and {Jiang}, J. -A. and {Dai}, S. and {Luo}, R. and {Li}, G. -D. and {Miao}, C. -C. and {Niu}, J. -R. and {Anna-Thomas}, R. and {Sydnor}, J. and {Stern}, D. and {Wang}, W. -Y. and {Yuan}, M. and {Yue}, Y. -L. and {Zhou}, D. -J. and {Yan}, Z. and {Zhu}, W. -W. and {Zhang}, B.},
        title = "{A repeating fast radio burst associated with a persistent radio source}",
      journal = {\nat},
         year = 2022,
        month = jun,
       volume = {606},
       number = {7916},
        pages = {873-877},
          doi = {10.1038/s41586-022-04755-5},
archivePrefix = {arXiv},
       eprint = {2110.07418},
 primaryClass = {astro-ph.HE},
       adsurl = {https://ui.adsabs.harvard.edu/abs/2022Natur.606..873N}
}

@ARTICLE{heintz+20,
       author = {{Heintz}, Kasper E. and {Prochaska}, J. Xavier and {Simha}, Sunil and {Platts}, Emma and {Fong}, Wen-fai and {Tejos}, Nicolas and {Ryder}, Stuart D. and {Aggerwal}, Kshitij and {Bhandari}, Shivani and {Day}, Cherie K. and {Deller}, Adam T. and {Kilpatrick}, Charles D. and {Law}, Casey J. and {Macquart}, Jean-Pierre and {Mannings}, Alexandra and {Marnoch}, Lachlan J. and {Sadler}, Elaine M. and {Shannon}, Ryan M.},
        title = "{Host Galaxy Properties and Offset Distributions of Fast Radio Bursts: Implications for Their Progenitors}",
      journal = {\apj},
         year = 2020,
        month = nov,
       volume = {903},
       number = {2},
          eid = {152},
        pages = {152},
          doi = {10.3847/1538-4357/abb6fb},
archivePrefix = {arXiv},
       eprint = {2009.10747},
 primaryClass = {astro-ph.GA},
       adsurl = {https://ui.adsabs.harvard.edu/abs/2020ApJ...903..152H}
}

@ARTICLE{bhandari+23,
       author = {{Bhandari}, Shivani and {Gordon}, Alexa C. and {Scott}, Danica R. and {Marnoch}, Lachlan and {Sridhar}, Navin and {Kumar}, Pravir and {James}, Clancy W. and {Qiu}, Hao and {Bannister}, Keith W. and {T. Deller}, Adam and {Eftekhari}, Tarraneh and {Fong}, Wen-fai and {Glowacki}, Marcin and {Prochaska}, J. Xavier and {Ryder}, Stuart D. and {Shannon}, Ryan M. and {Simha}, Sunil},
        title = "{A Nonrepeating Fast Radio Burst in a Dwarf Host Galaxy}",
      journal = {\apj},
         year = 2023,
        month = may,
       volume = {948},
       number = {1},
          eid = {67},
        pages = {67},
          doi = {10.3847/1538-4357/acc178},
archivePrefix = {arXiv},
       eprint = {2211.16790},
 primaryClass = {astro-ph.HE},
       adsurl = {https://ui.adsabs.harvard.edu/abs/2023ApJ...948...67B}
}

@ARTICLE{chatterjee+17,
       author = {{Chatterjee}, S. and {Law}, C.~J. and {Wharton}, R.~S. and {Burke-Spolaor}, S. and {Hessels}, J.~W.~T. and {Bower}, G.~C. and {Cordes}, J.~M. and {Tendulkar}, S.~P. and {Bassa}, C.~G. and {Demorest}, P. and {Butler}, B.~J. and {Seymour}, A. and {Scholz}, P. and {Abruzzo}, M.~W. and {Bogdanov}, S. and {Kaspi}, V.~M. and {Keimpema}, A. and {Lazio}, T.~J.~W. and {Marcote}, B. and {McLaughlin}, M.~A. and {Paragi}, Z. and {Ransom}, S.~M. and {Rupen}, M. and {Spitler}, L.~G. and {van Langevelde}, H.~J.},
        title = "{A direct localization of a fast radio burst and its host}",
      journal = {\nat},
         year = 2017,
        month = jan,
       volume = {541},
       number = {7635},
        pages = {58-61},
          doi = {10.1038/nature20797},
archivePrefix = {arXiv},
       eprint = {1701.01098},
 primaryClass = {astro-ph.HE},
       adsurl = {https://ui.adsabs.harvard.edu/abs/2017Natur.541...58C}
}

@ARTICLE{marcote+17,
       author = {{Marcote}, B. and {Paragi}, Z. and {Hessels}, J.~W.~T. and {Keimpema}, A. and {van Langevelde}, H.~J. and {Huang}, Y. and {Bassa}, C.~G. and {Bogdanov}, S. and {Bower}, G.~C. and {Burke-Spolaor}, S. and {Butler}, B.~J. and {Campbell}, R.~M. and {Chatterjee}, S. and {Cordes}, J.~M. and {Demorest}, P. and {Garrett}, M.~A. and {Ghosh}, T. and {Kaspi}, V.~M. and {Law}, C.~J. and {Lazio}, T.~J.~W. and {McLaughlin}, M.~A. and {Ransom}, S.~M. and {Salter}, C.~J. and {Scholz}, P. and {Seymour}, A. and {Siemion}, A. and {Spitler}, L.~G. and {Tendulkar}, S.~P. and {Wharton}, R.~S.},
        title = "{The Repeating Fast Radio Burst FRB 121102 as Seen on Milliarcsecond Angular Scales}",
      journal = {\apjl},
         year = 2017,
        month = jan,
       volume = {834},
       number = {2},
          eid = {L8},
        pages = {L8},
          doi = {10.3847/2041-8213/834/2/L8},
archivePrefix = {arXiv},
       eprint = {1701.01099},
 primaryClass = {astro-ph.HE},
       adsurl = {https://ui.adsabs.harvard.edu/abs/2017ApJ...834L...8M}
}

@ARTICLE{eftekhari+25,
       author = {{Eftekhari}, T. and {Dong}, Y. and {Fong}, W. and {Shah}, V. and {Simha}, S. and {Andersen}, B.~C. and {Andrew}, S. and {Bhardwaj}, M. and {Cassanelli}, T. and {Chatterjee}, S. and {Coulter}, D.~A. and {Fonseca}, E. and {Gaensler}, B.~M. and {Gordon}, A.~C. and {Hessels}, J.~W.~T. and {Ibik}, A.~L. and {Joseph}, R.~C. and {Kahinga}, L.~A. and {Kaspi}, V. and {Kharel}, B. and {Kilpatrick}, C.~D. and {Lanman}, A.~E. and {Lazda}, M. and {Leung}, C. and {Liu}, C. and {Mas-Ribas}, L. and {Masui}, K.~W. and {Mckinven}, R. and {Mena-Parra}, J. and {Miller}, A.~A. and {Nimmo}, K. and {Pandhi}, A. and {Patil}, S.~S. and {Pearlman}, A.~B. and {Pleunis}, Z. and {Prochaska}, J.~X. and {Rafiei-Ravandi}, M. and {Sammons}, M. and {Scholz}, P. and {Shin}, K. and {Smith}, K. and {Stairs}, I.},
        title = "{The Massive and Quiescent Elliptical Host Galaxy of the Repeating Fast Radio Burst FRB 20240209A}",
      journal = {\apjl},
         year = 2025,
        month = feb,
       volume = {979},
       number = {2},
          eid = {L22},
        pages = {L22},
          doi = {10.3847/2041-8213/ad9de2},
archivePrefix = {arXiv},
       eprint = {2410.23336},
 primaryClass = {astro-ph.HE},
       adsurl = {https://ui.adsabs.harvard.edu/abs/2025ApJ...979L..22E}
}

@ARTICLE{shah+25,
       author = {{Shah}, Vishwangi and {Shin}, Kaitlyn and {Leung}, Calvin and {Fong}, Wen-fai and {Eftekhari}, Tarraneh and {Amiri}, Mandana and {Andersen}, Bridget C. and {Andrew}, Shion and {Bhardwaj}, Mohit and {Brar}, Charanjot and {Cassanelli}, Tomas and {Chatterjee}, Shami and {Curtin}, Alice and {Dobbs}, Matt and {Dong}, Yuxin and {Dong}, Fengqiu Adam and {Fonseca}, Emmanuel and {Gaensler}, B.~M. and {Halpern}, Mark and {Hessels}, Jason W.~T. and {Ibik}, Adaeze L. and {Jain}, Naman and {Joseph}, Ronniy C. and {Kaczmarek}, Jane and {Kahinga}, Lordrick A. and {Kaspi}, Victoria M. and {Kharel}, Bikash and {Landecker}, Tom and {Lanman}, Adam E. and {Lazda}, Mattias and {Main}, Robert and {Mas-Ribas}, Lluis and {Masui}, Kiyoshi W. and {Mckinven}, Ryan and {Mena-Parra}, Juan and {Meyers}, Bradley W. and {Michilli}, Daniele and {Nimmo}, Kenzie and {Pandhi}, Ayush and {Patil}, Swarali Shivraj and {Pearlman}, Aaron B. and {Pleunis}, Ziggy and {Prochaska}, J. Xavier and {Rafiei-Ravandi}, Masoud and {Sammons}, Mawson and {Sand}, Ketan R. and {Scholz}, Paul and {Smith}, Kendrick and {Stairs}, Ingrid},
        title = "{A Repeating Fast Radio Burst Source in the Outskirts of a Quiescent Galaxy}",
      journal = {\apjl},
         year = 2025,
        month = feb,
       volume = {979},
       number = {2},
          eid = {L21},
        pages = {L21},
          doi = {10.3847/2041-8213/ad9ddc},
archivePrefix = {arXiv},
       eprint = {2410.23374},
 primaryClass = {astro-ph.HE},
       adsurl = {https://ui.adsabs.harvard.edu/abs/2025ApJ...979L..21S}
}

@ARTICLE{sharma+24,
       author = {{Sharma}, Kritti and {Ravi}, Vikram and {Connor}, Liam and {Law}, Casey and {Ocker}, Stella Koch and {Sherman}, Myles and {Kosogorov}, Nikita and {Faber}, Jakob and {Hallinan}, Gregg and {Harnach}, Charlie and {Hellbourg}, Greg and {Hobbs}, Rick and {Hodge}, David and {Hodges}, Mark and {Lamb}, James and {Rasmussen}, Paul and {Somalwar}, Jean and {Weinreb}, Sander and {Woody}, David and {Leja}, Joel and {Anand}, Shreya and {Das}, Kaustav Kashyap and {Qin}, Yu-Jing and {Rose}, Sam and {Dong}, Dillon Z. and {Miller}, Jessie and {Yao}, Yuhan},
        title = "{Preferential occurrence of fast radio bursts in massive star-forming galaxies}",
      journal = {\nat},
         year = 2024,
        month = nov,
       volume = {635},
       number = {8037},
        pages = {61-66},
          doi = {10.1038/s41586-024-08074-9},
archivePrefix = {arXiv},
       eprint = {2409.16964},
 primaryClass = {astro-ph.HE},
       adsurl = {https://ui.adsabs.harvard.edu/abs/2024Natur.635...61S}
}

@article{chimefrbcatalog1,
  author =        {{CHIME/FRB Collaboration} and {Amiri}, Mandana and
                   {Andersen}, Bridget C. and {Bandura}, Kevin and
                   {Berger}, Sabrina and {Bhardwaj}, Mohit and
                   {Boyce}, Michelle M. and {Boyle}, P.~J. and
                   {Brar}, Charanjot and {Breitman}, Daniela and
                   {Cassanelli}, Tomas and {Chawla}, Pragya and
                   {Chen}, Tianyue and {Cliche}, J. -F. and
                   {Cook}, Amanda and {Cubranic}, Davor and
                   {Curtin}, Alice P. and {Deng}, Meiling and
                   {Dobbs}, Matt and {(Adam) Dong}, Fengqiu and
                   {Eadie}, Gwendolyn and {Fandino}, Mateus and
                   {Fonseca}, Emmanuel and {Gaensler}, B.~M. and
                   {Giri}, Utkarsh and {Good}, Deborah C. and
                   {Halpern}, Mark and {Hill}, Alex S. and
                   {Hinshaw}, Gary and {Josephy}, Alexander and
                   {Kaczmarek}, Jane F. and {Kader}, Zarif and
                   {Kania}, Joseph W. and {Kaspi}, Victoria M. and
                   {Landecker}, T.~L. and {Lang}, Dustin and
                   {Leung}, Calvin and {Li}, Dongzi and
                   {Lin}, Hsiu-Hsien and {Masui}, Kiyoshi W. and
                   {McKinven}, Ryan and {Mena-Parra}, Juan and
                   {Merryfield}, Marcus and {Meyers}, Bradley W. and
                   {Michilli}, Daniele and {Milutinovic}, Nikola and
                   {Mirhosseini}, Arash and {M{\"u}nchmeyer}, Moritz and
                   {Naidu}, Arun and {Newburgh}, Laura and {Ng}, Cherry and
                   {Patel}, Chitrang and {Pen}, Ue-Li and
                   {Petroff}, Emily and {Pinsonneault-Marotte}, Tristan and
                   {Pleunis}, Ziggy and {Rafiei-Ravandi}, Masoud and
                   {Rahman}, Mubdi and {Ransom}, Scott M. and
                   {Renard}, Andre and {Sanghavi}, Pranav and
                   {Scholz}, Paul and {Shaw}, J. Richard and
                   {Shin}, Kaitlyn and {Siegel}, Seth R. and
                   {Sikora}, Andrew E. and {Singh}, Saurabh and
                   {Smith}, Kendrick M. and {Stairs}, Ingrid and
                   {Tan}, Chia Min and {Tendulkar}, S.~P. and
                   {Vanderlinde}, Keith and {Wang}, Haochen and
                   {Wulf}, Dallas and {Zwaniga}, A.~V. and
                   {CHIME/FRB Collaboration}},
  journal =       {\apjs},
  month =         dec,
  number =        {2},
  pages =         {59},
  title =         {{The First CHIME/FRB Fast Radio Burst Catalog}},
  volume =        {257},
  year =          {2021},
  doi =           {10.3847/1538-4365/ac33ab},
  eid =           {59},
}

@ARTICLE{leewaddell+23,
       author = {{Lee-Waddell}, Karen and {James}, Clancy W. and {Ryder}, Stuart D. and {Mahony}, Elizabeth K. and {Bahramian}, Arash and {Koribalski}, B{\"a}rbel S. and {Kumar}, Pravir and {Marnoch}, Lachlan and {North-Hickey}, Freya O. and {Sadler}, Elaine M. and {Shannon}, Ryan and {Tejos}, Nicolas and {Thorne}, Jessica E. and {Wang}, Jing and {Wayth}, Randall},
        title = "{The host galaxy of FRB 20171020A revisited}",
      journal = {\pasa},
         year = 2023,
        month = jul,
       volume = {40},
          eid = {e029},
        pages = {e029},
          doi = {10.1017/pasa.2023.27},
archivePrefix = {arXiv},
       eprint = {2305.17960},
 primaryClass = {astro-ph.GA},
       adsurl = {https://ui.adsabs.harvard.edu/abs/2023PASA...40...29L}
}

@ARTICLE{james+26,
       author = {{James}, Clancy W. and {Loudas}, Nick and {Woodland}, Michele and {Andersen}, Bridget C. and {Prochaska}, Xavier and {Hoffmann}, Jordan Luke and {Marnoch}, Lachlan and {Ryder}, Stuart},
        title = "{Updating the PATH framework with FRB host galaxy models}",
      journal = {\pasa},
         year = 2026,
        month = jun,
       volume = {43},
          eid = {e109},
        pages = {e109},
          doi = {10.1017/pasa.2026.10224},
archivePrefix = {arXiv},
       eprint = {2606.10538},
 primaryClass = {astro-ph.HE},
       adsurl = {https://ui.adsabs.harvard.edu/abs/2026PASA...43..109J}
}

@ARTICLE{chimefrbcatalog2,
       author = {{CHIME/FRB Collaboration} and {Abbott}, Thomas and {Andersen}, Bridget C. and {Andrew}, Shion and {Bandura}, Kevin and {Bhardwaj}, Mohit and {Bhusare}, Yash and {Brar}, Charanjot and {Cassanelli}, Tomas and {Chatterjee}, Shami and {Cliche}, Jean-Francois and {Cook}, Amanda M. and {Curtin}, Alice and {Dobbs}, Matt and {Dong}, Fengqiu Adam and {Eadie}, Gwendolyn and {Eftekhari}, Tarraneh and {Fonseca}, Emmanuel and {Gaensler}, B.~M. and {Good}, Deborah and {Halpern}, Mark and {Hessels}, Jason W.~T. and {Ibik}, Adaeze and {Jain}, Naman and {Joseph}, Ronniy C. and {Kader}, Zarif and {Kaspi}, Victoria M. and {Khan}, Afrokk and {Kharel}, Bikash and {Kumar}, Ajay and {Landecker}, T.~L. and {Lang}, Dustin and {Lanman}, Adam E. and {L'Argent}, Magnus and {Lazda}, Mattias and {Leung}, Calvin and {Li}, Dong Zi and {Lintott}, Chris J. and {Main}, Robert and {Masui}, Kiyoshi W. and {Mate}, Sujay and {McGregor}, Kyle and {McKinven}, Ryan and {Mena-Parra}, Juan and {Meyers}, Bradley W. and {Michilli}, Daniele and {Ng}, Cherry and {Ng}, Mason and {Nimmo}, Kenzie and {Noble}, Gavin and {Pandhi}, Ayush and {Patil}, Swarali S. and {Pearlman}, Aaron B. and {Pen}, Ue-Li and {Pleunis}, Ziggy and {Prochaska}, J. Xavier and {Rafiei-Ravandi}, Masoud and {Ransom}, Scott and {Renard}, Andre and {Sammons}, Mawson W. and {Sand}, Ketan R. and {Scholz}, Paul and {Shah}, Vishwangi and {Shin}, Kaitlyn and {Siegel}, Seth R. and {Sirota}, Sloane and {Smith}, Kendrick and {Stairs}, Ingrid and {Stenning}, David C. and {Tendulkar}, Shriharsh P. and {Vanderlinde}, Keith and {Walmsley}, Mike and {Wang}, Haochen and {Wulf}, Dallas},
        title = "{The Second CHIME/FRB Catalog of Fast Radio Bursts}",
      journal = {\apjs},
         year = 2026,
        month = mar,
       volume = {283},
       number = {1},
          eid = {34},
        pages = {34},
          doi = {10.3847/1538-4365/ae3828},
       adsurl = {https://ui.adsabs.harvard.edu/abs/2026ApJS..283...34C}
}

@ARTICLE{brandenberger+17,
       author = {{Brandenberger}, Robert and {Cyr}, Bryce and {Varna Iyer}, Aditya},
        title = "{Fast Radio Bursts from the Decay of Cosmic String Cusps}",
      journal = {arXiv e-prints},
         year = 2017,
        month = jul,
          eid = {arXiv:1707.02397},
        pages = {arXiv:1707.02397},
          doi = {10.48550/arXiv.1707.02397},
archivePrefix = {arXiv},
       eprint = {1707.02397},
 primaryClass = {astro-ph.CO},
       adsurl = {https://ui.adsabs.harvard.edu/abs/2017arXiv170702397B}
}

@ARTICLE{swift_grbs,
       author = {{Lien}, Amy and {Sakamoto}, Takanori and {Barthelmy}, Scott D. and {Baumgartner}, Wayne H. and {Cannizzo}, John K. and {Chen}, Kevin and {Collins}, Nicholas R. and {Cummings}, Jay R. and {Gehrels}, Neil and {Krimm}, Hans A. and {Markwardt}, Craig. B. and {Palmer}, David M. and {Stamatikos}, Michael and {Troja}, Eleonora and {Ukwatta}, T.~N.},
        title = "{The Third Swift Burst Alert Telescope Gamma-Ray Burst Catalog}",
      journal = {\apj},
         year = 2016,
        month = sep,
       volume = {829},
       number = {1},
          eid = {7},
        pages = {7},
          doi = {10.3847/0004-637X/829/1/7},
archivePrefix = {arXiv},
       eprint = {1606.01956},
 primaryClass = {astro-ph.HE},
       adsurl = {https://ui.adsabs.harvard.edu/abs/2016ApJ...829....7L}
}

@INPROCEEDINGS{ska_frbs,
       author = {{Macquart}, J.~P. and {Keane}, E. and {Grainge}, K. and {McQuinn}, M. and {Fender}, R. and {Hessels}, J. and {Deller}, A. and {Bhat}, R. and {Breton}, R. and {Chatterjee}, S. and {Law}, C. and {Lorimer}, D. and {Ofek}, E.~O. and {Pietka}, M. and {Spitler}, L. and {Stappers}, B. and {Trott}, C.},
        title = "{Fast Transients at Cosmological Distances with the SKA}",
    booktitle = {Advancing Astrophysics with the Square Kilometre Array (AASKA14)},
         year = 2015,
        month = apr,
          eid = {55},
        pages = {55},
          doi = {10.22323/1.215.0055},
archivePrefix = {arXiv},
       eprint = {1501.07535},
 primaryClass = {astro-ph.HE},
       adsurl = {https://ui.adsabs.harvard.edu/abs/2015aska.confE..55M}
}

@ARTICLE{ye+17,
       author = {{Ye}, Jiani and {Wang}, Kai and {Cai}, Yi-Fu},
        title = "{Superconducting cosmic strings as sources of cosmological fast radio bursts}",
      journal = {European Physical Journal C},
         year = 2017,
        month = nov,
       volume = {77},
       number = {11},
          eid = {720},
        pages = {720},
          doi = {10.1140/epjc/s10052-017-5319-2},
archivePrefix = {arXiv},
       eprint = {1705.10956},
 primaryClass = {astro-ph.HE},
       adsurl = {https://ui.adsabs.harvard.edu/abs/2017EPJC...77..720Y}
}

@ARTICLE{chilingarian+10,
       author = {{Chilingarian}, Igor V. and {Melchior}, Anne-Laure and {Zolotukhin}, Ivan Yu.},
        title = "{Analytical approximations of K-corrections in optical and near-infrared bands}",
      journal = {\mnras},
         year = 2010,
        month = jul,
       volume = {405},
       number = {3},
        pages = {1409-1420},
          doi = {10.1111/j.1365-2966.2010.16506.x},
archivePrefix = {arXiv},
       eprint = {1002.2360},
 primaryClass = {astro-ph.IM},
       adsurl = {https://ui.adsabs.harvard.edu/abs/2010MNRAS.405.1409C}
}

@ARTICLE{planck18,
       author = {{Planck Collaboration} and {Aghanim}, N. and {Akrami}, Y. and {Ashdown}, M. and {Aumont}, J. and {Baccigalupi}, C. and {Ballardini}, M. and {Banday}, A.~J. and {Barreiro}, R.~B. and {Bartolo}, N. and {Basak}, S. and {Battye}, R. and {Benabed}, K. and {Bernard}, J. -P. and {Bersanelli}, M. and {Bielewicz}, P. and {Bock}, J.~J. and {Bond}, J.~R. and {Borrill}, J. and {Bouchet}, F.~R. and {Boulanger}, F. and {Bucher}, M. and {Burigana}, C. and {Butler}, R.~C. and {Calabrese}, E. and {Cardoso}, J. -F. and {Carron}, J. and {Challinor}, A. and {Chiang}, H.~C. and {Chluba}, J. and {Colombo}, L.~P.~L. and {Combet}, C. and {Contreras}, D. and {Crill}, B.~P. and {Cuttaia}, F. and {de Bernardis}, P. and {de Zotti}, G. and {Delabrouille}, J. and {Delouis}, J. -M. and {Di Valentino}, E. and {Diego}, J.~M. and {Dor{\'e}}, O. and {Douspis}, M. and {Ducout}, A. and {Dupac}, X. and {Dusini}, S. and {Efstathiou}, G. and {Elsner}, F. and {En{\ss}lin}, T.~A. and {Eriksen}, H.~K. and {Fantaye}, Y. and {Farhang}, M. and {Fergusson}, J. and {Fernandez-Cobos}, R. and {Finelli}, F. and {Forastieri}, F. and {Frailis}, M. and {Fraisse}, A.~A. and {Franceschi}, E. and {Frolov}, A. and {Galeotta}, S. and {Galli}, S. and {Ganga}, K. and {G{\'e}nova-Santos}, R.~T. and {Gerbino}, M. and {Ghosh}, T. and {Gonz{\'a}lez-Nuevo}, J. and {G{\'o}rski}, K.~M. and {Gratton}, S. and {Gruppuso}, A. and {Gudmundsson}, J.~E. and {Hamann}, J. and {Handley}, W. and {Hansen}, F.~K. and {Herranz}, D. and {Hildebrandt}, S.~R. and {Hivon}, E. and {Huang}, Z. and {Jaffe}, A.~H. and {Jones}, W.~C. and {Karakci}, A. and {Keih{\"a}nen}, E. and {Keskitalo}, R. and {Kiiveri}, K. and {Kim}, J. and {Kisner}, T.~S. and {Knox}, L. and {Krachmalnicoff}, N. and {Kunz}, M. and {Kurki-Suonio}, H. and {Lagache}, G. and {Lamarre}, J. -M. and {Lasenby}, A. and {Lattanzi}, M. and {Lawrence}, C.~R. and {Le Jeune}, M. and {Lemos}, P. and {Lesgourgues}, J. and {Levrier}, F. and {Lewis}, A. and {Liguori}, M. and {Lilje}, P.~B. and {Lilley}, M. and {Lindholm}, V. and {L{\'o}pez-Caniego}, M. and {Lubin}, P.~M. and {Ma}, Y. -Z. and {Mac{\'\i}as-P{\'e}rez}, J.~F. and {Maggio}, G. and {Maino}, D. and {Mandolesi}, N. and {Mangilli}, A. and {Marcos-Caballero}, A. and {Maris}, M. and {Martin}, P.~G. and {Martinelli}, M. and {Mart{\'\i}nez-Gonz{\'a}lez}, E. and {Matarrese}, S. and {Mauri}, N. and {McEwen}, J.~D. and {Meinhold}, P.~R. and {Melchiorri}, A. and {Mennella}, A. and {Migliaccio}, M. and {Millea}, M. and {Mitra}, S. and {Miville-Desch{\^e}nes}, M. -A. and {Molinari}, D. and {Montier}, L. and {Morgante}, G. and {Moss}, A. and {Natoli}, P. and {N{\o}rgaard-Nielsen}, H.~U. and {Pagano}, L. and {Paoletti}, D. and {Partridge}, B. and {Patanchon}, G. and {Peiris}, H.~V. and {Perrotta}, F. and {Pettorino}, V. and {Piacentini}, F. and {Polastri}, L. and {Polenta}, G. and {Puget}, J. -L. and {Rachen}, J.~P. and {Reinecke}, M. and {Remazeilles}, M. and {Renzi}, A. and {Rocha}, G. and {Rosset}, C. and {Roudier}, G. and {Rubi{\~n}o-Mart{\'\i}n}, J.~A. and {Ruiz-Granados}, B. and {Salvati}, L. and {Sandri}, M. and {Savelainen}, M. and {Scott}, D. and {Shellard}, E.~P.~S. and {Sirignano}, C. and {Sirri}, G. and {Spencer}, L.~D. and {Sunyaev}, R. and {Suur-Uski}, A. -S. and {Tauber}, J.~A. and {Tavagnacco}, D. and {Tenti}, M. and {Toffolatti}, L. and {Tomasi}, M. and {Trombetti}, T. and {Valenziano}, L. and {Valiviita}, J. and {Van Tent}, B. and {Vibert}, L. and {Vielva}, P. and {Villa}, F. and {Vittorio}, N. and {Wandelt}, B.~D. and {Wehus}, I.~K. and {White}, M. and {White}, S.~D.~M. and {Zacchei}, A. and {Zonca}, A.},
        title = "{Planck 2018 results. VI. Cosmological parameters}",
      journal = {\aap},
         year = 2020,
        month = sep,
       volume = {641},
          eid = {A6},
        pages = {A6},
          doi = {10.1051/0004-6361/201833910},
archivePrefix = {arXiv},
       eprint = {1807.06209},
 primaryClass = {astro-ph.CO},
       adsurl = {https://ui.adsabs.harvard.edu/abs/2020A&A...641A...6P}
}

@ARTICLE{sga20,
       author = {{Moustakas}, John and {Lang}, Dustin and {Dey}, Arjun and {Juneau}, St{\'e}phanie and {Meisner}, Aaron and {Myers}, Adam D. and {Schlafly}, Edward F. and {Schlegel}, David J. and {Valdes}, Francisco and {Weaver}, Benjamin A. and {Zhou}, Rongpu},
        title = "{Siena Galaxy Atlas 2020}",
      journal = {\apjs},
         year = 2023,
        month = nov,
       volume = {269},
       number = {1},
          eid = {3},
        pages = {3},
          doi = {10.3847/1538-4365/acfaa2},
archivePrefix = {arXiv},
       eprint = {2307.04888},
 primaryClass = {astro-ph.GA},
       adsurl = {https://ui.adsabs.harvard.edu/abs/2023ApJS..269....3M}
}

@ARTICLE{perley+16,
       author = {{Perley}, D.~A. and {Quimby}, R.~M. and {Yan}, L. and {Vreeswijk}, P.~M. and {De Cia}, A. and {Lunnan}, R. and {Gal-Yam}, A. and {Yaron}, O. and {Filippenko}, A.~V. and {Graham}, M.~L. and {Laher}, R. and {Nugent}, P.~E.},
        title = "{Host-galaxy Properties of 32 Low-redshift Superluminous Supernovae from the Palomar Transient Factory}",
      journal = {\apj},
         year = 2016,
        month = oct,
       volume = {830},
       number = {1},
          eid = {13},
        pages = {13},
          doi = {10.3847/0004-637X/830/1/13},
archivePrefix = {arXiv},
       eprint = {1604.08207},
 primaryClass = {astro-ph.HE},
       adsurl = {https://ui.adsabs.harvard.edu/abs/2016ApJ...830...13P}
}

@ARTICLE{metzger+19,
       author = {{Metzger}, Brian D. and {Margalit}, Ben and {Sironi}, Lorenzo},
        title = "{Fast radio bursts as synchrotron maser emission from decelerating relativistic blast waves}",
      journal = {\mnras},
         year = 2019,
        month = may,
       volume = {485},
       number = {3},
        pages = {4091-4106},
          doi = {10.1093/mnras/stz700},
archivePrefix = {arXiv},
       eprint = {1902.01866},
 primaryClass = {astro-ph.HE},
       adsurl = {https://ui.adsabs.harvard.edu/abs/2019MNRAS.485.4091M}
}

@ARTICLE{lu+20,
       author = {{Lu}, Wenbin and {Kumar}, Pawan and {Zhang}, Bing},
        title = "{A unified picture of Galactic and cosmological fast radio bursts}",
      journal = {\mnras},
         year = 2020,
        month = oct,
       volume = {498},
       number = {1},
        pages = {1397-1405},
          doi = {10.1093/mnras/staa2450},
archivePrefix = {arXiv},
       eprint = {2005.06736},
 primaryClass = {astro-ph.HE},
       adsurl = {https://ui.adsabs.harvard.edu/abs/2020MNRAS.498.1397L}
}

@ARTICLE{nugent+22,
       author = {{Nugent}, Anya E. and {Fong}, Wen-Fai and {Dong}, Yuxin and {Leja}, Joel and {Berger}, Edo and {Zevin}, Michael and {Chornock}, Ryan and {Cobb}, Bethany E. and {Kelley}, Luke Zoltan and {Kilpatrick}, Charles D. and {Levan}, Andrew and {Margutti}, Raffaella and {Paterson}, Kerry and {Perley}, Daniel and {Escorial}, Alicia Rouco and {Smith}, Nathan and {Tanvir}, Nial},
        title = "{Short GRB Host Galaxies. II. A Legacy Sample of Redshifts, Stellar Population Properties, and Implications for Their Neutron Star Merger Origins}",
      journal = {\apj},
         year = 2022,
        month = nov,
       volume = {940},
       number = {1},
          eid = {57},
        pages = {57},
          doi = {10.3847/1538-4357/ac91d1},
archivePrefix = {arXiv},
       eprint = {2206.01764},
 primaryClass = {astro-ph.GA},
       adsurl = {https://ui.adsabs.harvard.edu/abs/2022ApJ...940...57N}
}

@ARTICLE{bloom+02,
       author = {{Bloom}, J.~S. and {Kulkarni}, S.~R. and {Djorgovski}, S.~G.},
        title = "{The Observed Offset Distribution of Gamma-Ray Bursts from Their Host Galaxies: A Robust Clue to the Nature of the Progenitors}",
      journal = {\aj},
         year = 2002,
        month = mar,
       volume = {123},
       number = {3},
        pages = {1111-1148},
          doi = {10.1086/338893},
archivePrefix = {arXiv},
       eprint = {astro-ph/0010176},
 primaryClass = {astro-ph},
       adsurl = {https://ui.adsabs.harvard.edu/abs/2002AJ....123.1111B}
}

@ARTICLE{eftekhari+17,
       author = {{Eftekhari}, T. and {Berger}, E.},
        title = "{Associating Fast Radio Bursts with Their Host Galaxies}",
      journal = {\apj},
         year = 2017,
        month = nov,
       volume = {849},
       number = {2},
          eid = {162},
        pages = {162},
          doi = {10.3847/1538-4357/aa90b9},
archivePrefix = {arXiv},
       eprint = {1705.02998},
 primaryClass = {astro-ph.HE},
       adsurl = {https://ui.adsabs.harvard.edu/abs/2017ApJ...849..162E}
}

@ARTICLE{sullivan+06,
       author = {{Sullivan}, M. and {Le Borgne}, D. and {Pritchet}, C.~J. and {Hodsman}, A. and {Neill}, J.~D. and {Howell}, D.~A. and {Carlberg}, R.~G. and {Astier}, P. and {Aubourg}, E. and {Balam}, D. and {Basa}, S. and {Conley}, A. and {Fabbro}, S. and {Fouchez}, D. and {Guy}, J. and {Hook}, I. and {Pain}, R. and {Palanque-Delabrouille}, N. and {Perrett}, K. and {Regnault}, N. and {Rich}, J. and {Taillet}, R. and {Baumont}, S. and {Bronder}, J. and {Ellis}, R.~S. and {Filiol}, M. and {Lusset}, V. and {Perlmutter}, S. and {Ripoche}, P. and {Tao}, C.},
        title = "{Rates and Properties of Type Ia Supernovae as a Function of Mass and Star Formation in Their Host Galaxies}",
      journal = {\apj},
         year = 2006,
        month = sep,
       volume = {648},
       number = {2},
        pages = {868-883},
          doi = {10.1086/506137},
archivePrefix = {arXiv},
       eprint = {astro-ph/0605455},
 primaryClass = {astro-ph},
       adsurl = {https://ui.adsabs.harvard.edu/abs/2006ApJ...648..868S}
}

@ARTICLE{belczynski+06,
       author = {{Belczynski}, Krzysztof and {Perna}, Rosalba and {Bulik}, Tomasz and {Kalogera}, Vassiliki and {Ivanova}, Natalia and {Lamb}, Donald Q.},
        title = "{A Study of Compact Object Mergers as Short Gamma-Ray Burst Progenitors}",
      journal = {\apj},
         year = 2006,
        month = sep,
       volume = {648},
       number = {2},
        pages = {1110-1116},
          doi = {10.1086/505169},
archivePrefix = {arXiv},
       eprint = {astro-ph/0601458},
 primaryClass = {astro-ph},
       adsurl = {https://ui.adsabs.harvard.edu/abs/2006ApJ...648.1110B}
}

@misc{frbnewsletter_feb26,
    author    = "{{Nimmo}, K. \& {Chatterjee}, S.}",
    title     = "{FRB Community Newsletter - Vol. 7, Issue 2}",
    doi = {},
    volume = {7},
    number = {2},
    month = feb,
    year = 2026,
}

@ARTICLE{ligo23,
       author = {{Abbott}, R. and {Abbott}, T.~D. and {Acernese}, F. and {Ackley}, K. and {Adams}, C. and {Adhikari}, N. and {Adhikari}, R.~X. and {Adya}, V.~B. and {Affeldt}, C. and {Agarwal}, D. and {Agathos}, M. and {Agatsuma}, K. and {Aggarwal}, N. and {Aguiar}, O.~D. and {Aiello}, L. and {Ain}, A. and {Ajith}, P. and {Akcay}, S. and {Akutsu}, T. and {Albanesi}, S. and {Allocca}, A. and {Altin}, P.~A. and {Amato}, A. and {Anand}, C. and {Anand}, S. and {Ananyeva}, A. and {Anderson}, S.~B. and {Anderson}, W.~G. and {Ando}, M. and {Andrade}, T. and {Andres}, N. and {Andri{\'c}}, T. and {Angelova}, S.~V. and {Ansoldi}, S. and {Antelis}, J.~M. and {Antier}, S. and {Appert}, S. and {Arai}, Koji and {Arai}, Koya and {Arai}, Y. and {Araki}, S. and {Araya}, A. and {Araya}, M.~C. and {Areeda}, J.~S. and {Ar{\`e}ne}, M. and {Aritomi}, N. and {Arnaud}, N. and {Arogeti}, M. and {Aronson}, S.~M. and {Arun}, K.~G. and {Asada}, H. and {Asali}, Y. and {Ashton}, G. and {Aso}, Y. and {Assiduo}, M. and {Aston}, S.~M. and {Astone}, P. and {Aubin}, F. and {Austin}, C. and {Babak}, S. and {Badaracco}, F. and {Bader}, M.~K.~M. and {Badger}, C. and {Bae}, S. and {Bae}, Y. and {Baer}, A.~M. and {Bagnasco}, S. and {Bai}, Y. and {Baiotti}, L. and {Baird}, J. and {Bajpai}, R. and {Ball}, M. and {Ballardin}, G. and {Ballmer}, S.~W. and {Balsamo}, A. and {Baltus}, G. and {Banagiri}, S. and {Bankar}, D. and {Barayoga}, J.~C. and {Barbieri}, C. and {Barish}, B.~C. and {Barker}, D. and {Barneo}, P. and {Barone}, F. and {Barr}, B. and {Barsotti}, L. and {Barsuglia}, M. and {Barta}, D. and {Bartlett}, J. and {Barton}, M.~A. and {Bartos}, I. and {Bassiri}, R. and {Basti}, A. and {Bawaj}, M. and {Bayley}, J.~C. and {Baylor}, A.~C. and {Bazzan}, M. and {B{\'e}csy}, B. and {Bedakihale}, V.~M. and {Bejger}, M. and {Belahcene}, I. and {Benedetto}, V. and {Beniwal}, D. and {Bennett}, T.~F. and {Bentley}, J.~D. and {Benyaala}, M. and {Bergamin}, F. and {Berger}, B.~K. and {Bernuzzi}, S. and {Berry}, C.~P.~L. and {Bersanetti}, D. and {Bertolini}, A. and {Betzwieser}, J. and {Beveridge}, D. and {Bhandare}, R. and {Bhardwaj}, U. and {Bhattacharjee}, D. and {Bhaumik}, S. and {Bilenko}, I.~A. and {Billingsley}, G. and {Bini}, S. and {Birney}, R. and {Birnholtz}, O. and {Biscans}, S. and {Bischi}, M. and {Biscoveanu}, S. and {Bisht}, A. and {Biswas}, B. and {Bitossi}, M. and {Bizouard}, M.-A. and {Blackburn}, J.~K. and {Blair}, C.~D. and {Blair}, D.~G. and {Blair}, R.~M. and {Bobba}, F. and {Bode}, N. and {Boer}, M. and {Bogaert}, G. and {Boldrini}, M. and {Bonavena}, L.~D. and {Bondu}, F. and {Bonilla}, E. and {Bonnand}, R. and {Booker}, P. and {Boom}, B.~A. and {Bork}, R. and {Boschi}, V. and {Bose}, N. and {Bose}, S. and {Bossilkov}, V. and {Boudart}, V. and {Bouffanais}, Y. and {Bozzi}, A. and {Bradaschia}, C. and {Brady}, P.~R. and {Bramley}, A. and {Branch}, A. and {Branchesi}, M. and {Brandt}, J. and {Brau}, J.~E. and {Breschi}, M. and {Briant}, T. and {Briggs}, J.~H. and {Brillet}, A. and {Brinkmann}, M. and {Brockill}, P. and {Brooks}, A.~F. and {Brooks}, J. and {Brown}, D.~D. and {Brunett}, S. and {Bruno}, G. and {Bruntz}, R. and {Bryant}, J. and {Bulik}, T. and {Bulten}, H.~J. and {Buonanno}, A. and {Buscicchio}, R. and {Buskulic}, D. and {Buy}, C. and {Byer}, R.~L. and {Davies}, G.~S. Cabourn and {Cadonati}, L. and {Cagnoli}, G. and {Cahillane}, C. and {Bustillo}, J. Calder{\'o}n and {Callaghan}, J.~D. and {Callister}, T.~A. and {Calloni}, E. and {Cameron}, J. and {Camp}, J.~B. and {Canepa}, M. and {Canevarolo}, S. and {Cannavacciuolo}, M. and {Cannon}, K.~C. and {Cao}, H. and {Cao}, Z. and {Capocasa}, E. and {Capote}, E. and {Carapella}, G. and {Carbognani}, F.},
        title = "{GWTC-3: Compact Binary Coalescences Observed by LIGO and Virgo during the Second Part of the Third Observing Run}",
      journal = {Physical Review X},
         year = 2023,
        month = oct,
       volume = {13},
       number = {4},
          eid = {041039},
        pages = {041039},
          doi = {10.1103/PhysRevX.13.041039},
archivePrefix = {arXiv},
       eprint = {2111.03606},
 primaryClass = {gr-qc},
       adsurl = {https://ui.adsabs.harvard.edu/abs/2023PhRvX..13d1039A}
}

@INPROCEEDINGS{chord_overview,
       author = {{Vanderlinde}, Keith and {Liu}, Adrian and {Gaensler}, Bryan and {Bond}, Dick and {Hinshaw}, Gary and {Ng}, Cherry and {Chiang}, Cynthia and {Stairs}, Ingrid and {Brown}, Jo-Anne and {Sievers}, Jonathan and {Mena}, Juan and {Smith}, Kendrick and {Bandura}, Kevin and {Masui}, Kiyoshi and {Spekkens}, Kristine and {Belostotski}, Leo and {Dobbs}, Matt and {Turok}, Neil and {Boyle}, Patrick and {Rupen}, Michael and {Landecker}, Tom and {Pen}, Ue-Li and {Kaspi}, Victoria},
        title = "{The Canadian Hydrogen Observatory and Radio-transient Detector (CHORD)}",
    booktitle = {Canadian Long Range Plan for Astronomy and Astrophysics White Papers},
         year = 2019,
       volume = {2020},
        month = oct,
          eid = {28},
        pages = {28},
          doi = {10.5281/zenodo.3765414},
archivePrefix = {arXiv},
       eprint = {1911.01777},
 primaryClass = {astro-ph.IM},
       adsurl = {https://ui.adsabs.harvard.edu/abs/2019clrp.2020...28V}
}

@INPROCEEDINGS{dsa2000_overview,
       author = {{Hallinan}, Gregg and {Ravi}, V. and {Weinreb}, S. and {Kocz}, J. and {Huang}, Y. and {Woody}, D.~P. and {Lamb}, J. and {D'Addario}, L. and {Catha}, M. and {Law}, C. and {Kulkarni}, S.~R. and {Phinney}, E.~S. and {Eastwood}, M.~W. and {Bouman}, K. and {McLaughlin}, M. and {Ransom}, S. and {Siemens}, X. and {Cordes}, J. and {Lynch}, R. and {Kaplan}, D. and {Brazier}, A. and {Bhatnagar}, S. and {Myers}, S. and {Walter}, F. and {Gaensler}, B.},
        title = "{The DSA-2000 {\textemdash} A Radio Survey Camera}",
    booktitle = {Bulletin of the American Astronomical Society},
         year = 2019,
       volume = {51},
        month = sep,
          eid = {255},
        pages = {255},
          doi = {10.48550/arXiv.1907.07648},
archivePrefix = {arXiv},
       eprint = {1907.07648},
 primaryClass = {astro-ph.IM},
       adsurl = {https://ui.adsabs.harvard.edu/abs/2019BAAS...51g.255H}
}

@ARTICLE{craco_overview,
       author = {{Wang}, Z. and {Bannister}, K.~W. and {Gupta}, V. and {Deng}, X. and {Pilawa}, M. and {Tuthill}, J. and {Bunton}, J.~D. and {Flynn}, C. and {Glowacki}, M. and {Jaini}, A. and {Lee}, Y.~W.~J. and {Lenc}, E. and {Lucero}, J. and {Paek}, A. and {Radhakrishnan}, R. and {Thyagarajan}, N. and {Uttarkar}, P. and {Wang}, Y. and {Bhat}, N.~D.~R. and {James}, C.~W. and {Moss}, V.~A. and {Murphy}, Tara and {Reynolds}, J.~E. and {Shannon}, R.~M. and {Spitler}, L.~G. and {Tzioumis}, A. and {Caleb}, M. and {Deller}, A.~T. and {Gordon}, A.~C. and {Marnoch}, L. and {Ryder}, S.~D. and {Simha}, S. and {Anderson}, C.~S. and {Ball}, L. and {Brodrick}, D. and {Cooray}, F.~R. and {Gupta}, N. and {Hayman}, D.~B. and {Ng}, A. and {Pearce}, S.~E. and {Phillips}, C. and {Voronkov}, M.~A. and {Westmeier}, T.},
        title = "{The CRAFT coherent (CRACO) upgrade I: System description and results of the 110-ms radio transient pilot survey}",
      journal = {\pasa},
         year = 2025,
        month = jan,
       volume = {42},
          eid = {e005},
        pages = {e005},
          doi = {10.1017/pasa.2024.107},
archivePrefix = {arXiv},
       eprint = {2409.10316},
 primaryClass = {astro-ph.HE},
       adsurl = {https://ui.adsabs.harvard.edu/abs/2025PASA...42....5W}
}

@phdthesis{darnieder2011bayesian,
  title={Bayesian methods for data-dependent priors},
  author={Darnieder, William Francis},
  year={2011},
  school={The Ohio State University}
}

@ARTICLE{blanchard+16,
       author = {{Blanchard}, Peter K. and {Berger}, Edo and {Fong}, Wen-fai},
        title = "{The Offset and Host Light Distributions of Long Gamma-Ray Bursts: A New View From HST Observations of Swift Bursts}",
      journal = {\apj},
         year = 2016,
        month = feb,
       volume = {817},
       number = {2},
          eid = {144},
        pages = {144},
          doi = {10.3847/0004-637X/817/2/144},
archivePrefix = {arXiv},
       eprint = {1509.07866},
 primaryClass = {astro-ph.HE},
       adsurl = {https://ui.adsabs.harvard.edu/abs/2016ApJ...817..144B}
}

@ARTICLE{fong+22,
       author = {{Fong}, Wen-fai and {Nugent}, Anya E. and {Dong}, Yuxin and {Berger}, Edo and {Paterson}, Kerry and {Chornock}, Ryan and {Levan}, Andrew and {Blanchard}, Peter and {Alexander}, Kate D. and {Andrews}, Jennifer and {Cobb}, Bethany E. and {Cucchiara}, Antonino and {Fox}, Derek and {Fryer}, Chris L. and {Gordon}, Alexa C. and {Kilpatrick}, Charles D. and {Lunnan}, Ragnhild and {Margutti}, Raffaella and {Miller}, Adam and {Milne}, Peter and {Nicholl}, Matt and {Perley}, Daniel and {Rastinejad}, Jillian and {Escorial}, Alicia Rouco and {Schroeder}, Genevieve and {Smith}, Nathan and {Tanvir}, Nial and {Terreran}, Giacomo},
        title = "{Short GRB Host Galaxies. I. Photometric and Spectroscopic Catalogs, Host Associations, and Galactocentric Offsets}",
      journal = {\apj},
         year = 2022,
        month = nov,
       volume = {940},
       number = {1},
          eid = {56},
        pages = {56},
          doi = {10.3847/1538-4357/ac91d0},
archivePrefix = {arXiv},
       eprint = {2206.01763},
 primaryClass = {astro-ph.GA},
       adsurl = {https://ui.adsabs.harvard.edu/abs/2022ApJ...940...56F}
}

@ARTICLE{james+22_hubble,
       author = {{James}, C.~W. and {Ghosh}, E.~M. and {Prochaska}, J.~X. and {Bannister}, K.~W. and {Bhandari}, S. and {Day}, C.~K. and {Deller}, A.~T. and {Glowacki}, M. and {Gordon}, A.~C. and {Heintz}, K.~E. and {Marnoch}, L. and {Ryder}, S.~D. and {Scott}, D.~R. and {Shannon}, R.~M. and {Tejos}, N.},
        title = "{A measurement of Hubble's Constant using Fast Radio Bursts}",
      journal = {\mnras},
         year = 2022,
        month = nov,
       volume = {516},
       number = {4},
        pages = {4862-4881},
          doi = {10.1093/mnras/stac2524},
archivePrefix = {arXiv},
       eprint = {2208.00819},
 primaryClass = {astro-ph.CO},
       adsurl = {https://ui.adsabs.harvard.edu/abs/2022MNRAS.516.4862J}
}

@ARTICLE{zevin+20,
       author = {{Zevin}, Michael and {Kelley}, Luke Zoltan and {Nugent}, Anya and {Fong}, Wen-fai and {Berry}, Christopher P.~L. and {Kalogera}, Vicky},
        title = "{Forward Modeling of Double Neutron Stars: Insights from Highly Offset Short Gamma-Ray Bursts}",
      journal = {\apj},
         year = 2020,
        month = dec,
       volume = {904},
       number = {2},
          eid = {190},
        pages = {190},
          doi = {10.3847/1538-4357/abc266},
archivePrefix = {arXiv},
       eprint = {1910.03598},
 primaryClass = {astro-ph.HE},
       adsurl = {https://ui.adsabs.harvard.edu/abs/2020ApJ...904..190Z}
}

@ARTICLE{tian+24,
       author = {{Tian}, J. and {Rajwade}, K.~M. and {Pastor-Marazuela}, I. and {Stappers}, B.~W. and {Bezuidenhout}, M.~C. and {Caleb}, M. and {Jankowski}, F. and {Barr}, E.~D. and {Kramer}, M.},
        title = "{Detection and localization of the highly active FRB 20240114A with MeerKAT}",
      journal = {\mnras},
         year = 2024,
        month = sep,
       volume = {533},
       number = {3},
        pages = {3174-3193},
          doi = {10.1093/mnras/stae2013},
archivePrefix = {arXiv},
       eprint = {2408.10988},
 primaryClass = {astro-ph.HE},
       adsurl = {https://ui.adsabs.harvard.edu/abs/2024MNRAS.533.3174T}
}

@ARTICLE{moroianu+26,
       author = {{Moroianu}, Alexandra M. and {Bhandari}, Shivani and {Drout}, Maria R. and {Hessels}, Jason W.~T. and {Hewitt}, Dant{\'e} M. and {Kirsten}, Franz and {Marcote}, Benito and {Pleunis}, Ziggy and {Snelders}, Mark P. and {Sridhar}, Navin and {Bach}, Uwe and {Bempong-Manful}, Emmanuel K. and {Bezrukovs}, Vladislavs and {Blaauw}, Richard and {Bray}, Justin D. and {Buttaccio}, Salvatore and {Chatterjee}, Shami and {Corongiu}, Alessandro and {Feiler}, Roman and {Gaensler}, B.~M. and {Gawro{\'n}ski}, Marcin P. and {Giroletti}, Marcello and {Ibik}, Adaeze L. and {Karuppusamy}, Ramesh and {Lazda}, Mattias and {Leung}, Calvin and {Lindqvist}, Michael and {Masui}, Kiyoshi W. and {Michilli}, Daniele and {Nimmo}, Kenzie and {Ould-Boukattine}, Omar S. and {Pandhi}, Ayush and {Paragi}, Zsolt and {Pearlman}, Aaron B. and {Puchalska}, Weronika and {Scholz}, Paul and {Shin}, Kaitlyn and {Sluman}, Jurjen J. and {Trudu}, Matteo and {Williams-Baldwin}, David and {Yang}, Jun},
        title = "{A Milliarcsecond Localization Associates FRB 20190417A with a Compact Persistent Radio Source and an Extreme Magnetoionic Environment}",
      journal = {\apjl},
         year = 2026,
        month = jan,
       volume = {996},
       number = {1},
          eid = {L16},
        pages = {L16},
          doi = {10.3847/2041-8213/ae28c7},
archivePrefix = {arXiv},
       eprint = {2509.05174},
 primaryClass = {astro-ph.HE},
       adsurl = {https://ui.adsabs.harvard.edu/abs/2026ApJ...996L..16M}
}

@ARTICLE{hewitt+24,
       author = {{Hewitt}, Dant{\'e} M. and {Bhandari}, Shivani and {Marcote}, Benito and {Hessels}, Jason W.~T. and {Nimmo}, Kenzie and {Kirsten}, Franz and {Bach}, Uwe and {Bezrukovs}, Vladislavs and {Bhardwaj}, Mohit and {Blaauw}, Richard and {Bray}, Justin D. and {Buttaccio}, Salvatore and {Corongiu}, Alessandro and {Gawro{\'n}ski}, Marcin P. and {Giroletti}, Marcello and {Keimpema}, Aard and {Maccaferri}, Giuseppe M. and {Paragi}, Zsolt and {Trudu}, Matteo and {Snelders}, Mark P. and {Venturi}, Tiziana and {Wang}, Na and {Williams-Baldwin}, David R.~A. and {Wrigley}, Nicholas H. and {Yang}, Jun and {Yuan}, Jianping P.},
        title = "{Milliarcsecond localization of the hyperactive repeating FRB 20220912A}",
      journal = {\mnras},
         year = 2024,
        month = apr,
       volume = {529},
       number = {2},
        pages = {1814-1826},
          doi = {10.1093/mnras/stae632},
archivePrefix = {arXiv},
       eprint = {2312.14490},
 primaryClass = {astro-ph.HE},
       adsurl = {https://ui.adsabs.harvard.edu/abs/2024MNRAS.529.1814H}
}

@ARTICLE{hewitt+24b,
       author = {{Hewitt}, Dant{\'e} M. and {Bhardwaj}, Mohit and {Gordon}, Alexa C. and {Kirichenko}, Aida and {Nimmo}, Kenzie and {Bhandari}, Shivani and {Cognard}, Isma{\"e}l and {Fong}, Wen-fai and {Gil de Paz}, Armando and {Gopinath}, Akshatha and {Hessels}, Jason W.~T. and {Kirsten}, Franz and {Marcote}, Benito and {Bezrukovs}, Vladislavs and {Blaauw}, Richard and {Bray}, Justin D. and {Buttaccio}, Salvatore and {Cassanelli}, Tomas and {Chawla}, Pragya and {Corongiu}, Alessandro and {Deng}, William and {Didehbani}, Hannah N. and {Dong}, Yuxin and {Gawro{\'n}ski}, Marcin P. and {Giroletti}, Marcello and {Guillemot}, Lucas and {Huang}, Jeff and {Ivanov}, Dmitriy V. and {Joseph}, Ronniy C. and {Kaspi}, Victoria M. and {Kharinov}, Mikhail A. and {Lazda}, Mattias and {Lindqvist}, Michael and {Maccaferri}, Giuseppe and {Mas-Ribas}, Lluis and {Masui}, Kiyoshi W. and {Mckinven}, Ryan and {Melnikov}, Alexey and {Michilli}, Daniele and {Mikhailov}, Andrey G. and {Nugent}, Anya E. and {Ould-Boukattine}, Omar S. and {Paragi}, Zsolt and {Pearlman}, Aaron B. and {Pen}, Ue-Li and {Pleunis}, Ziggy and {Sand}, Ketan R. and {Shah}, Vishwangi and {Shin}, Kaitlyn and {Snelders}, Mark P. and {Venturi}, Tiziana and {Wang}, Na and {Williams-Baldwin}, David R.~A. and {Yang}, Jun and {Yuan}, Jianping P.},
        title = "{A Repeating Fast Radio Burst Source in a Low-luminosity Dwarf Galaxy}",
      journal = {\apjl},
         year = 2024,
        month = dec,
       volume = {977},
       number = {1},
          eid = {L4},
        pages = {L4},
          doi = {10.3847/2041-8213/ad8ce1},
archivePrefix = {arXiv},
       eprint = {2410.17044},
 primaryClass = {astro-ph.HE},
       adsurl = {https://ui.adsabs.harvard.edu/abs/2024ApJ...977L...4H}
}

@ARTICLE{bhardwaj+25,
       author = {{Bhardwaj}, M. and {Snelders}, M.~P. and {Hessels}, J.~W.~T. and {Gil de Paz}, A. and {Bhandari}, S. and {Marcote}, B. and {Kirichenko}, A. and {Ould-Boukattine}, O.~S. and {Kirsten}, F. and {Bempong-Manful}, E.~K. and {Bezrukovs}, V. and {Bray}, J.~D. and {Buttaccio}, S. and {Corongiu}, A. and {Feiler}, R. and {Gawro{\'n}ski}, M.~P. and {Giroletti}, M. and {Hewitt}, D.~M. and {Lindqvist}, M. and {Maccaferri}, G. and {Moroianu}, A. and {Nimmo}, K. and {Paragi}, Z. and {Puchalska}, W. and {Wang}, N. and {Williams-Baldwin}, D. and {Yuan}, J.~P.},
        title = "{A Hyperactive Fast Radio Burst Pinpointed in an SMC-like Satellite Host Galaxy}",
      journal = {\apjl},
         year = 2025,
        month = oct,
       volume = {992},
       number = {2},
          eid = {L35},
        pages = {L35},
          doi = {10.3847/2041-8213/ae0b68},
archivePrefix = {arXiv},
       eprint = {2506.11915},
 primaryClass = {astro-ph.HE},
       adsurl = {https://ui.adsabs.harvard.edu/abs/2025ApJ...992L..35B}
}

@ARTICLE{james+22_sf,
       author = {{James}, C.~W. and {Prochaska}, J.~X. and {Macquart}, J.-P. and {North-Hickey}, F.~O. and {Bannister}, K.~W. and {Dunning}, A.},
        title = "{The fast radio burst population evolves, consistent with the star formation rate}",
      journal = {\mnras},
         year = 2022,
        month = feb,
       volume = {510},
       number = {1},
        pages = {L18-L23},
          doi = {10.1093/mnrasl/slab117},
archivePrefix = {arXiv},
       eprint = {2101.07998},
 primaryClass = {astro-ph.HE},
       adsurl = {https://ui.adsabs.harvard.edu/abs/2022MNRAS.510L..18J}
}

@ARTICLE{glowacki+25,
       author = {{Glowacki}, Marcin and {Bera}, Apurba and {James}, Clancy and {Patterson}, Jasper and {Deller}, Adam T. and {Gordon}, Alexa and {Marnoch}, Lachlan and {Muller}, August and {Prochaska}, Xavier and {Ryder}, Stuart and {Shannon}, Ryan M. and {Tejos}, Nicolas and {Mannings}, Alexandra G.},
        title = "{An investigation into correlations between FRB and host galaxy properties}",
      journal = {\pasa},
         year = 2025,
        month = nov,
       volume = {42},
          eid = {e157},
        pages = {e157},
          doi = {10.1017/pasa.2025.10122},
archivePrefix = {arXiv},
       eprint = {2506.23403},
 primaryClass = {astro-ph.HE},
       adsurl = {https://ui.adsabs.harvard.edu/abs/2025PASA...42..157G}
}

@ARTICLE{shin+23,
       author = {{Shin}, Kaitlyn and {Masui}, Kiyoshi W. and {Bhardwaj}, Mohit and {Cassanelli}, Tomas and {Chawla}, Pragya and {Dobbs}, Matt and {Dong}, Fengqiu Adam and {Fonseca}, Emmanuel and {Gaensler}, B.~M. and {Herrera-Mart{\'\i}n}, Antonio and {Kaczmarek}, Jane and {Kaspi}, Victoria and {Leung}, Calvin and {Merryfield}, Marcus and {Michilli}, Daniele and {M{\"u}nchmeyer}, Moritz and {Pearlman}, Aaron B. and {Rafiei-Ravandi}, Masoud and {Smith}, Kendrick and {Stairs}, Ingrid and {Tendulkar}, Shriharsh P.},
        title = "{Inferring the Energy and Distance Distributions of Fast Radio Bursts Using the First CHIME/FRB Catalog}",
      journal = {\apj},
         year = 2023,
        month = feb,
       volume = {944},
       number = {1},
          eid = {105},
        pages = {105},
          doi = {10.3847/1538-4357/acaf06},
archivePrefix = {arXiv},
       eprint = {2207.14316},
 primaryClass = {astro-ph.HE},
       adsurl = {https://ui.adsabs.harvard.edu/abs/2023ApJ...944..105S}
}

@ARTICLE{gagliano+21,
       author = {{Gagliano}, Alex and {Narayan}, Gautham and {Engel}, Andrew and {Carrasco Kind}, Matias and {LSST Dark Energy Science Collaboration}},
        title = "{GHOST: Using Only Host Galaxy Information to Accurately Associate and Distinguish Supernovae}",
      journal = {\apj},
         year = 2021,
        month = feb,
       volume = {908},
       number = {2},
          eid = {170},
        pages = {170},
          doi = {10.3847/1538-4357/abd02b},
archivePrefix = {arXiv},
       eprint = {2008.09630},
 primaryClass = {astro-ph.GA},
       adsurl = {https://ui.adsabs.harvard.edu/abs/2021ApJ...908..170G}
}

@ARTICLE{gupta+16,
       author = {{Gupta}, Ravi R. and {Kuhlmann}, Steve and {Kovacs}, Eve and {Spinka}, Harold and {Kessler}, Richard and {Goldstein}, Daniel A. and {Liotine}, Camille and {Pomian}, Katarzyna and {D'Andrea}, Chris B. and {Sullivan}, Mark and {Carretero}, Jorge and {Castander}, Francisco J. and {Nichol}, Robert C. and {Finley}, David A. and {Fischer}, John A. and {Foley}, Ryan J. and {Kim}, Alex G. and {Papadopoulos}, Andreas and {Sako}, Masao and {Scolnic}, Daniel M. and {Smith}, Mathew and {Tucker}, Brad E. and {Uddin}, Syed and {Wolf}, Rachel C. and {Yuan}, Fang and {Abbott}, Tim M.~C. and {Abdalla}, Filipe B. and {Benoit-L{\'e}vy}, Aur{\'e}lien and {Bertin}, Emmanuel and {Brooks}, David and {Carnero Rosell}, Aurelio and {Carrasco Kind}, Matias and {Cunha}, Carlos E. and {da Costa}, Luiz N. and {Desai}, Shantanu and {Doel}, Peter and {Eifler}, Tim F. and {Evrard}, August E. and {Flaugher}, Brenna and {Fosalba}, Pablo and {Gazta{\~n}aga}, Enrique and {Gruen}, Daniel and {Gruendl}, Robert and {James}, David J. and {Kuehn}, Kyler and {Kuropatkin}, Nikolay and {Maia}, Marcio A.~G. and {Marshall}, Jennifer L. and {Miquel}, Ramon and {Plazas}, Andr{\'e}s A. and {Romer}, A. Kathy and {S{\'a}nchez}, Eusebio and {Schubnell}, Michael and {Sevilla-Noarbe}, Ignacio and {Sobreira}, Fl{\'a}via and {Suchyta}, Eric and {Swanson}, Molly E.~C. and {Tarle}, Gregory and {Walker}, Alistair R. and {Wester}, William},
        title = "{Host Galaxy Identification for Supernova Surveys}",
      journal = {\aj},
         year = 2016,
        month = dec,
       volume = {152},
       number = {6},
          eid = {154},
        pages = {154},
          doi = {10.3847/0004-6256/152/6/154},
archivePrefix = {arXiv},
       eprint = {1604.06138},
 primaryClass = {astro-ph.CO},
       adsurl = {https://ui.adsabs.harvard.edu/abs/2016AJ....152..154G}
}

@ARTICLE{sako+18,
       author = {{Sako}, Masao and {Bassett}, Bruce and {Becker}, Andrew C. and {Brown}, Peter J. and {Campbell}, Heather and {Wolf}, Rachel and {Cinabro}, David and {D'Andrea}, Chris B. and {Dawson}, Kyle S. and {DeJongh}, Fritz and {Depoy}, Darren L. and {Dilday}, Ben and {Doi}, Mamoru and {Filippenko}, Alexei V. and {Fischer}, John A. and {Foley}, Ryan J. and {Frieman}, Joshua A. and {Galbany}, Lluis and {Garnavich}, Peter M. and {Goobar}, Ariel and {Gupta}, Ravi R. and {Hill}, Gary J. and {Hayden}, Brian T. and {Hlozek}, Ren{\'e}e and {Holtzman}, Jon A. and {Hopp}, Ulrich and {Jha}, Saurabh W. and {Kessler}, Richard and {Kollatschny}, Wolfram and {Leloudas}, Giorgos and {Marriner}, John and {Marshall}, Jennifer L. and {Miquel}, Ramon and {Morokuma}, Tomoki and {Mosher}, Jennifer and {Nichol}, Robert C. and {Nordin}, Jakob and {Olmstead}, Matthew D. and {{\"O}stman}, Linda and {Prieto}, Jose L. and {Richmond}, Michael and {Romani}, Roger W. and {Sollerman}, Jesper and {Stritzinger}, Max and {Schneider}, Donald P. and {Smith}, Mathew and {Wheeler}, J. Craig and {Yasuda}, Naoki and {Zheng}, Chen},
        title = "{The Data Release of the Sloan Digital Sky Survey-II Supernova Survey}",
      journal = {\pasp},
         year = 2018,
        month = jun,
       volume = {130},
       number = {988},
        pages = {064002},
          doi = {10.1088/1538-3873/aab4e0},
archivePrefix = {arXiv},
       eprint = {1401.3317},
 primaryClass = {astro-ph.CO},
       adsurl = {https://ui.adsabs.harvard.edu/abs/2018PASP..130f4002S}
}

@ARTICLE{driver+16,
       author = {{Driver}, Simon P. and {Andrews}, Stephen K. and {Davies}, Luke J. and {Robotham}, Aaron S.~G. and {Wright}, Angus H. and {Windhorst}, Rogier A. and {Cohen}, Seth and {Emig}, Kim and {Jansen}, Rolf A. and {Dunne}, Loretta},
        title = "{Measurements of Extragalactic Background Light from the Far UV to the Far IR from Deep Ground- and Space-based Galaxy Counts}",
      journal = {\apj},
         year = 2016,
        month = aug,
       volume = {827},
       number = {2},
          eid = {108},
        pages = {108},
          doi = {10.3847/0004-637X/827/2/108},
archivePrefix = {arXiv},
       eprint = {1605.01523},
 primaryClass = {astro-ph.GA},
       adsurl = {https://ui.adsabs.harvard.edu/abs/2016ApJ...827..108D}
}

@ARTICLE{barbary+09,
       author = {{Barbary}, K. and {Dawson}, K.~S. and {Tokita}, K. and {Aldering}, G. and {Amanullah}, R. and {Connolly}, N.~V. and {Doi}, M. and {Faccioli}, L. and {Fadeyev}, V. and {Fruchter}, A.~S. and {Goldhaber}, G. and {Goobar}, A. and {Gude}, A. and {Huang}, X. and {Ihara}, Y. and {Konishi}, K. and {Kowalski}, M. and {Lidman}, C. and {Meyers}, J. and {Morokuma}, T. and {Nugent}, P. and {Perlmutter}, S. and {Rubin}, D. and {Schlegel}, D. and {Spadafora}, A.~L. and {Suzuki}, N. and {Swift}, H.~K. and {Takanashi}, N. and {Thomas}, R.~C. and {Yasuda}, N.},
        title = "{Discovery of an Unusual Optical Transient with the Hubble Space Telescope}",
      journal = {\apj},
         year = 2009,
        month = jan,
       volume = {690},
       number = {2},
        pages = {1358-1362},
          doi = {10.1088/0004-637X/690/2/1358},
archivePrefix = {arXiv},
       eprint = {0809.1648},
 primaryClass = {astro-ph},
       adsurl = {https://ui.adsabs.harvard.edu/abs/2009ApJ...690.1358B}
}

@ARTICLE{marnoch+23,
       author = {{Marnoch}, Lachlan and {Ryder}, Stuart D. and {James}, Clancy W. and {Gordon}, Alexa C. and {Sammons}, Mawson W. and {Prochaska}, J. Xavier and {Tejos}, Nicolas and {Deller}, Adam T. and {Scott}, Danica R. and {Bhandari}, Shivani and {Glowacki}, Marcin and {Mahony}, Elizabeth K. and {McDermid}, Richard M. and {Sadler}, Elaine M. and {Shannon}, Ryan M. and {Qiu}, Hao},
        title = "{The unseen host galaxy and high dispersion measure of a precisely localized fast radio burst suggests a high-redshift origin}",
      journal = {\mnras},
         year = 2023,
        month = oct,
       volume = {525},
       number = {1},
        pages = {994-1007},
          doi = {10.1093/mnras/stad2353},
archivePrefix = {arXiv},
       eprint = {2307.14702},
 primaryClass = {astro-ph.HE},
       adsurl = {https://ui.adsabs.harvard.edu/abs/2023MNRAS.525..994M}
}

@ARTICLE{ravi+19,
       author = {{Ravi}, V. and {Catha}, M. and {D'Addario}, L. and {Djorgovski}, S.~G. and {Hallinan}, G. and {Hobbs}, R. and {Kocz}, J. and {Kulkarni}, S.~R. and {Shi}, J. and {Vedantham}, H.~K. and {Weinreb}, S. and {Woody}, D.~P.},
        title = "{A fast radio burst localized to a massive galaxy}",
      journal = {\nat},
         year = 2019,
        month = aug,
       volume = {572},
       number = {7769},
        pages = {352-354},
          doi = {10.1038/s41586-019-1389-7},
archivePrefix = {arXiv},
       eprint = {1907.01542},
 primaryClass = {astro-ph.HE},
       adsurl = {https://ui.adsabs.harvard.edu/abs/2019Natur.572..352R}
}

@ARTICLE{law+24,
       author = {{Law}, Casey J. and {Sharma}, Kritti and {Ravi}, Vikram and {Chen}, Ge and {Catha}, Morgan and {Connor}, Liam and {Faber}, Jakob T. and {Hallinan}, Gregg and {Harnach}, Charlie and {Hellbourg}, Greg and {Hobbs}, Rick and {Hodge}, David and {Hodges}, Mark and {Lamb}, James W. and {Rasmussen}, Paul and {Sherman}, Myles B. and {Shi}, Jun and {Simard}, Dana and {Squillace}, Reynier and {Weinreb}, Sander and {Woody}, David P. and {Yurk}, Nitika Yadlapalli},
        title = "{Deep Synoptic Array Science: First FRB and Host Galaxy Catalog}",
      journal = {\apj},
         year = 2024,
        month = may,
       volume = {967},
       number = {1},
          eid = {29},
        pages = {29},
          doi = {10.3847/1538-4357/ad3736},
archivePrefix = {arXiv},
       eprint = {2307.03344},
 primaryClass = {astro-ph.HE},
       adsurl = {https://ui.adsabs.harvard.edu/abs/2024ApJ...967...29L}
}

@ARTICLE{bayesian_guidance,
       author = {{Eadie}, Gwendolyn M. and {Speagle}, Joshua S. and {Cisewski-Kehe}, Jessi and {Foreman-Mackey}, Daniel and {Huppenkothen}, Daniela and {Jones}, David E. and {Springford}, Aaron and {Tak}, Hyungsuk},
        title = "{Practical Guidance for Bayesian Inference in Astronomy}",
      journal = {arXiv e-prints},
         year = 2023,
        month = feb,
          eid = {arXiv:2302.04703},
        pages = {arXiv:2302.04703},
          doi = {10.48550/arXiv.2302.04703},
archivePrefix = {arXiv},
       eprint = {2302.04703},
 primaryClass = {astro-ph.IM},
       adsurl = {https://ui.adsabs.harvard.edu/abs/2023arXiv230204703E}
}

@ARTICLE{ps1,
       author = {{Chambers}, K.~C. and {Magnier}, E.~A. and {Metcalfe}, N. and {Flewelling}, H.~A. and {Huber}, M.~E. and {Waters}, C.~Z. and {Denneau}, L. and {Draper}, P.~W. and {Farrow}, D. and {Finkbeiner}, D.~P. and {Holmberg}, C. and {Koppenhoefer}, J. and {Price}, P.~A. and {Rest}, A. and {Saglia}, R.~P. and {Schlafly}, E.~F. and {Smartt}, S.~J. and {Sweeney}, W. and {Wainscoat}, R.~J. and {Burgett}, W.~S. and {Chastel}, S. and {Grav}, T. and {Heasley}, J.~N. and {Hodapp}, K.~W. and {Jedicke}, R. and {Kaiser}, N. and {Kudritzki}, R. -P. and {Luppino}, G.~A. and {Lupton}, R.~H. and {Monet}, D.~G. and {Morgan}, J.~S. and {Onaka}, P.~M. and {Shiao}, B. and {Stubbs}, C.~W. and {Tonry}, J.~L. and {White}, R. and {Ba{\~n}ados}, E. and {Bell}, E.~F. and {Bender}, R. and {Bernard}, E.~J. and {Boegner}, M. and {Boffi}, F. and {Botticella}, M.~T. and {Calamida}, A. and {Casertano}, S. and {Chen}, W. -P. and {Chen}, X. and {Cole}, S. and {Deacon}, N. and {Frenk}, C. and {Fitzsimmons}, A. and {Gezari}, S. and {Gibbs}, V. and {Goessl}, C. and {Goggia}, T. and {Gourgue}, R. and {Goldman}, B. and {Grant}, P. and {Grebel}, E.~K. and {Hambly}, N.~C. and {Hasinger}, G. and {Heavens}, A.~F. and {Heckman}, T.~M. and {Henderson}, R. and {Henning}, T. and {Holman}, M. and {Hopp}, U. and {Ip}, W. -H. and {Isani}, S. and {Jackson}, M. and {Keyes}, C.~D. and {Koekemoer}, A.~M. and {Kotak}, R. and {Le}, D. and {Liska}, D. and {Long}, K.~S. and {Lucey}, J.~R. and {Liu}, M. and {Martin}, N.~F. and {Masci}, G. and {McLean}, B. and {Mindel}, E. and {Misra}, P. and {Morganson}, E. and {Murphy}, D.~N.~A. and {Obaika}, A. and {Narayan}, G. and {Nieto-Santisteban}, M.~A. and {Norberg}, P. and {Peacock}, J.~A. and {Pier}, E.~A. and {Postman}, M. and {Primak}, N. and {Rae}, C. and {Rai}, A. and {Riess}, A. and {Riffeser}, A. and {Rix}, H.~W. and {R{\"o}ser}, S. and {Russel}, R. and {Rutz}, L. and {Schilbach}, E. and {Schultz}, A.~S.~B. and {Scolnic}, D. and {Strolger}, L. and {Szalay}, A. and {Seitz}, S. and {Small}, E. and {Smith}, K.~W. and {Soderblom}, D.~R. and {Taylor}, P. and {Thomson}, R. and {Taylor}, A.~N. and {Thakar}, A.~R. and {Thiel}, J. and {Thilker}, D. and {Unger}, D. and {Urata}, Y. and {Valenti}, J. and {Wagner}, J. and {Walder}, T. and {Walter}, F. and {Watters}, S.~P. and {Werner}, S. and {Wood-Vasey}, W.~M. and {Wyse}, R.},
        title = "{The Pan-STARRS1 Surveys}",
      journal = {arXiv e-prints},
         year = 2016,
        month = dec,
          eid = {arXiv:1612.05560},
        pages = {arXiv:1612.05560},
          doi = {10.48550/arXiv.1612.05560},
archivePrefix = {arXiv},
       eprint = {1612.05560},
 primaryClass = {astro-ph.IM},
       adsurl = {https://ui.adsabs.harvard.edu/abs/2016arXiv161205560C}
}

@ARTICLE{dlis,
       author = {{Dey}, Arjun and {Schlegel}, David J. and {Lang}, Dustin and {Blum}, Robert and {Burleigh}, Kaylan and {Fan}, Xiaohui and {Findlay}, Joseph R. and {Finkbeiner}, Doug and {Herrera}, David and {Juneau}, St{\'e}phanie and {Landriau}, Martin and {Levi}, Michael and {McGreer}, Ian and {Meisner}, Aaron and {Myers}, Adam D. and {Moustakas}, John and {Nugent}, Peter and {Patej}, Anna and {Schlafly}, Edward F. and {Walker}, Alistair R. and {Valdes}, Francisco and {Weaver}, Benjamin A. and {Y{\`e}che}, Christophe and {Zou}, Hu and {Zhou}, Xu and {Abareshi}, Behzad and {Abbott}, T.~M.~C. and {Abolfathi}, Bela and {Aguilera}, C. and {Alam}, Shadab and {Allen}, Lori and {Alvarez}, A. and {Annis}, James and {Ansarinejad}, Behzad and {Aubert}, Marie and {Beechert}, Jacqueline and {Bell}, Eric F. and {BenZvi}, Segev Y. and {Beutler}, Florian and {Bielby}, Richard M. and {Bolton}, Adam S. and {Brice{\~n}o}, C{\'e}sar and {Buckley-Geer}, Elizabeth J. and {Butler}, Karen and {Calamida}, Annalisa and {Carlberg}, Raymond G. and {Carter}, Paul and {Casas}, Ricard and {Castander}, Francisco J. and {Choi}, Yumi and {Comparat}, Johan and {Cukanovaite}, Elena and {Delubac}, Timoth{\'e}e and {DeVries}, Kaitlin and {Dey}, Sharmila and {Dhungana}, Govinda and {Dickinson}, Mark and {Ding}, Zhejie and {Donaldson}, John B. and {Duan}, Yutong and {Duckworth}, Christopher J. and {Eftekharzadeh}, Sarah and {Eisenstein}, Daniel J. and {Etourneau}, Thomas and {Fagrelius}, Parker A. and {Farihi}, Jay and {Fitzpatrick}, Mike and {Font-Ribera}, Andreu and {Fulmer}, Leah and {G{\"a}nsicke}, Boris T. and {Gaztanaga}, Enrique and {George}, Koshy and {Gerdes}, David W. and {Gontcho}, Satya Gontcho A. and {Gorgoni}, Claudio and {Green}, Gregory and {Guy}, Julien and {Harmer}, Diane and {Hernandez}, M. and {Honscheid}, Klaus and {Huang}, Lijuan Wendy and {James}, David J. and {Jannuzi}, Buell T. and {Jiang}, Linhua and {Joyce}, Richard and {Karcher}, Armin and {Karkar}, Sonia and {Kehoe}, Robert and {Kneib}, Jean-Paul and {Kueter-Young}, Andrea and {Lan}, Ting-Wen and {Lauer}, Tod R. and {Le Guillou}, Laurent and {Le Van Suu}, Auguste and {Lee}, Jae Hyeon and {Lesser}, Michael and {Perreault Levasseur}, Laurence and {Li}, Ting S. and {Mann}, Justin L. and {Marshall}, Robert and {Mart{\'\i}nez-V{\'a}zquez}, C.~E. and {Martini}, Paul and {du Mas des Bourboux}, H{\'e}lion and {McManus}, Sean and {Meier}, Tobias Gabriel and {M{\'e}nard}, Brice and {Metcalfe}, Nigel and {Mu{\~n}oz-Guti{\'e}rrez}, Andrea and {Najita}, Joan and {Napier}, Kevin and {Narayan}, Gautham and {Newman}, Jeffrey A. and {Nie}, Jundan and {Nord}, Brian and {Norman}, Dara J. and {Olsen}, Knut A.~G. and {Paat}, Anthony and {Palanque-Delabrouille}, Nathalie and {Peng}, Xiyan and {Poppett}, Claire L. and {Poremba}, Megan R. and {Prakash}, Abhishek and {Rabinowitz}, David and {Raichoor}, Anand and {Rezaie}, Mehdi and {Robertson}, A.~N. and {Roe}, Natalie A. and {Ross}, Ashley J. and {Ross}, Nicholas P. and {Rudnick}, Gregory and {Safonova}, Sasha and {Saha}, Abhijit and {S{\'a}nchez}, F. Javier and {Savary}, Elodie and {Schweiker}, Heidi and {Scott}, Adam and {Seo}, Hee-Jong and {Shan}, Huanyuan and {Silva}, David R. and {Slepian}, Zachary and {Soto}, Christian and {Sprayberry}, David and {Staten}, Ryan and {Stillman}, Coley M. and {Stupak}, Robert J. and {Summers}, David L. and {Sien Tie}, Suk and {Tirado}, H. and {Vargas-Maga{\~n}a}, Mariana and {Vivas}, A. Katherina and {Wechsler}, Risa H. and {Williams}, Doug and {Yang}, Jinyi and {Yang}, Qian and {Yapici}, Tolga and {Zaritsky}, Dennis and {Zenteno}, A. and {Zhang}, Kai and {Zhang}, Tianmeng and {Zhou}, Rongpu and {Zhou}, Zhimin},
        title = "{Overview of the DESI Legacy Imaging Surveys}",
      journal = {\aj},
         year = 2019,
        month = may,
       volume = {157},
       number = {5},
          eid = {168},
        pages = {168},
          doi = {10.3847/1538-3881/ab089d},
archivePrefix = {arXiv},
       eprint = {1804.08657},
 primaryClass = {astro-ph.IM},
       adsurl = {https://ui.adsabs.harvard.edu/abs/2019AJ....157..168D}
}

@ARTICLE{millenium_sim,
       author = {{Henriques}, Bruno M.~B. and {White}, Simon D.~M. and {Thomas}, Peter A. and {Angulo}, Raul and {Guo}, Qi and {Lemson}, Gerard and {Springel}, Volker and {Overzier}, Roderik},
        title = "{Galaxy formation in the Planck cosmology - I. Matching the observed evolution of star formation rates, colours and stellar masses}",
      journal = {\mnras},
         year = 2015,
        month = aug,
       volume = {451},
       number = {3},
        pages = {2663-2680},
          doi = {10.1093/mnras/stv705},
archivePrefix = {arXiv},
       eprint = {1410.0365},
 primaryClass = {astro-ph.GA},
       adsurl = {https://ui.adsabs.harvard.edu/abs/2015MNRAS.451.2663H}
}

@ARTICLE{seebeck+21,
       author = {{Seebeck}, Jerome and {Ravi}, Vikram and {Connor}, Liam and {Law}, Casey and {Simard}, Dana and {Uzgil}, Bade},
        title = "{The Effects of Selection Biases on the Analysis of Localised Fast Radio Bursts}",
      journal = {arXiv e-prints},
         year = 2021,
        month = dec,
          eid = {arXiv:2112.07639},
        pages = {arXiv:2112.07639},
          doi = {10.48550/arXiv.2112.07639},
archivePrefix = {arXiv},
       eprint = {2112.07639},
 primaryClass = {astro-ph.HE},
       adsurl = {https://ui.adsabs.harvard.edu/abs/2021arXiv211207639S}
}

@ARTICLE{michilli+23,
       author = {{Michilli}, Daniele and {Bhardwaj}, Mohit and {Brar}, Charanjot and {Gaensler}, B.~M. and {Kaspi}, Victoria M. and {Kirichenko}, Aida and {Masui}, Kiyoshi W. and {Mckinven}, Ryan and {Ng}, Cherry and {Patel}, Chitrang and {Sand}, Ketan R. and {Scholz}, Paul and {Shin}, Kaitlyn and {Siegel}, Seth R. and {Stairs}, Ingrid and {Cassanelli}, Tomas and {Cook}, Amanda M. and {Dobbs}, Matt and {Dong}, Fengqiu Adam and {Fonseca}, Emmanuel and {Ibik}, Adaeze and {Kaczmarek}, Jane and {Leung}, Calvin and {Pearlman}, Aaron B. and {Petroff}, Emily and {Pleunis}, Ziggy and {Rafiei-Ravandi}, Masoud and {Sanghavi}, Pranav and {Shaw}, J. Richard and {Tendulkar}, Shriharsh P.},
        title = "{Subarcminute Localization of 13 Repeating Fast Radio Bursts Detected by CHIME/FRB}",
      journal = {\apj},
         year = 2023,
        month = jun,
       volume = {950},
       number = {2},
          eid = {134},
        pages = {134},
          doi = {10.3847/1538-4357/accf89},
archivePrefix = {arXiv},
       eprint = {2212.11941},
 primaryClass = {astro-ph.HE},
       adsurl = {https://ui.adsabs.harvard.edu/abs/2023ApJ...950..134M}
}

@ARTICLE{leung+21,
       author = {{Leung}, Calvin and {Mena-Parra}, Juan and {Masui}, Kiyoshi and {Bandura}, Kevin and {Bhardwaj}, Mohit and {Boyle}, P.~J. and {Brar}, Charanjot and {Bruneault}, Mathieu and {Cassanelli}, Tomas and {Cubranic}, Davor and {Kaczmarek}, Jane F. and {Kaspi}, Victoria and {Landecker}, Tom and {Michilli}, Daniele and {Milutinovic}, Nikola and {Patel}, Chitrang and {Pleunis}, Ziggy and {Rahman}, Mubdi and {Renard}, Andre and {Sanghavi}, Pranav and {Stairs}, Ingrid H. and {Scholz}, Paul and {Vanderlinde}, Keith and {Chime/Frb Collaboration}},
        title = "{A Synoptic VLBI Technique for Localizing Nonrepeating Fast Radio Bursts with CHIME/FRB}",
      journal = {\aj},
         year = 2021,
        month = feb,
       volume = {161},
       number = {2},
          eid = {81},
        pages = {81},
          doi = {10.3847/1538-3881/abd174},
archivePrefix = {arXiv},
       eprint = {2008.11738},
 primaryClass = {astro-ph.IM},
       adsurl = {https://ui.adsabs.harvard.edu/abs/2021AJ....161...81L}
}

@ARTICLE{bhardwaj+21_m81,
       author = {{Bhardwaj}, M. and {Gaensler}, B.~M. and {Kaspi}, V.~M. and {Landecker}, T.~L. and {Mckinven}, R. and {Michilli}, D. and {Pleunis}, Z. and {Tendulkar}, S.~P. and {Andersen}, B.~C. and {Boyle}, P.~J. and {Cassanelli}, T. and {Chawla}, P. and {Cook}, A. and {Dobbs}, M. and {Fonseca}, E. and {Kaczmarek}, J. and {Leung}, C. and {Masui}, K. and {Mnchmeyer}, M. and {Ng}, C. and {Rafiei-Ravandi}, M. and {Scholz}, P. and {Shin}, K. and {Smith}, K.~M. and {Stairs}, I.~H. and {Zwaniga}, A.~V.},
        title = "{A Nearby Repeating Fast Radio Burst in the Direction of M81}",
      journal = {\apjl},
         year = 2021,
        month = apr,
       volume = {910},
       number = {2},
          eid = {L18},
        pages = {L18},
          doi = {10.3847/2041-8213/abeaa6},
archivePrefix = {arXiv},
       eprint = {2103.01295},
 primaryClass = {astro-ph.HE},
       adsurl = {https://ui.adsabs.harvard.edu/abs/2021ApJ...910L..18B}
}

@ARTICLE{gordon+25,
       author = {{Gordon}, Alexa C. and {Fong}, Wen-fai and {Deller}, Adam T. and {Marnoch}, Lachlan and {Lim}, Sungsoon and {Peng}, Eric W. and {Bannister}, Keith W. and {Bera}, Apurba and {Bhat}, N.~D.~R. and {Dial}, Tyson and {Dong}, Yuxin and {Eftekhari}, Tarraneh and {Glowacki}, Marcin and {Gourdji}, Kelly and {Gupta}, Vivek and {Jahns-Schindler}, Joscha N. and {Jaini}, Akhil and {Kilpatrick}, Charles D. and {Liu}, Chang and {Prochaska}, J. Xavier and {Ryder}, Stuart D. and {Shannon}, Ryan M. and {Simha}, Sunil and {Tejos}, Nicolas and {Wang}, Yuanming and {Wang}, Ziteng},
        title = "{Mapping the Spatial Distribution of Fast Radio Bursts within their Host Galaxies}",
      journal = {\apj},
         year = 2025,
        month = nov,
       volume = {993},
       number = {1},
          eid = {119},
        pages = {119},
          doi = {10.3847/1538-4357/ae0298},
archivePrefix = {arXiv},
       eprint = {2506.06453},
 primaryClass = {astro-ph.GA},
       adsurl = {https://ui.adsabs.harvard.edu/abs/2025ApJ...993..119G}
}

@ARTICLE{gordon+23,
       author = {{Gordon}, Alexa C. and {Fong}, Wen-fai and {Kilpatrick}, Charles D. and {Eftekhari}, Tarraneh and {Leja}, Joel and {Prochaska}, J. Xavier and {Nugent}, Anya E. and {Bhandari}, Shivani and {Blanchard}, Peter K. and {Caleb}, Manisha and {Day}, Cherie K. and {Deller}, Adam T. and {Dong}, Yuxin and {Glowacki}, Marcin and {Gourdji}, Kelly and {Mannings}, Alexandra G. and {Mahoney}, Elizabeth K. and {Marnoch}, Lachlan and {Miller}, Adam A. and {Paterson}, Kerry and {Rastinejad}, Jillian C. and {Ryder}, Stuart D. and {Sadler}, Elaine M. and {Scott}, Danica R. and {Sears}, Huei and {Shannon}, Ryan M. and {Simha}, Sunil and {Stappers}, Benjamin W. and {Tejos}, Nicolas},
        title = "{The Demographics, Stellar Populations, and Star Formation Histories of Fast Radio Burst Host Galaxies: Implications for the Progenitors}",
      journal = {\apj},
         year = 2023,
        month = sep,
       volume = {954},
       number = {1},
          eid = {80},
        pages = {80},
          doi = {10.3847/1538-4357/ace5aa},
archivePrefix = {arXiv},
       eprint = {2302.05465},
 primaryClass = {astro-ph.GA},
       adsurl = {https://ui.adsabs.harvard.edu/abs/2023ApJ...954...80G}
}

@ARTICLE{outriggers_overview,
       author = {{CHIME/FRB Collaboration} and {Amiri}, Mandana and {Andersen}, Bridget C. and {Andrew}, Shion and {Bandura}, Kevin and {Bhardwaj}, Mohit and {Bhopi}, Kalyani and {Bidula}, Vadym and {Boyle}, P.~J. and {Brar}, Charanjot and {Carlson}, Mark and {Cassanelli}, Tomas and {Cassity}, Alyssa and {Chatterjee}, Shami and {Cliche}, Jean-Fran{\c{c}}ois and {Curtin}, Alice P. and {Darlinger}, Rachel and {DeBoer}, David R. and {Dobbs}, Matt and {Dong}, Fengqiu Adam and {Eadie}, Gwendolyn and {Fonseca}, Emmanuel and {Gaensler}, B.~M. and {Gusinskaia}, Nina and {Halpern}, Mark and {Hendricksen}, Ian and {Hessels}, Jason and {Joseph}, Ronniy C. and {Kaczmarek}, Jane and {Kaspi}, Victoria M. and {Khairy}, Kholoud and {Landecker}, T.~L. and {Lanman}, Adam E. and {Kit Lau}, Albert Wai and {Lazda}, Mattias and {Leung}, Calvin and {Main}, Robert A. and {Masui}, Kiyoshi W. and {Mckinven}, Ryan and {Mena-Parra}, Juan and {Meyers}, Bradley W. and {Michilli}, Daniele and {Milutinovic}, Nikola and {Nimmo}, Kenzie and {Noble}, Gavin and {Pandhi}, Ayush and {Pearlman}, Aaron B. and {Peterson}, Jeffrey B. and {Petroff}, Emily and {Pleunis}, Ziggy and {Pollak}, Alexander W. and {Rafiei-Ravandi}, Masoud and {Renard}, Andre and {Sammons}, Mawson W. and {Sand}, Ketan R. and {Sanghavi}, Pranav and {Scholz}, Paul and {Shah}, Vishwangi and {Shin}, Kaitlyn and {Siegel}, Seth R. and {Siemion}, Andrew and {Sievers}, Jonathan L. and {Smith}, Kendrick and {Spear}, David and {Stairs}, Ingrid and {Vanderlinde}, Keith and {Wang}, Haochen and {Willis}, Jacob P. and {Zegmott}, Tarik J.},
        title = "{CHIME/FRB Outriggers: Design Overview}",
      journal = {arXiv e-prints},
         year = 2025,
        month = apr,
          eid = {arXiv:2504.05192},
        pages = {arXiv:2504.05192},
          doi = {10.48550/arXiv.2504.05192},
archivePrefix = {arXiv},
       eprint = {2504.05192},
 primaryClass = {astro-ph.HE},
       adsurl = {https://ui.adsabs.harvard.edu/abs/2025arXiv250405192F}
}

@ARTICLE{cosmos,
       author = {{Scoville}, N. and {Aussel}, H. and {Brusa}, M. and {Capak}, P. and {Carollo}, C.~M. and {Elvis}, M. and {Giavalisco}, M. and {Guzzo}, L. and {Hasinger}, G. and {Impey}, C. and {Kneib}, J. -P. and {LeFevre}, O. and {Lilly}, S.~J. and {Mobasher}, B. and {Renzini}, A. and {Rich}, R.~M. and {Sanders}, D.~B. and {Schinnerer}, E. and {Schminovich}, D. and {Shopbell}, P. and {Taniguchi}, Y. and {Tyson}, N.~D.},
        title = "{The Cosmic Evolution Survey (COSMOS): Overview}",
      journal = {\apjs},
         year = 2007,
        month = sep,
       volume = {172},
       number = {1},
        pages = {1-8},
          doi = {10.1086/516585},
archivePrefix = {arXiv},
       eprint = {astro-ph/0612305},
 primaryClass = {astro-ph},
       adsurl = {https://ui.adsabs.harvard.edu/abs/2007ApJS..172....1S}
}

@ARTICLE{injections,
       author = {{Merryfield}, Marcus and {Tendulkar}, Shriharsh P. and {Shin}, Kaitlyn and {Andersen}, Bridget and {Josephy}, Alexander and {Good}, Deborah and {Dong}, Fengqiu Adam and {Masui}, Kiyoshi W. and {Lang}, Dustin and {M{\"u}nchmeyer}, Moritz and {Brar}, Charanjot and {Cassanelli}, Tomas and {Dobbs}, Matt and {Fonseca}, Emmanuel and {Kaspi}, Victoria M. and {Mena-Parra}, Juan and {Pleunis}, Ziggy and {Rafiei-Ravandi}, Masoud and {Sand}, Ketan R. and {Scholz}, Paul and {Smith}, Kendrick and {Stairs}, Ingrid H.},
        title = "{An Injection System for the CHIME/FRB Experiment}",
      journal = {\aj},
         year = 2023,
        month = apr,
       volume = {165},
       number = {4},
          eid = {152},
        pages = {152},
          doi = {10.3847/1538-3881/ac9ab5},
archivePrefix = {arXiv},
       eprint = {2206.14079},
 primaryClass = {astro-ph.IM},
       adsurl = {https://ui.adsabs.harvard.edu/abs/2023AJ....165..152M}
}

@ARTICLE{james_chime,
       author = {{James}, C.~W.},
        title = "{Modelling repetition in zDM: A single population of repeating fast radio bursts can explain CHIME data}",
      journal = {\pasa},
         year = 2023,
        month = dec,
       volume = {40},
          eid = {e057},
        pages = {e057},
          doi = {10.1017/pasa.2023.51},
archivePrefix = {arXiv},
       eprint = {2306.17403},
 primaryClass = {astro-ph.HE},
       adsurl = {https://ui.adsabs.harvard.edu/abs/2023PASA...40...57J}
}

@ARTICLE{james+22_zdm,
       author = {{James}, C.~W. and {Prochaska}, J.~X. and {Macquart}, J. -P. and {North-Hickey}, F.~O. and {Bannister}, K.~W. and {Dunning}, A.},
        title = "{The z-DM distribution of fast radio bursts}",
      journal = {\mnras},
         year = 2022,
        month = feb,
       volume = {509},
       number = {4},
        pages = {4775-4802},
          doi = {10.1093/mnras/stab3051},
archivePrefix = {arXiv},
       eprint = {2101.08005},
 primaryClass = {astro-ph.HE},
       adsurl = {https://ui.adsabs.harvard.edu/abs/2022MNRAS.509.4775J}
}

@ARTICLE{kko_catalog,
       author = {{CHIME/FRB Collaboration} and {Amiri}, Mandana and {Amouyal}, Daniel and {Andersen}, Bridget C. and {Andrew}, Shion and {Bandura}, Kevin and {Bhardwaj}, Mohit and {Boyle}, P.~J. and {Brar}, Charanjot and {Cassity}, Alyssa and {Chatterjee}, Shami and {Curtin}, Alice P. and {Dobbs}, Matt and {Dong}, Fengqiu Adam and {Dong}, Yuxin and {Eadie}, Gwendolyn M. and {Eftekhari}, Tarraneh and {Fong}, Wen-fai and {Fonseca}, Emmanuel and {Gaensler}, B.~M. and {Halpern}, Mark and {Hessels}, Jason W.~T. and {Hopkins}, Hans and {Ibik}, Adaeze L. and {Joseph}, Ronniy C. and {Kaczmarek}, Jane and {Kahinga}, Lordrick and {Kaspi}, Victoria and {Khairy}, Kholoud and {Kilpatrick}, Charles D. and {Lanman}, Adam E. and {Lazda}, Mattias and {Leung}, Calvin and {Main}, Robert and {Mas-Ribas}, Lluis and {Masui}, Kiyoshi W. and {Mckinven}, Ryan and {Mena-Parra}, Juan and {Meyers}, Bradley W. and {Michilli}, Daniele and {Milutinovic}, Nikola and {Nimmo}, Kenzie and {Noble}, Gavin and {Pandhi}, Ayush and {Shivraj Patil}, Swarali and {Pearlman}, Aaron B. and {Petroff}, Emily and {Pleunis}, Ziggy and {Prochaska}, J. Xavier and {Rafiei-Ravandi}, Masoud and {Rahman}, Mubdi and {Renard}, Andre and {Sammons}, Mawson W. and {Sand}, Ketan R. and {Scholz}, Paul and {Shah}, Vishwangi and {Shin}, Kaitlyn and {Siegel}, Seth R. and {Simha}, Sunil and {Smith}, Kendrick and {Stairs}, Ingrid and {Vanderlinde}, Keith and {Wang}, Haochen and {Wulf}, Dallas and {Zegmott}, Tarik J.},
        title = "{A Catalog of Local Universe Fast Radio Bursts from CHIME/FRB and the KKO Outrigger}",
      journal = {arXiv e-prints},
         year = 2025,
        month = feb,
          eid = {arXiv:2502.11217},
        pages = {arXiv:2502.11217},
          doi = {10.48550/arXiv.2502.11217},
archivePrefix = {arXiv},
       eprint = {2502.11217},
 primaryClass = {astro-ph.HE},
       adsurl = {https://ui.adsabs.harvard.edu/abs/2025arXiv250211217F}
}

@ARTICLE{james+25,
       author = {{James}, Clancy W. and {Prochaska}, J. Xavier and {Bera}, Apurba},
        title = "{Effects of Localization Precision on Identified Fast Radio Burst Host Galaxy Magnitudes}",
      journal = {Research Notes of the American Astronomical Society},
         year = 2025,
        month = mar,
       volume = {9},
       number = {3},
          eid = {47},
        pages = {47},
          doi = {10.3847/2515-5172/adbbe6},
archivePrefix = {arXiv},
       eprint = {2502.16791},
 primaryClass = {astro-ph.HE},
       adsurl = {https://ui.adsabs.harvard.edu/abs/2025RNAAS...9...47J}
}

@ARTICLE{wu+23,
       author = {{Wu}, Xiaohan and {McQuinn}, Matthew},
        title = "{A Measurement of Circumgalactic Gas around Nearby Galaxies Using Fast Radio Bursts}",
      journal = {\apj},
         year = 2023,
        month = mar,
       volume = {945},
       number = {2},
          eid = {87},
        pages = {87},
          doi = {10.3847/1538-4357/acbc7d},
archivePrefix = {arXiv},
       eprint = {2209.04455},
 primaryClass = {astro-ph.GA},
       adsurl = {https://ui.adsabs.harvard.edu/abs/2023ApJ...945...87W}
}

@ARTICLE{bhardwaj+24,
       author = {{Bhardwaj}, Mohit and {Michilli}, Daniele and {Kirichenko}, Aida Yu. and {Modilim}, Obinna and {Shin}, Kaitlyn and {Kaspi}, Victoria M. and {Andersen}, Bridget C. and {Cassanelli}, Tomas and {Brar}, Charanjot and {Chatterjee}, Shami and {Cook}, Amanda M. and {Dong}, Fengqiu Adam and {Fonseca}, Emmanuel and {Gaensler}, B.~M. and {Ibik}, Adaeze L. and {Kaczmarek}, J.~F. and {Lanman}, Adam E. and {Leung}, Calvin and {Masui}, K.~W. and {Pandhi}, Ayush and {Pearlman}, Aaron B. and {Petroff}, Emily and {Pleunis}, Ziggy and {Prochaska}, J. Xavier and {Rafiei-Ravandi}, Masoud and {Sand}, Ketan R. and {Scholz}, Paul and {Smith}, Kendrick M.},
        title = "{Host Galaxies for Four Nearby CHIME/FRB Sources and the Local Universe FRB Host Galaxy Population}",
      journal = {\apjl},
         year = 2024,
        month = aug,
       volume = {971},
       number = {2},
          eid = {L51},
        pages = {L51},
          doi = {10.3847/2041-8213/ad64d1},
archivePrefix = {arXiv},
       eprint = {2310.10018},
 primaryClass = {astro-ph.HE},
       adsurl = {https://ui.adsabs.harvard.edu/abs/2024ApJ...971L..51B}
}

@ARTICLE{curtin+26,
       author = {{Curtin}, Alice P. and {Andrew}, Shion and {Simha}, Sunil and {Cai}, Alice and {Nimmo}, Kenzie and {Chatterjee}, Shami and {Cook}, Amanda M. and {Dong}, Fengqiu Adam and {Dong}, Yuxin and {Eftekhari}, Tarraneh and {Fong}, Wen-fai and {Fonseca}, Emmanuel and {Hessels}, Jason W.~T. and {Joseph}, Ronniy C. and {Kaspi}, Victoria and {Leung}, Calvin and {Main}, Robert and {Masui}, Kiyoshi W. and {Mckinven}, Ryan and {Michilli}, Daniele and {Ng}, Mason and {Pandhi}, Ayush and {Pearlman}, Aaron B. and {Sammons}, Mawson W. and {Sand}, Ketan R. and {Scholz}, Paul and {Shah}, Vishwangi and {Shin}, Kaitlyn and {Tohuvavohu}, Aaron},
        title = "{CHIME/FRB Discovery and Localization of the Swift-observed FRB 20241228A}",
      journal = {\apj},
         year = 2026,
        month = feb,
       volume = {998},
       number = {1},
          eid = {97},
        pages = {97},
          doi = {10.3847/1538-4357/ae2ea0},
archivePrefix = {arXiv},
       eprint = {2506.10961},
 primaryClass = {astro-ph.HE},
       adsurl = {https://ui.adsabs.harvard.edu/abs/2026ApJ...998...97C}
}

@ARTICLE{leung+25,
       author = {{Leung}, Calvin and {Andrew}, Shion and {Masui}, Kiyoshi W. and {Brar}, Charanjot and {Cassanelli}, Tomas and {Chatterjee}, Shami and {Kaspi}, Victoria and {Khairy}, Kholoud and {Lanman}, Adam E. and {Lazda}, Mattias and {Mena-Parra}, Juan and {Noble}, Gavin and {Pearlman}, Aaron B. and {Rahman}, Mubdi and {Sanghavi}, Pranav and {Shah}, Vishwangi and {Chime/Frb Collaboration}},
        title = "{A VLBI Software Correlator for Fast Radio Transients}",
      journal = {\aj},
         year = 2025,
        month = jul,
       volume = {170},
       number = {1},
          eid = {53},
        pages = {53},
          doi = {10.3847/1538-3881/add876},
archivePrefix = {arXiv},
       eprint = {2403.05631},
 primaryClass = {astro-ph.IM},
       adsurl = {https://ui.adsabs.harvard.edu/abs/2025AJ....170...53L}
}

@ARTICLE{andrew+25,
       author = {{Andrew}, Shion and {Leung}, Calvin and {Li}, Alexander and {Masui}, Kiyoshi W. and {Andersen}, Bridget C. and {Bandura}, Kevin and {Curtin}, Alice P. and {Kaczmarek}, Jane and {Lanman}, Adam E. and {Lazda}, Mattias and {Mena-Parra}, Juan and {Michilli}, Daniele and {Nimmo}, Kenzie and {Pearlman}, Aaron B. and {Rahman}, Mubdi and {Shah}, Vishwangi and {Shin}, Kaitlyn and {Wang}, Haochen and {Chime/Frb Collaboration}},
        title = "{A Very Long Baseline Interferometry Calibrator Grid at 600 MHz for Fast Radio Transient Localizations with CHIME/FRB Outriggers}",
      journal = {\apj},
         year = 2025,
        month = mar,
       volume = {981},
       number = {1},
          eid = {39},
        pages = {39},
          doi = {10.3847/1538-4357/adaf8d},
archivePrefix = {arXiv},
       eprint = {2409.11476},
 primaryClass = {astro-ph.IM},
       adsurl = {https://ui.adsabs.harvard.edu/abs/2025ApJ...981...39A}
}

@ARTICLE{rbfloat,
       author = {{CHIME/FRB Collaboration} and {Abbott}, Thomas C. and {Amouyal}, Daniel and {Andersen}, Bridget C. and {Andrew}, Shion E. and {Bandura}, Kevin and {Bhardwaj}, Mohit and {Bhopi}, Kalyani and {Bhusare}, Yash and {Brar}, Charanjot and {Cai}, Alice and {Cassanelli}, Tomas and {Chatterjee}, Shami and {Cliche}, Jean-Fran{\c{c}}ois and {Cook}, Amanda M. and {Curtin}, Alice P. and {Davies-Velie}, Evan and {Dobbs}, Matt and {Dong}, Fengqiu Adam and {Dong}, Yuxin and {Eadie}, Gwendolyn and {Eftekhari}, Tarraneh and {Fong}, Wen-Fai and {Fonseca}, Emmanuel and {Gaensler}, B.~M. and {Gusinskaia}, Nina and {Hessels}, Jason W.~T. and {Hewitt}, Dant{\'e} M. and {Huang}, Jeff and {Jain}, Naman and {Joseph}, Ronniy. C. and {Kahinga}, Lordrick and {Kaspi}, Victoria M. and {Khan}, Afrasiyab (Afrokk) and {Kharel}, Bikash and {Lanman}, Adam E. and {L'Argent}, Magnus and {Lazda}, Mattias and {Leung}, Calvin and {Main}, Robert and {Mas-Ribas}, Lluis and {Masui}, Kiyoshi W. and {McGregor}, Kyle and {McKinven}, Ryan and {Mena-Parra}, Juan and {Michilli}, Daniele and {Mulyk}, Nicole and {Ng}, Mason and {Nimmo}, Kenzie and {Pandhi}, Ayush and {Patil}, Swarali Shivraj and {Pearlman}, Aaron B. and {Pen}, Ue-Li and {Pleunis}, Ziggy and {Prochaska}, J. Xavier and {Rafiei-Ravandi}, Masoud and {Ransom}, Scott M. and {Sachdeva}, Gurman and {Sammons}, Mawson W. and {Sand}, Ketan R. and {Scholz}, Paul and {Shah}, Vishwangi and {Shin}, Kaitlyn and {Siegel}, Seth R. and {Simha}, Sunil and {Smith}, Kendrick and {Stairs}, Ingrid and {Stenning}, David C. and {Wang}, Haochen and {Boles}, Thomas and {Cognard}, Isma{\"e}l and {Dijkema}, Tammo Jan and {Filippenko}, Alexei V. and {Gawro{\'n}ski}, Marcin P. and {Herrmann}, Wolfgang and {Kilpatrick}, Charles D. and {Kirsten}, Franz and {Knabel}, Shawn and {Ould-Boukattine}, Omar S. and {Paugnat}, Hadrien and {Puchalska}, Weronika and {Sheu}, William and {Suresh}, Aswin and {Tohuvavohu}, Aaron and {Treu}, Tommaso and {Zheng}, Weikang},
        title = "{FRB 20250316A: A Brilliant and Nearby One-off Fast Radio Burst Localized to 13 pc Precision}",
      journal = {\apjl},
         year = 2025,
        month = aug,
       volume = {989},
       number = {2},
          eid = {L48},
        pages = {L48},
          doi = {10.3847/2041-8213/adf62f},
archivePrefix = {arXiv},
       eprint = {2506.19006},
 primaryClass = {astro-ph.HE},
       adsurl = {https://ui.adsabs.harvard.edu/abs/2025ApJ...989L..48C}
}

@ARTICLE{lanman+24,
       author = {{Lanman}, Adam E. and {Andrew}, Shion and {Lazda}, Mattias and {Shah}, Vishwangi and {Amiri}, Mandana and {Balasubramanian}, Arvind and {Bandura}, Kevin and {Boyle}, P.~J. and {Brar}, Charanjot and {Carlson}, Mark and {Cliche}, Jean-Fran{\c{c}}ois and {Gusinskaia}, Nina and {Hendricksen}, Ian T. and {Kaczmarek}, J.~F. and {Landecker}, Tom and {Leung}, Calvin and {Mckinven}, Ryan and {Mena-Parra}, Juan and {Milutinovic}, Nikola and {Nimmo}, Kenzie and {Pearlman}, Aaron B. and {Renard}, Andre and {Rahman}, Mubdi and {Shaw}, J. Richard and {Siegel}, Seth R. and {Smegal}, Rick J. and {Cassanelli}, Tomas and {Chatterjee}, Shami and {Curtin}, Alice P. and {Dobbs}, Matt and {Dong}, Fengqiu Adam and {Halpern}, Mark and {Hopkins}, Hans and {Kaspi}, Victoria M. and {Khairy}, Kholoud and {Masui}, Kiyoshi W. and {Meyers}, Bradley W. and {Michilli}, Daniele and {Petroff}, Emily and {Pinsonneault-Marotte}, Tristan and {Pleunis}, Ziggy and {Rafiei-Ravandi}, Masoud and {Shin}, Kaitlyn and {Smith}, Kendrick and {Vanderlinde}, Keith and {Zegmott}, Tarik J.},
        title = "{CHIME/FRB Outriggers: KKO Station System and Commissioning Results}",
      journal = {\aj},
         year = 2024,
        month = aug,
       volume = {168},
       number = {2},
          eid = {87},
        pages = {87},
          doi = {10.3847/1538-3881/ad5838},
archivePrefix = {arXiv},
       eprint = {2402.07898},
 primaryClass = {astro-ph.IM},
       adsurl = {https://ui.adsabs.harvard.edu/abs/2024AJ....168...87L}
}

@ARTICLE{bhardwaj+24b,
       author = {{Bhardwaj}, Mohit and {Lee}, Jimin and {Ji}, Kevin},
        title = "{Selection bias obfuscates the discovery of fast radio burst sources}",
      journal = {\nat},
         year = 2024,
        month = oct,
       volume = {634},
       number = {8036},
        pages = {1065-1069},
          doi = {10.1038/s41586-024-08065-w},
archivePrefix = {arXiv},
       eprint = {2408.01876},
 primaryClass = {astro-ph.HE},
       adsurl = {https://ui.adsabs.harvard.edu/abs/2024Natur.634.1065B}
}

@ARTICLE{basecat1,
       author = {{CHIME/FRB Collaboration} and {Amiri}, Mandana and {Andersen}, Bridget C. and {Andrew}, Shion and {Bandura}, Kevin and {Bhardwaj}, Mohit and {Boyle}, P.~J. and {Brar}, Charanjot and {Breitman}, Daniela and {Cassanelli}, Tomas and {Chawla}, Pragya and {Cook}, Amanda M. and {Curtin}, Alice P. and {Dobbs}, Matt and {Dong}, Fengqiu Adam and {Eadie}, Gwendolyn and {Fonseca}, Emmanuel and {Gaensler}, B.~M. and {Giri}, Utkarsh and {Herrera-Martin}, Antonio and {Hopkins}, Hans and {Ibik}, Adaeze L. and {Joseph}, Ronniy C. and {Kaczmarek}, J.~F. and {Kader}, Zarif and {Kaspi}, Victoria M. and {Lanman}, Adam E. and {Lazda}, Mattias and {Leung}, Calvin and {Liu}, Siqi and {Masui}, Kiyoshi W. and {McKinven}, Ryan and {Mena-Parra}, Juan and {Merryfield}, Marcus and {Michilli}, Daniele and {Ng}, Cherry and {Nimmo}, Kenzie and {Noble}, Gavin and {Pandhi}, Ayush and {Patel}, Chitrang and {Pearlman}, Aaron B. and {Pen}, Ue-Li and {Petroff}, Emily and {Pleunis}, Ziggy and {Rafiei-Ravandi}, Masoud and {Rahman}, Mubdi and {Ransom}, Scott M. and {Sand}, Ketan R. and {Scholz}, Paul and {Shah}, Vishwangi and {Shin}, Kaitlyn and {Shpunarska}, Yuliya and {Siegel}, Seth R. and {Smith}, Kendrick and {Stairs}, Ingrid and {Stenning}, David C. and {Vanderlinde}, Keith and {Wang}, Haochen and {White}, Henry and {Wulf}, Dallas},
        title = "{Updating the First CHIME/FRB Catalog of Fast Radio Bursts with Baseband Data}",
      journal = {\apj},
         year = 2024,
        month = jul,
       volume = {969},
       number = {2},
          eid = {145},
        pages = {145},
          doi = {10.3847/1538-4357/ad464b},
archivePrefix = {arXiv},
       eprint = {2311.00111},
 primaryClass = {astro-ph.HE},
       adsurl = {https://ui.adsabs.harvard.edu/abs/2024ApJ...969..145C}
}

@ARTICLE{nimmo+22,
       author = {{Nimmo}, K. and {Hewitt}, D.~M. and {Hessels}, J.~W.~T. and {Kirsten}, F. and {Marcote}, B. and {Bach}, U. and {Blaauw}, R. and {Burgay}, M. and {Corongiu}, A. and {Feiler}, R. and {Gawro{\'n}ski}, M.~P. and {Giroletti}, M. and {Karuppusamy}, R. and {Keimpema}, A. and {Kharinov}, M.~A. and {Lindqvist}, M. and {Maccaferri}, G. and {Melnikov}, A. and {Mikhailov}, A. and {Ould-Boukattine}, O.~S. and {Paragi}, Z. and {Pilia}, M. and {Possenti}, A. and {Snelders}, M.~P. and {Surcis}, G. and {Trudu}, M. and {Venturi}, T. and {Vlemmings}, W. and {Wang}, N. and {Yang}, J. and {Yuan}, J.},
        title = "{Milliarcsecond Localization of the Repeating FRB 20201124A}",
      journal = {\apjl},
         year = 2022,
        month = mar,
       volume = {927},
       number = {1},
          eid = {L3},
        pages = {L3},
          doi = {10.3847/2041-8213/ac540f},
archivePrefix = {arXiv},
       eprint = {2111.01600},
 primaryClass = {astro-ph.HE},
       adsurl = {https://ui.adsabs.harvard.edu/abs/2022ApJ...927L...3N}
}

@ARTICLE{marcote+20,
       author = {{Marcote}, B. and {Nimmo}, K. and {Hessels}, J.~W.~T. and {Tendulkar}, S.~P. and {Bassa}, C.~G. and {Paragi}, Z. and {Keimpema}, A. and {Bhardwaj}, M. and {Karuppusamy}, R. and {Kaspi}, V.~M. and {Law}, C.~J. and {Michilli}, D. and {Aggarwal}, K. and {Andersen}, B. and {Archibald}, A.~M. and {Bandura}, K. and {Bower}, G.~C. and {Boyle}, P.~J. and {Brar}, C. and {Burke-Spolaor}, S. and {Butler}, B.~J. and {Cassanelli}, T. and {Chawla}, P. and {Demorest}, P. and {Dobbs}, M. and {Fonseca}, E. and {Giri}, U. and {Good}, D.~C. and {Gourdji}, K. and {Josephy}, A. and {Kirichenko}, A. Yu. and {Kirsten}, F. and {Landecker}, T.~L. and {Lang}, D. and {Lazio}, T.~J.~W. and {Li}, D.~Z. and {Lin}, H. -H. and {Linford}, J.~D. and {Masui}, K. and {Mena-Parra}, J. and {Naidu}, A. and {Ng}, C. and {Patel}, C. and {Pen}, U. -L. and {Pleunis}, Z. and {Rafiei-Ravandi}, M. and {Rahman}, M. and {Renard}, A. and {Scholz}, P. and {Siegel}, S.~R. and {Smith}, K.~M. and {Stairs}, I.~H. and {Vanderlinde}, K. and {Zwaniga}, A.~V.},
        title = "{A repeating fast radio burst source localized to a nearby spiral galaxy}",
      journal = {\nat},
         year = 2020,
        month = jan,
       volume = {577},
       number = {7789},
        pages = {190-194},
          doi = {10.1038/s41586-019-1866-z},
archivePrefix = {arXiv},
       eprint = {2001.02222},
 primaryClass = {astro-ph.HE},
       adsurl = {https://ui.adsabs.harvard.edu/abs/2020Natur.577..190M}
}

@ARTICLE{macquart+20,
       author = {{Macquart}, J. -P. and {Prochaska}, J.~X. and {McQuinn}, M. and {Bannister}, K.~W. and {Bhandari}, S. and {Day}, C.~K. and {Deller}, A.~T. and {Ekers}, R.~D. and {James}, C.~W. and {Marnoch}, L. and {Os{\l}owski}, S. and {Phillips}, C. and {Ryder}, S.~D. and {Scott}, D.~R. and {Shannon}, R.~M. and {Tejos}, N.},
        title = "{A census of baryons in the Universe from localized fast radio bursts}",
      journal = {\nat},
         year = 2020,
        month = may,
       volume = {581},
       number = {7809},
        pages = {391-395},
          doi = {10.1038/s41586-020-2300-2},
archivePrefix = {arXiv},
       eprint = {2005.13161},
 primaryClass = {astro-ph.CO},
       adsurl = {https://ui.adsabs.harvard.edu/abs/2020Natur.581..391M}
}

\appendix
\section{Host \& PATH Catalog Creation}\label{app:catalog_creation}

For clarity and posterity, here we list all of the steps and parameter cuts that we completed when constructing the potential host and pre-queried PATH catalogs described in Sections~\ref{sec:placing_frbs_in_host_galaxies} and \ref{sec:running_path}. We produce two corresponding versions of the PATH and host galaxy catalogs: one in which PATH candidates and intermediate-magnitude hosts come from the Legacy Surveys and one in which they come from Pan-STARRS. In both, the deeper HSC-SSP catalog supplies the hosts that PATH cannot see, and SGA20 supplies the largest galaxies.

\subsection{Querying} \label{app:querying}

We query four catalogs over all four fields (AEGIS, Autumn, HECTOMAP, and Spring) of the HSC-SSP PDR3 Wide layer \citep{hsc_pdr3}, tract by tract. Specifically, there are $839$ tracts that contain HSC-SSP, Legacy Surveys (and SGA20), and Pan-STARRS data. The particular parameters and catalog tables that we queried are as follows:
\begin{itemize}[itemsep=1pt, parsep=1pt]
\item \textbf{HSC-SSP PDR3 Wide} (\texttt{pdr3\_wide.summary}\footnote{Column definitions are given in the \href{https://hsc-release.mtk.nao.ac.jp/schema/}{HSC-SSP schema browser}.}; \citealt{hsc_pdr3}): source IDs and positions (\texttt{object\_id}, \texttt{ra}, \texttt{dec}), $r$-band Kron magnitudes (\texttt{r\_kronflux\_mag}), extendedness (\texttt{r\_extendedness\_value}), blendedness (\texttt{m\_r\_blendedness\_abs}), a clean-pixel flag (\texttt{r\_is\_clean\_centerpixels}), and second-order shape moments of each source and of the local PSF (\texttt{r\_sdssshape\_shape11/12/22} and \texttt{r\_sdssshape\_psf\_shape11/12/22}).

\item \textbf{Legacy Surveys DR8} (\texttt{ls\_dr8.tractor}\footnote{See the \href{https://www.legacysurvey.org/dr8/catalogs/}{DR8 catalog} and \href{https://www.legacysurvey.org/dr8/bitmasks/}{\texttt{maskbit}} documentation.}; \citealt{dlis}): source IDs and positions (\texttt{ls\_id}, \texttt{ra}, \texttt{dec}), $r$-band magnitudes (\texttt{mag\_r}), morphological type (\texttt{type}), Gaia point-source flags (\texttt{gaia\_pointsource}), half-light radii of the de Vaucouleurs and exponential models (\texttt{shapedev\_r}, \texttt{shapeexp\_r}), quality bitmasks (\texttt{maskbits}), the number of $r$-band exposures (\texttt{nobs\_r}), the fraction of each source's flux contributed by its neighbors (\texttt{fracflux\_r}), and the reference catalog flag marking large galaxies (\texttt{ref\_cat}).

\item \textbf{Pan-STARRS1 DR2} (\texttt{ObjectThin}, \texttt{StackObjectThin}, and \texttt{StackObjectView}\footnote{See the MAST field descriptions for \href{https://outerspace.stsci.edu/display/PANSTARRS/PS1+ObjectThin+table+fields}{\texttt{ObjectThin}}, \href{https://outerspace.stsci.edu/display/PANSTARRS/PS1+StackObjectThin+table+fields}{\texttt{StackObjectThin}}, and \href{https://outerspace.stsci.edu/display/PANSTARRS/PS1+StackObjectView+table+fields}{\texttt{StackObjectView}}, and the \href{https://archive.stsci.edu/hlsp/ps1-psc}{PS1-PSC data page}}; \citealt{ps1}): source IDs and positions (\texttt{objID}, \texttt{raStack}, \texttt{decStack}), $r$-band Kron magnitudes and radii (\texttt{rKronMag}, \texttt{rKronRad}), $i$-band PSF and Kron magnitudes (\texttt{iPSFMag}, \texttt{iKronMag}), the $r$-band PSF likelihood (\texttt{rPSFLikelihood}), and point-source scores (\texttt{ps\_score} from \texttt{HLSP\_PS1\_PSC.pointsource\_scores}; \citealt{ps1_psc}). At query time, we require that each source have more than one detection (\texttt{nDetections}$\,>1$).

\item \textbf{Siena Galaxy Atlas 2020} (\texttt{SGA-2020.fits}\footnote{See the \href{https://www.legacysurvey.org/sga/sga2020/}{SGA-2020 data model}.}; \citealt{sga20}): positions (\texttt{RA}, \texttt{DEC}), axis ratios and position angles (\texttt{BA}, \texttt{PA}), half-light semi-major axes (\texttt{R\_SMA50}), and $r$-band magnitudes within the 26\,mag\,arcsec$^{-2}$ isophote (\texttt{R\_MAG\_SB26}) of large nearby galaxies.
\end{itemize}
To keep the HSC-SSP query to a manageable size, we retain all HSC-SSP sources with $m_r < 23$ or $m_r > 26$ (based on \texttt{r\_kronflux\_mag}) but only a random $1\%$ of sources with $23 < m_r < 26$. We undo this subsampling by weighting when building the host catalog.

\subsection{Single-Survey Cleaning} \label{app:single_survey_cleaning}

Before combining catalogs, we first clean each catalog using its own parameters, with the goal of removing stars, poorly-fit sources, and catalog artifacts like galaxy shredding. We also convert angular size measurements to half-light radii, $\phi$, to ensure the definition is consistent across the surveys. The resulting steps are as follows:
\begin{itemize}[itemsep=1pt, parsep=1pt]
\item \textbf{HSC-SSP:} We require successful centroid, shape, and Kron flux measurements (\texttt{r\_sdsscentroid\_flag}, \texttt{r\_sdssshape\_flag}, and \texttt{r\_kronflux\_flag} must be \texttt{False}) and clean central pixels (\texttt{r\_is\_clean\_centerpixels} must be \texttt{True}), and remove stars by requiring \texttt{r\_extendedness\_value}$\,>0.5$. We compute $\phi = 1.1774\,(\texttt{xx}\cdot \texttt{yy} - \texttt{xy}^2)^{1/4}$ from the PSF-subtracted second moments\footnote{$\texttt{xx/xy/yy} = \texttt{r\_sdssshape\_shape11/12/22}$}, where the preceding factor converts a Gaussian width to a half-light radius, and remove sources that are unresolved (smaller than one pixel, $\phi < 0.168''$). To avoid HSC-SSP saturation, we keep only sources in the range $18 < m_r < 28$. Finally, to clean galaxy shreds, we also remove sources that share significant flux with their neighbors (\texttt{m\_r\_blendedness\_abs}$\,>0.5$).

\item \textbf{Legacy Surveys:} First, we require sources that have been observed in $r$-band (\texttt{nobs\_r}$\,\geq 1$). Based on \texttt{maskbits} flags, we then remove sources that are saturated or masked in the $r$-band, have failed model fits, are located outside the primary image region, or are within bright-star or globular-cluster masked areas. For galaxy angular size, we adopt $\phi = \max(\texttt{shapedev\_r}, \texttt{shapeexp\_r})$. Most stars are removed by requiring \texttt{gaia\_pointsource}$\,=0$ and \texttt{type}$\,\neq\,$\texttt{PSF}. In practice, we found that some stars were still misclassified, and opted to also remove sources that are too bright and compact to be resolved galaxies, based on their surface brightness: $\mu_e = m_r + 2.5\log_{10}(2\pi\phi^2) < 18.5$\,mag\,arcsec$^{-2}$. Finally, to remove galaxy shreds, we de-duplicate source detections closer than one pixel ($0.262''$) and remove sources whose flux is significantly dominated by a neighbor (\texttt{fracflux\_r}$\,>0.5$).

\item \textbf{Pan-STARRS:} We remove stars by keeping sources with \texttt{rKronRad}$\,>0$, $\texttt{iPSFMag} - \texttt{iKronMag} > 0.05$, and $\log_{10}|\texttt{rPSFLikelihood}| < -2$, and additionally require a PS1-PSC point-source probability \texttt{ps\_score}$\,<0.83$ \citep{ps1_psc}\footnote{These cuts are determined from suggestions given on the \href{https://outerspace.stsci.edu/display/PANSTARRS/How+to+separate+stars+and+galaxies}{Pan-STARRS1 Public Archive webpage}}. We convert Kron radii to half-light radii with the Gaussian ratio $\phi = 0.3758\cdot\texttt{rKronRad}$. As for the Legacy Surveys, we also remove misclassified stars that are too compact and bright to be resolved galaxies ($\mu_e < 18.5$\,mag\,arcsec$^{-2}$) and de-duplicate detections closer than one Pan-STARRS pixel ($0.25''$).

\item \textbf{SGA20:} We keep one entry per galaxy group (\texttt{GROUP\_PRIMARY}) and adopt $\phi = \texttt{R\_SMA50}$ and $m_r = \texttt{R\_MAG\_SB26}$.
\end{itemize}

\subsection{Host Catalog} \label{app:host_catalog}

Ideally, the host catalog should be constructed to realistically simulate coincidences between galaxies that are detected in the PATH catalog (``seen'' hosts) and galaxies that are too faint to be detected (``unseen'' hosts). Thus, when combining cleaned galaxies from HSC-SSP, the Legacy Surveys/Pan-STARRS, and SGA20 (as described in Appendix~\ref{app:single_survey_cleaning}), we take special care to preserve an accurate ratio of seen-to-unseen at each magnitude. Below we describe the steps taken to produce the host catalog for simulations using the Legacy Surveys as the PATH galaxy catalog. Each of these steps was repeated to produce a similar host catalog for Pan-STARRS PATH runs.

First, we spatially cross-match to identify and remove duplicate sources between the surveys. Specifically, we remove HSC-SSP sources within $\max(\phi, 1'')$ of a Legacy Surveys galaxy with half-light radius $\phi$. For each SGA20 galaxy, we remove any HSC-SSP and Legacy Surveys detection of the same galaxy (defined as the nearest source within $2''$) as well as any bright ($m_r < 20$) sources located within five half-light radii, which are primarily residual shreds of large SGA20 galaxies that were not removed by previous \texttt{m\_r\_blendedness\_abs} and \texttt{fracflux\_r} cuts. After these cuts, the remaining HSC-SSP sources are, by construction, unseen hosts that are not visible in the Legacy Surveys.

To keep the host catalog a reasonable size in memory, we randomly sample at most $100{,}000$ galaxies per 1-magnitude bin from the resulting de-duplicated catalog. During this sampling step, we weight each HSC-SSP source in the $23 < m_r < 26$ range by a factor of $100$ to undo the subsampling completed at the querying step (see the end of Appendix~\ref{app:querying}). This scheme ensures that the ratio of seen-to-unseen hosts in each bin matches the true galaxy population. As shown in Figure~\ref{fig:selected_hosts}, the final host catalog contains $685{,}981$ galaxies from the Legacy Surveys, $364{,}807$ galaxies from HSC-SSP, and $23{,}512$ galaxies from SGA20.

\subsection{PATH Catalog} \label{app:path_catalog}

For the PATH catalogs, we query the same parameters and complete the same cleaning steps described in Appendix~\ref{app:querying} and \ref{app:single_survey_cleaning}, but with an additional $7'$ buffer around the constructed host catalog. This buffer ensures that each simulated FRB scenario has a representative number of candidates around it for testing large localization sizes and queried PATH catalog areas (i.e., the \texttt{ssize} parameter that feeds into the $p(x|U)$ normalization in the default PATH formulation). Since the automated photometry and source-fitting algorithms for Pan-STARRS and Legacy Surveys often fail for large, bright galaxies, we follow the same procedure as Appendix~\ref{app:host_catalog} to inject SGA20 measurements into both catalogs. The final PATH catalogs contain $76.9$ million and $10.6$ million galaxies, for the Legacy Surveys and Pan-STARRS, respectively.

\subsection{Limitations} \label{app:limitations}

Several of the cleaning and combining steps described above trade completeness for cleanliness, and may introduce biases into our simulations. The most significant of these involves the cuts completed to remove galaxy shreds (SGA20 pruning, \texttt{fracflux\_r}, and \texttt{m\_r\_blendedness\_abs}). These cuts cannot distinguish automated deblending artifacts from genuine dwarf satellites or close neighbors of bright galaxies. Our simulations may therefore under-represent FRBs hosted by close companions of bright galaxies. This is an unfortunate trade-off of using real on-sky surveys. Future simulations could explore using analytical models to place FRBs in dwarf satellites.

\section{Magnitude Prior Impact on Posterior Calibration}\label{app:mag_prior}

\begin{figure*}
    \centering
    \includegraphics[width=.8\textwidth]{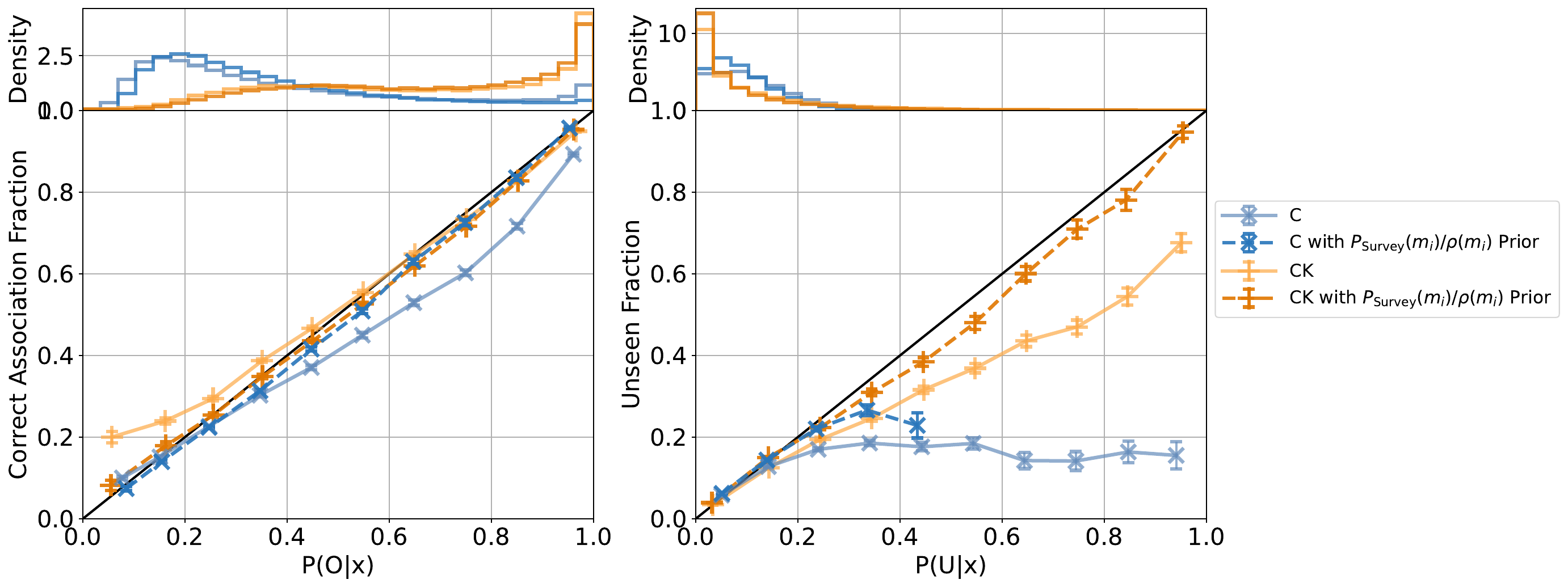}
    \caption{Calibration of PATH's posteriors, $P(O_i|x)$ and $P(U|x)$, for the ``default'' C and CK simulations under different $P(O_i)$ priors. Plotted quantities are the same as in Figure~\ref{fig:post_cal}, with the distributions of assigned posteriors shown in the top panels. Lighter solid lines show results using the standard inverse magnitude prior, $P(O_i) \propto 1/\Sigma({<}m_i)$, for C (blue) and CK (orange) localizations. Darker dashed lines show the same simulations using the magnitude-informed prior in Equation~\ref{eq:p_user}.} \label{fig:post_cal_user}
\end{figure*}

As discussed in Section~\ref{sec:posterior_calibration}, the posteriors are miscalibrated for large localizations even in our most optimistic ``default'' simulations (Table~\ref{tab:sims}), where the simulated host offset distribution and unseen fraction exactly match PATH's priors. This miscalibration arises at least in part because, for large localizations, the posteriors are dominated by the inverse magnitude prior, which reflects field galaxy number counts rather than the apparent magnitude distribution of FRB hosts. 

Here, we test whether a prior that incorporates the expected apparent magnitude distribution of FRB hosts improves the calibration. To do this, we use the formulation described in Sections~2.2--2.3 in \citeauthor{james+26} (\citeyear{james+26}; their Equations~10--12)\footnote{In code, we use the \texttt{user} prior functionality in \texttt{astropath}, which, following \citet{james+26}, does not normalize $\sum_i P(O_i) = 1 - P(U)$ and sets $p(x|U)=1$.}. In this formulation, the prior becomes
\begin{equation} \label{eq:p_user}
    P(O_i) = P_{\rm Survey}(m_i) / \rho(m_i),
\end{equation}
where $P_{\rm Survey}(m_i)$ is the apparent magnitude distribution of all hosts (seen and unseen) of FRBs detected by a particular radio survey and $\rho(m_i) = d\Sigma/dm$ is the \textit{differential}\footnote{Note that the default PATH formulation, described in Section~\ref{sec:path_review}, uses a \textit{cumulative} number density, $P(O_i) \propto 1/\Sigma ({<}m_i)$. Because the priors are normalized such that $\sum_i P(O_i) = 1 - P(U)$, this weighting serves as a heuristic for the relative ordering of likely candidates, inspired by traditional $P_{cc}$ logic \citep{path}. However, in the Bayesian likelihood framework derived by \cite{james+26}, the relevant prior quantity is the probability density of a galaxy at its observed magnitude ($\rho(m_i)=d\Sigma/dm$, for field galaxies) rather than a galaxy at \textit{least} as bright. For more detailed discussion of this point, see Sections~2.2--2.3 in \cite{james+26}.} number density of field galaxies per unit area per unit magnitude at $m_i$. Intuitively, this new $P(O_i)$ balances how often FRB hosts have magnitude $m_i$ with how often a galaxy of that magnitude would appear near the localization by chance.

In practice, use of this prior requires knowledge of the apparent magnitude distribution of FRB hosts, $P_{\rm Survey}(m_i)$. \cite{james+26} puts forth several possible methods for estimating this distribution by combining the FRB DM, the \texttt{ZDM} framework, and models of FRB cosmic evolution that track star formation, stellar mass, or a combination of the two. For our test, we instead use the simulated CHIME/FRB distribution directly (i.e., $P_{\rm Survey} = P_{\rm CHIME}$; shown in the right-hand panel of Figure~\ref{fig:Mr_dist}). Specifically, we re-run the ``default'' C and CK simulations (see Table~\ref{tab:sims}), but substitute Equation~\ref{eq:p_user} for the prior and estimate $\rho(m_i)$ by fitting a spline to the $r$-band differential counts from \cite{driver+16}\footnote{This spline can be retrieved from the \texttt{chance.differential\_driver16\_sigma()} function in \texttt{astropath}.}. Because $P_{\rm Survey}$ exactly matches the simulated host population, this constitutes a best-case test of how much a magnitude-informed prior can improve posterior calibration.

The resulting posterior calibration is shown in Figure~\ref{fig:post_cal_user}. With the magnitude-informed prior, the $P(O_i|x)$ calibration improves substantially for both localizations. For C localizations, the over-optimistic $P(O_i|x)$ values are corrected, and the points now closely follow the 1-to-1 line. For CK localizations, the excess of correct associations at low $P(O_i|x)$ is removed. The $P(U|x)$ calibration also improves markedly. For CK, the overestimate of $P(U|x)$ shrinks from up to ${\sim}20\%$ to ${\lesssim}10\%$. For C, the new prior no longer assigns $P(U|x) \gtrsim 0.5$, and the remaining bins lie much closer to the 1-to-1 line. Some miscalibration persists, most notably a modest overestimate of $P(U|x)$ at intermediate values. This could be due to the residual effects of galaxy clustering: $\rho(m_r)$, derived from the \cite{driver+16} field-averaged number counts, assumes that galaxies are randomly distributed on the sky, whereas real hosts and their neighbors are clustered. These results support our interpretation in Section~\ref{sec:posterior_calibration} that the miscalibration for large localizations arises primarily from the mismatch between the inverse magnitude prior and the FRB host magnitude distribution.

\end{CJK*}
\end{document}